\documentclass[11pt, a4paper]{article}

\usepackage[a4paper, margin=2.5cm]{geometry}
\usepackage[utf8]{inputenc}
\usepackage[T1]{fontenc}
\usepackage[english]{babel}
\usepackage{amsmath, amssymb, amsthm}
\usepackage{bm}
\usepackage{float}
\usepackage{placeins}
\usepackage{tikz}
\usepackage{array}
\usepackage{longtable}
\usetikzlibrary{arrows.meta, positioning, calc, decorations.pathreplacing, shapes.geometric}
\usepackage{mathtools}
\usepackage{graphicx, booktabs, float}
\usepackage{caption, subcaption}
\usepackage{natbib}
\bibpunct{(}{)}{;}{a}{,}{,}
\usepackage[colorlinks=TRUE,linkcolor=blue,citecolor=blue]{hyperref}

\usepackage{authblk}

\usepackage{orcidlink}
\usepackage{appendix}
\usepackage{setspace}
\usepackage{xcolor}

\definecolor{darkpetrol}{RGB}{0, 59, 70}
\definecolor{petrol}{RGB}{0, 89, 102}
\definecolor{lightpetrol}{RGB}{0, 128, 143}
\definecolor{cream}{RGB}{245, 240, 230}
\definecolor{warmgold}{RGB}{218, 165, 32}
\definecolor{softwhite}{RGB}{250, 248, 245}
\definecolor{spgreen}{RGB}{120, 180, 70}
\definecolor{naivegray}{RGB}{160, 155, 148}
\definecolor{donutblue}{RGB}{100, 160, 210}
\definecolor{alertred}{RGB}{190, 60, 50}

\newif\ifdraftmode
\draftmodetrue

\newtheorem{assumption}{Assumption}

\newtheorem{proposition}{Proposition}

\newtheorem{corollary}{Corollary}

\IfFileExists{tables/simm_macros.tex}{

\newcommand{\smShockScm}{1.07}
\newcommand{\smShockTwo}{0.14}

\newcommand{\smTabLipHalf}{5.24}
\newcommand{\smTabLipTau}{97.0}
\newcommand{\smTabLipZero}{64.2}
\newcommand{\smTabSoHalf}{3.48}
\newcommand{\smTabSoTau}{92.6}
\newcommand{\smTabSoZero}{38.6}
\newcommand{\smTabIntHalf}{2.77}
\newcommand{\smTabIntTau}{92.5}
\newcommand{\smTabIntZero}{35.0}
\newcommand{\smTabTrueRHalf}{2.44}
\newcommand{\smTabTrueRTau}{91.2}
\newcommand{\smTabTrueRZero}{36.1}
\newcommand{\smTabTrueUHalf}{1.86}
\newcommand{\smTabTrueUTau}{100.0}
\newcommand{\smTabTrueUZero}{24.6}
\newcommand{\smSoExclZero}{61.4}
\newcommand{\smSoExclZeroShockGrad}{100.0}
\newcommand{\smSoExclZeroShockSurf}{13.7}
\newcommand{\smShockGradHalfLip}{2.60}
\newcommand{\smShockGradHalfSo}{0.69}
\newcommand{\smShockSurfHalfLip}{2.83}
\newcommand{\smShockSurfHalfSo}{9.11}
\newcommand{\smPeakHalfSo}{13.74}
\newcommand{\smPeakHalfTrueR}{4.60}
\newcommand{\smShockReps}{300}
\newcommand{\smTrueUZeroGrad}{0}
\newcommand{\smTrueUZeroSurf}{253}

}{}

\newcommand{\appNmunAmazon}{492}
\newcommand{\appNtreatedAmazon}{36}
\newcommand{\appNexposedAmazon}{167}
\newcommand{\appNcleanAmazon}{196}
\newcommand{\appNlaterAmazon}{14}
\newcommand{\appNmaranhaoAmazon}{79}
\newcommand{\appNdonorsAmazon}{363}
\newcommand{\appTzeroAmazon}{6}
\newcommand{\appToneAmazon}{5}
\newcommand{\appPreTreatedAmazon}{9.78}
\newcommand{\appPostTreatedAmazon}{8.23}
\newcommand{\appPreExposedAmazon}{7.02}
\newcommand{\appPostExposedAmazon}{5.58}
\newcommand{\appPreCleanAmazon}{6.37}
\newcommand{\appPostCleanAmazon}{5.52}

\newcommand{\appNtreatedMTAmazon}{19}
\newcommand{\appNtreatedPAAmazon}{12}
\newcommand{\appNtreatedROAmazon}{4}
\newcommand{\appNtreatedAMAmazon}{1}
\newcommand{\appRmaxAmazon}{150}

\newcommand{\appCScmAmazon}{-0.46}
\newcommand{\appCTwoSAmazon}{-0.02}
\newcommand{\appPctScmAmazon}{-37}

\newcommand{\appRmseScmAmazon}{0.21}

\newcommand{\appRmseTwoSAmazon}{0.24}
\newcommand{\appDistBarScmAmazon}{659}

\newcommand{\appNBarTwoSAmazon}{36}

\newcommand{\appQScmAmazon}{0.048}
\newcommand{\appQTwoSAmazon}{0.001}

\newcommand{\appRootDScmAmazon}{844}
\newcommand{\appRootDTwoSAmazon}{409}
\newcommand{\appEllScmAmazon}{0.53}

\newcommand{\appGammaRandAmazon}{0.18}
\newcommand{\appGammaContAmazon}{0.33}
\newcommand{\appRhoAmazon}{100}

\newcommand{\appPplScmAmazon}{<0.001}
\newcommand{\appPplTwoSAmazon}{0.865}
\newcommand{\appRtwoAmazon}{0.22}
\newcommand{\appPRtwoAmazon}{0.001}
\newcommand{\appRtwoFakeAmazon}{0.04}
\newcommand{\appPRtwoFakeAmazon}{0.032}

\newcommand{\appGaraScmAmazon}{0.86}
\newcommand{\appGaraTwoSAmazon}{0.44}
\newcommand{\appNgaraAmazon}{30}
\newcommand{\appKplAmazon}{0.08}
\newcommand{\appRingWAmazon}{25}
\newcommand{\appNringsAmazon}{6}
\newcommand{\appRAmazon}{25}

\newcommand{\appGammaPlusAmazon}{0.91}
\newcommand{\appGammaAttAmazon}{0.33}
\newcommand{\appKhatAmazon}{1}
\newcommand{\appNcleanPlAmazon}{196}
\newcommand{\appBiasPrevScmAmazon}{-0.22}

\newcommand{\appRmaxAmazonRes}{150}
\newcommand{\appNgroupsAmazon}{2000}

\newcommand{\appRtwoLogMAAmazon}{0.06}
\newcommand{\appRtwoFakeLogMAAmazon}{0.03}

\newcommand{\appGammaPlusLogMAAmazon}{219.85}
\newcommand{\appUsesLogMAAmazon}{SCM}

\newcommand{\appCScmPpAmazon}{-0.014}
\newcommand{\appCTwoSPpAmazon}{-0.052}
\newcommand{\appRtwoPpAmazon}{0.01}

\newcommand{\appGaraScmPpAmazon}{0.054}
\newcommand{\appGaraTwoSPpAmazon}{0.038}
\newcommand{\appGammaPlusPpAmazon}{0.374}
\newcommand{\appUsesPpAmazon}{2S-Synth}
\newcommand{\appLoTwoSPpAmazon}{-0.094}
\newcommand{\appHiTwoSPpAmazon}{-0.009}
\newcommand{\appHbrTwoSPpAmazon}{0.00026}
\newcommand{\appGbrTwoSPpAmazon}{1.761}

\newcommand{\appRtwoPpMAAmazon}{0.21}

\newcommand{\appGammaPlusPpMAAmazon}{202.262}

\newcommand{\appGapOutFirstAmazon}{2008}

\newcommand{\appTopOneNameAmazon}{Itaituba}
\newcommand{\appTopOneUFAmazon}{Par\'a}
\newcommand{\appTopOneWScmAmazon}{0.44}

\newcommand{\appTopTwoNameAmazon}{Tabapor\~a}
\newcommand{\appTopTwoUFAmazon}{Mato Grosso}
\newcommand{\appTopTwoWScmAmazon}{0.22}

\newcommand{\appAseScmAmazon}{-0.41}
\newcommand{\appAseTwoSAmazon}{-0.19}
\newcommand{\appAseRootDScmAmazon}{1257}
\newcommand{\appAseRootDTwoSAmazon}{594}

\newcommand{\appAseBiasScmAmazon}{-0.22}

\newcommand{\appAseNBarAmazon}{162}
\newcommand{\appAseTwoSNearAmazon}{0.03}
\newcommand{\appAseTwoSFarAmazon}{-0.29}
\newcommand{\appAseScmNearAmazon}{-0.33}
\newcommand{\appAseScmFarAmazon}{-0.47}
\newcommand{\appAseShareAmazon}{85}

\newcommand{\appAseHbrFarTwoSAmazon}{0.00099}

\newcommand{\appInflNdonors}{39}

\newcommand{\appInflItaScm}{0.04}
\newcommand{\appInflItaTwoS}{0.00}

\newcommand{\appInflItaKm}{327}
\newcommand{\appInflTopTwoSName}{Santa Terezinha}
\newcommand{\appInflTopTwoS}{-0.14}
\newcommand{\appInflFitScm}{-0.03}
\newcommand{\appInflFitTwoS}{-0.06}
\newcommand{\appCleanAdj}{22}
\newcommand{\appRadTwoSMax}{-0.20}
\newcommand{\appRadMax}{150}
\newcommand{\appRadNdonorsRzero}{7}

\newcommand{\ppHullDist}{344}
\newcommand{\ppR}{1,000}
\newcommand{\ppRmax}{1,500}
\newcommand{\ppRingW}{500}
\newcommand{\ppNclean}{31}
\newcommand{\ppNdonors}{38}

\newcommand{\ppAttAdhLevDm}{-19.0}

\newcommand{\ppCAdhLevDm}{-19.0}
\newcommand{\ppRmseAdhLevDm}{1.8}
\newcommand{\ppDistAdhLevDm}{1,016}

\newcommand{\ppRootDAdhLevDm}{1,375}
\newcommand{\ppQAdhLevDm}{0.57}

\newcommand{\ppPplAdhLevDm}{0.09}

\newcommand{\ppLoAdhLevDm}{-52.6}
\newcommand{\ppHiAdhLevDm}{14.6}
\newcommand{\ppAttScmLevDm}{-11.1}

\newcommand{\ppCScmLevDm}{-11.1}
\newcommand{\ppRmseScmLevDm}{1.0}
\newcommand{\ppDistScmLevDm}{2,198}

\newcommand{\ppRootDScmLevDm}{2,647}
\newcommand{\ppQScmLevDm}{0.23}

\newcommand{\ppPplScmLevDm}{0.31}

\newcommand{\ppLoScmLevDm}{-49.0}
\newcommand{\ppHiScmLevDm}{26.8}
\newcommand{\ppAttTwoSLevDm}{-18.0}

\newcommand{\ppCTwoSLevDm}{-18.0}
\newcommand{\ppRmseTwoSLevDm}{2.2}
\newcommand{\ppDistTwoSLevDm}{902}

\newcommand{\ppRootDTwoSLevDm}{1,143}
\newcommand{\ppQTwoSLevDm}{0.23}

\newcommand{\ppPplTwoSLevDm}{0.09}

\newcommand{\ppLoTwoSLevDm}{-45.0}
\newcommand{\ppHiTwoSLevDm}{9.0}

\newcommand{\ppDeltaStarLevDm}{0.03}
\newcommand{\ppHullDistCapLevDm}{902}

\newcommand{\ppLoTwoSLogDm}{-0.566}
\newcommand{\ppHiTwoSLogDm}{-0.015}

\begin{document}

\title{The Geography of Synthetic Control under Spatial Confounding and Interference}

\author[1,$\dagger$]{Giulio Grossi \orcidlink{0000-0003-1747-0570}}
\affil[1]{Department of Statistics, Computer Science, Applications,
  University of Florence, Florence, Italy}
\affil[$\dagger$]{Corresponding author:
  \href{mailto:giulio.grossi@unifi.it}{giulio.grossi@unifi.it}}

\date{}

\maketitle


\begin{abstract}
In many applications, the synthetic control method is applied to units
that represent places, such as municipalities or states. 
In such settings, multiple combinations of weights may achieve a similar pre-treatment fit, but the localization of the synthetic control is usually different. 
This difference matters in terms of reconstruction error, and bias due to the possible spillovers. In this paper, we bound the error of a synthetic control by the sum of a residual term, a spatial term and a spillover term. 
We study how the synthetic control location affects all of them and what are the tensions in minimizing each part. Using the bound, we also derive a
partial identification region and a breakdown frontier. We then propose
the spatial-and-spillover synthetic control (2S-Synth), which uses the
location of the donors to reduce the error without increasing the
exposure to spillovers. In addition, a synthetic control centred on the treated unit may be easier to interpret. We
compare 2S-Synth with canonical SCM and show
in which scenarios each strategy is preferable.  In simulations, the largest gains arise when a post-treatment shock varies
linearly over space. Finally, we apply the
method in an intervention where this location-based trade-off may matter:
the policy against deforestation
introduced in Brazil in 2008.
\end{abstract}



\newpage
\section{Introduction}

The Synthetic Control Method (SCM) has been extensively used
to evaluate the effects of interventions in a variety of
fields. Recent applications include the evaluation of
regional development policies
\citep{brandano2023cohesion,raja2025city,aparicioperez2025impact},
the economic consequences of industrial plant closures
\citep{david2025impact}, the effects of transport
infrastructures on income distribution
\citep{albano2026highspeed}, as well as the evaluation of
policies aimed at reducing crime and violence
\citep{degliEsposti2023effects}.
Despite the heterogeneity of the interventions and outcomes
under study, these applications share a common feature:
the observational units correspond to geographical entities,
such as countries, states, regions or municipalities.

According to the first law of geography
\citep{tobler1970computer}, nearby places tend to be more
similar than distant ones, both in terms of the characteristics
we observe and of those we do not observe.
In evaluating a policy implemented in a municipality,
for instance, it may be reasonable to select a neighbouring
municipality as a control.
In SCM, what matters is how unobserved characteristics that vary over
space shape the evolution of the outcome, which gives rise to spatial
confounding. A shock that hits nearby municipalities in a similar
way, before or after the intervention, is shared by neighbouring donors
but not by distant ones.

However, the same mechanisms that make neighbouring
municipalities similar may also favour the propagation of
the effects of the policy across their administrative
boundaries \citep{chen2024political,fernandezMorales2026bayesian}.
For instance, a policy aimed at increasing employment in
a municipality may also affect the employment opportunities
of individuals residing in neighbouring municipalities
and commuting to the treated one, and thus the geographical proximity that makes a unit
particularly suitable to serve as a control may also make
it particularly likely to be affected by the intervention.

In SCM, however, the comparison is generally between the treated unit and
a weighted combination of control units, the donor pool
\citep{abadie2003economic,abadie2010synthetic}. One of the advantages of SCM
is the transparency of the weights \citep{abadie2010synthetic,abadie2021using},
which allows us to assess the contribution of each donor to the estimated
counterfactual. When the units are geographical areas, we can also locate
each of these donors on a map, but where can be located the synthetic control and what are its spatial characteristics?

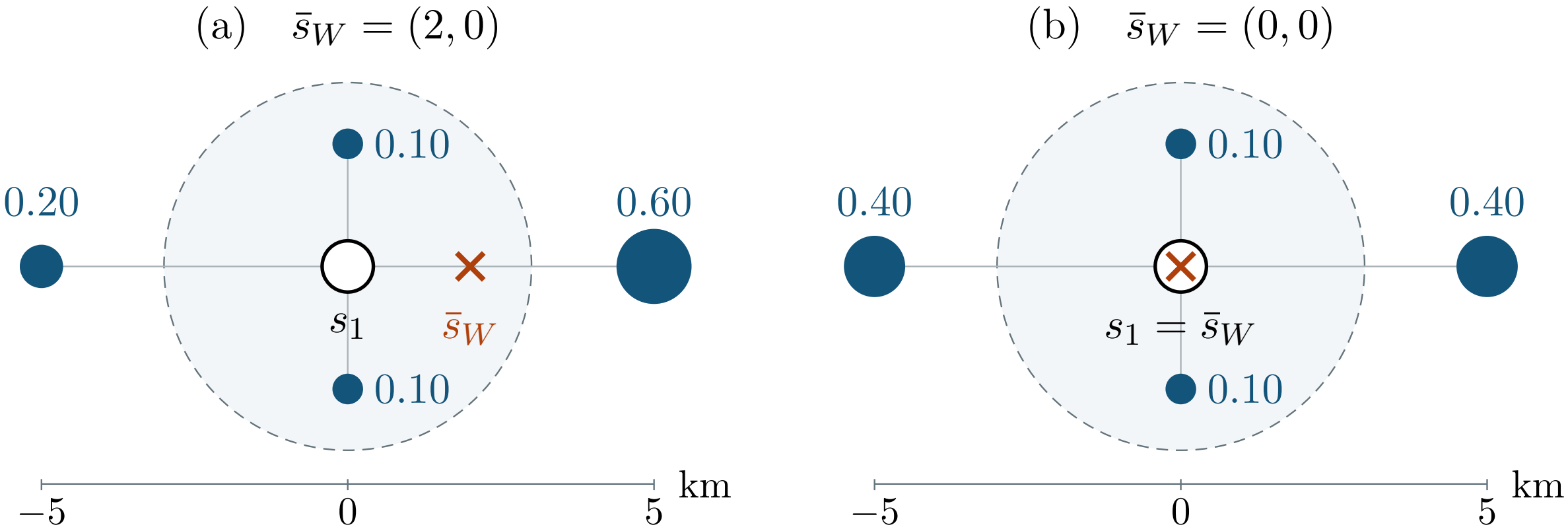
\begin{figure}[!htbp]
\centering
\begingroup
\definecolor{SCblue}{HTML}{13547A}
\definecolor{SCred}{HTML}{B0400B}
\definecolor{SCgrey}{HTML}{64747D}
\newcommand{\SCcross}[1]{%
  \draw[SCred,line width=1.35pt] #1 ++(-.121cm,-.121cm) -- ++(.242cm,.242cm)
    #1 ++(-.121cm,.121cm) -- ++(.242cm,-.242cm);}
\newcommand{\SCdonor}[4]{%
  \pgfmathsetmacro{\SCradius}{.435*sqrt(#3)}
  \fill[SCblue] (#1,#2) circle[radius=\SCradius cm];
  \node[#4,text=SCblue,inner sep=0pt] at (#1,#2) {$#3$};}
\newcommand{\SCpanel}[4]{%
  \begin{scope}[shift={(#1,0)}]
    \fill[SCblue!5] (0,0) circle[radius=1.65cm];
    \draw[SCgrey,densely dashed,thin] (0,0) circle[radius=1.65cm];
    \draw[SCgrey!55,thin] (-5,0) -- (5,0) (0,-2) -- (0,2);
    \SCdonor{-5}{0}{#2}{above=4.5mm}
    \SCdonor{5}{0}{#3}{above=4.5mm}
    \SCdonor{0}{2}{0.10}{right=2.3mm}
    \SCdonor{0}{-2}{0.10}{right=2.3mm}
    \draw[draw=black,fill=white,line width=.9pt] (0,0) circle[radius=.23cm];
    \SCcross{(#4,0)}
    \ifnum#4=0
      \node[below=2.9mm] at (0,0) {$s_1=\bar s_W$};
      \node[above] at (0,3.3) {\textup{(b)}\quad $\bar s_W=(0,0)$};
    \else
      \node[below=2.9mm] at (0,0) {$s_1$};
      \node[below=2.9mm,SCred] at (#4,0) {$\bar s_W$};
      \node[above] at (0,3.3) {\textup{(a)}\quad $\bar s_W=(2,0)$};
    \fi
    \foreach \x/\lab in {-5/{-5},0/{0},5/{5}}{
       \draw[SCgrey,thin] (\x,-3.47) -- (\x,-3.65);
       \node[below,inner sep=2pt] at (\x,-3.65) {\small $\lab$};}
    \draw[SCgrey,thin] (-5,-3.55) -- (5,-3.55);
    \node[anchor=west,inner sep=1pt] at (5.32,-3.55) {\small km};
  \end{scope}}
\resizebox{.98\linewidth}{!}{%
\begin{tikzpicture}[x=.55cm,y=.55cm,font=\normalsize]
  \SCpanel{0}{0.20}{0.60}{2}
  \SCpanel{13.6}{0.40}{0.40}{0}
\end{tikzpicture}}
\endgroup
\caption{Location of two synthetic controls constructed using the same four donors.
Blue circle areas and numbers indicate donor weights. The open circle denotes the treated
unit and the cross the barycentre of the weights. In both panels, 20\% of the weight
is assigned to the two donors within 3~km of the treated unit (shaded area).
The weighted mean donor distance is 4.4~km in both cases.}
\label{fig:geography-synthetic}
\end{figure}

Consider the two synthetic controls in Figure~\ref{fig:geography-synthetic}.
Suppose that the two donors located 5~km east and west of the treated
municipality have identical pre-treatment predictors. Redistributing the
weight between them leaves both the pre-treatment fit and the weighted
average donor distance unchanged. However, the barycentre lies 2~km east
of the treated municipality in panel~(a) and coincides with its location
in panel~(b).
If the change in untreated outcomes increases linearly from west to east,
the synthetic control in panel~(a) overestimates this change for the
treated municipality. More generally, whenever the barycentre coincides
with the location of the treated unit, as in panel~(b), the synthetic
control reproduces any linear spatial trend in the change in untreated
outcomes.

When municipalities respond differently to common shocks according to
their location, pre-treatment outcomes may be informative about these
differences. However, if the spatial trend emerges only after the
intervention, even a perfect pre-treatment fit may be of little help
in choosing between the two synthetic controls. Nor does exposure to
spillovers distinguish them. If spillovers extend at most 3~km from the
treated municipality, the two synthetic controls assign the same weight
to exposed donors. A common check is to identify the potentially affected
donors from the weights and to exclude them. 
With several treated units, this exclusion can be costly. In 2008, the
Brazilian government intensified monitoring and law enforcement in 36
priority municipalities of the Amazon
\citep{cisneros2015naming,assuncao2019getting}. Stricter enforcement may
displace deforestation towards neighbouring municipalities or discourage
land clearing there as well \citep{cisneros2015naming}. A donor far from
the municipality of interest may still be close to another listed one, so
excluding all their neighbours may leave few donors on the same stretch
of the agricultural frontier.

In this paper, we target the total effect of the intervention on the
treated units, relative to the absence of the intervention in all units,
and we allow potentially exposed donors to contribute to the synthetic
control. For a given range of interference, we only bound the average
spillover on each exposed donor, and we leave its sign and magnitude free
to vary across donors.

Our contribution is threefold. First, we describe a synthetic control
through three geographical features: the position of its barycentre, the
dispersion of the donors around it and the weight assigned to exposed
donors. We derive a bound on the estimation error of the average total
effect on the treated units, in which the position drives the first-order
spatial error, position and dispersion together drive the second-order
error, and the exposure drives the spillover term. 
The bound also gives a partial
identification region for the treatment effect and a breakdown frontier
for its sign.
Second, we propose the spatial-and-spillover synthetic control
(\mbox{2S-Synth}). We constrain the barycentre of the synthetic control
to be as close as possible to the treated unit, without increasing
the weight assigned to potentially exposed donors relative to
canonical SCM. Subject to these constraints, we minimise the
pre-treatment prediction error.
Third, we investigate through a simulation study when accounting
for the location of the synthetic control improves the estimation
of the treatment effect. Finally, we apply
the proposed method to evaluate the effect of the 2008 priority
list on deforestation in the Brazilian Amazon.

The paper is organized as follows Section~\ref{sec:literature} reviews the
related literature. In Section~\ref{sec:causal_framework} we introduce the causal framework and
derive the bounds on the estimation error. Section~\ref{sec:spscm} presents 2S-Synth and discusses the sensitivity analysis. Section~\ref{sec:simulations} presents the
simulation study, while Section~\ref{sec:amazon} the application to policies against deforestation in Brazilian Amazon. Section~\ref{sec:conclusions}
concludes.


\section{Related literature}
\label{sec:literature}


The synthetic control method was introduced by
\citet{abadie2003economic} to estimate the economic cost of conflict in
the Basque Country. It was then formalised in the study of California's
tobacco control program by \citet{abadie2010synthetic}, who justified it
under a linear factor model, and applied to German reunification by
\citet{abadie2015}. 
\citet{abadie2021using} provide an insightful resource to understand when the method is feasible, what are the data requirements and limitations. Several papers provide alternative estimators for the weights, in particular,
\citet{abadie2021penalized} add to the pre-treatment fit a penalty on the
discrepancy between the treated unit and each donor, so that the
synthetic control is made of donors that are individually close to the
treated unit.Other extensions correct the bias due
to imperfect pre-treatment fit with an outcome model
\citep{ben2021}, or combine unit and time weights in a
difference-in-differences regression \citep{arkhangelsky2021synthetic}.
Other remarkable contribution to the literature are in the works of \citet{hsiao2012panel, xu_2017_generalized_synthetic_control_ife, doudchenko2016balancing, ben2022, gunsilius2023distributional}, among the others. 
These proposal are oftenly focused on the minimization of the reconstruction error, and the location of the units plays no role in the choice of the weights.

\citet{pim2026spatial} defines the spatial confounding as the bias that arises from unmeasured variables that varies in space. In their review of causal
methods for environmental and epidemiological data,
\citet{reich2021review} treat spatial confounding and interference as two
separate problems. Among the adjustments for unmeasured spatial
confounders, they discuss matching controls on their proximity to the
treated units. This idea is made formal by the distance adjusted
propensity score matching (DAPSm) of \citet{papadogeorgou2019adjusting},
which pairs treated and control units on a weighted average of their
propensity score difference and their geographic distance. The method
rests on the assumption that the unmeasured confounder is continuous in
space, so that nearby units have similar values. When the confounder is
a measurable function of location, \citet{gilbert2021causal} identify
causal effects and use the coordinates as a proxy in a double machine
learning estimator. In addition, \citet{gilbert2025consistency} show that
common spatial estimators, such as generalised least squares, Gaussian
processes and splines, are consistent when the confounder is a fixed
continuous function of space. Going one step further,
\citet{papadogeorgou_samanta_2023_spatial_causal_inference_unmeasured_confounding_interference}
show that spatial confounding and interference can be entangled, and
address both with a Bayesian parametric model.
Most of this work concerns regression, matching and propensity scores,
the tools covered by the review of \citet{pim2026spatial}. In synthetic
control, instead, space has entered mainly through the weights. Nearby
treated areas receive similar weights through a Gaussian process prior in
\citet{grossi2025spatial}, while \citet{seya2026graph} penalise the
differences between the weights of connected treated locations and
\citet{fernandezMorales2026bayesian} use the distance of each donor in the prior
of a penalized estimator. 
For this literature, nearby donors may be beneficial for reconstructing a counterfactual quantity that share spatial characteristics, in addition to observed confounders. 

On the other hand, nearby donors may be esposed to spillovers, which threaten the design. In their review of
difference-in-differences, \citet{roth2023trending} recall that the
potential outcomes framework encodes the stable unit treatment value
assumption (SUTVA), which ``rules out spillover and general equilibrium
effects'', and list spillover effects among the other topics of the
recent literature. One answer is to model the spillover. In the spatial
difference-in-differences of \citet{delgado2015difference}, the outcome
of a unit depends on its own treatment and on the treatment of its
neighbours. \citet{clarke2017estimating} proposes a procedure to choose
the distance over which the treatment propagates, while
\citet{butts2021difference} assumes that spillovers are local, so that
units beyond a maximum distance are unexposed, and estimates direct and
spillover effects with rings of distance around the treated units. Other
papers specify an exposure mapping for the controls, e.g., the
cross-border shopping that followed the Philadelphia beverage tax
\citep{hettinger2023estimation}, exposure to treated neighbourhoods
\citep{lee2023policy}, spillovers under staggered adoption
\citep{fiorini2024simple} and spillovers through a network
\citep{tagawa2026staggered}. The opposite route is taken by
\citet{mealli2026did}, who leave the interference unspecified. In this
case, the difference-in-differences estimand identifies a contrast
between the effect on the treated units and the indirect effect on the
controls, and not the two effects separately. Finally,
\citet{serenini2025spatial} bring the spatial term of
\citet{delgado2015difference} into synthetic difference-in-differences,
and \citet{wang2021causal} studies interference that propagates both in
time and in space.

Within synthetic control, we group the approaches to spillovers by what
the researcher must know about them. A first group assumes that we know
which units are exposed, or how the spillover propagates, and estimates
direct and spillover effects together assuming some known or partially known structure. For instance,
\citet{cao_dowd_2019_scm_spillover_effects} assume that the vector of
effects is a known linear transformation of a few parameters. The inclusive synthetic control of
\citet{di_stefano_mellace_2024_inclusive_scm} puts the potentially
affected units in the donor pool and leaves their effects unrestricted. A spatial
autoregressive model with a weight matrix fixed a priori is specified by
\citet{sakaguchi2024identification}, while \citet{krajewski2025accounting}
stratify the controls of the augmented synthetic control by exposure. Partial
interference within known groups is assumed by \citet{grossi2025direct},
for the first tramway line in Florence, and by
\citet{menchetti2021estimating}, for competing products. Exposure through
neighbours also defines the synthetic control of
\citet{grossi2025estimating} for the effect of heatwaves on health.
Another possible choice is acting on the donor pool, by dropping the potentially exposed controls from the donor pool, as in the restricted estimator in
\citet{melnychuk2024synthetic}. Along the same line,
\citet{o2025spillover} detect potential spillovers and exclude the
affected donors, and \citet{alipiocorrea2025synthetic} compares the
change in the outcome of donors placed in concentric rings of distance
from the treated unit. On a different verge,
\citet{fernandezMorales2026bayesian} keep the affected units and shrink their weights with a
prior that combines similarity in the covariates and distance. These methods rely on a proxy of
exposure and do not say how large the remaining error can be.
A third group lets the interference be unknown. Under the assumption
that enough units are unaffected, \citet{he2024robust} identify the valid
controls by robust regression and make inference on both direct and
interference effects. Without any exposure mapping, \citet{wei2026learning}
bounds the validity of a comparison by the pre-treatment fit. Thus, the
data restrict the treatment effect only relative to the spillovers, and
its level is identified through additional restrictions on the
spillovers.

Our estimator, 2S-Synth, sits between the first two groups. As
\citet{cao_dowd_2019_scm_spillover_effects}, we define exposure through a
distance from the treated units, but we bound the spillover instead of
estimating it, and, unlike the second group, we keep the exposed donors
and cap their total weight at the level chosen by canonical SCM
(Section~\ref{subsec:estimator}). Similarly to
\citet{wei2026learning}, we obtain a region for the effect rather than a
point.

\section{Causal Framework and Spatial Environment}
\label{sec:causal_framework}

\subsection{Setup and target estimand}
\label{subsec:setup}

We consider a balanced panel of $N$ spatial units observed over $T$
periods, indexed by $i=1,\ldots,N$ and $t=1,\ldots,T$. The intervention
starts at $T_0+1$, so that $T_0<T$ is the last pre-treatment period, and we
denote by $T_1=T-T_0$ the number of post-treatment periods. Let
$\mathcal N_1$ be the set of directly treated units and
$\mathcal N_0=\{1,\ldots,N\}\setminus\mathcal N_1$ the set of units that
are not treated. We define the assignment vector as
$Z=(Z_1,\ldots,Z_N)'$, with $Z_i=1$ if $i\in\mathcal N_1$ and $Z_i=0$
otherwise.

Since spillovers travel in space, we also need the position of each unit.
Let $s_i\in\mathbb R^2$ be the location of unit $i$, given by projected
planar coordinates. We measure the distance between two units as
\begin{equation}
d_{ij}=\lVert s_i-s_j\rVert,
\qquad i,j=1,\ldots,N,
\label{eq:distance}
\end{equation}
and we collect in $d_i=(d_{i1},\ldots,d_{iN})'$ the distances of unit $i$
from all the other units.

We denote by $Y_{it}(\mathbf z)$ the potential outcome of unit $i$ at time
$t$ under an assignment $\mathbf z\in\{0,1\}^N$. Since a unit may respond
to the treatment of nearby units, we relax the no-interference condition
of the stable unit treatment value assumption (SUTVA) and impose a bound
on how far interference travels.

\begin{assumption}[Bounded interference]
\label{ass:bounded_interference}
Given a range $r>0$, consider any unit $i$, period $t$ and pair of
assignments $\mathbf z,\mathbf z'$. If $z_k=z'_k$ for all $k$ with
$d_{ik}\leq r$, then $Y_{it}(\mathbf z)=Y_{it}(\mathbf z')$.
\end{assumption}

Thus, the potential outcome of unit $i$ may depend on its own treatment
and on the assignment of the units within a distance $r$ from it.
For a given range $r$, we define the exposure of unit $i$ as
\begin{equation}
E_i(\mathbf z)
=
\mathbf 1\Big\{
\min_{k\neq i:\, z_k=1} d_{ik}\leq r
\Big\},
\label{eq:exposure_map}
\end{equation}
where the minimum over an empty set is $+\infty$.
A unit is potentially exposed when at least one other treated unit
lies within $r$. As in \citet{grossi2025estimating}, we restrict
interference to a neighbourhood, which here is defined by geographical
distance. The indicator identifies the units that may receive
spillovers. Two assignments that lead to
the same value of $E_i(\mathbf z)=1$ may generate different outcomes
for unit $i$, for instance if the treated units lie at different
distances from it.

We denote by $Y^N_{it}=Y_{it}(\mathbf 0)$ the outcome without the
intervention anywhere, where $\mathbf 0$ is the vector of zeros.
By consistency \citep{rubin1980} and
Assumption~\ref{ass:bounded_interference}, writing $E_i=E_i(Z)$, we have
\begin{equation}
Y^{obs}_{it}=Y_{it}(Z),
\qquad
Y^{obs}_{it}=Y^N_{it}\quad\text{if } Z_i=0,\ E_i=0.
\label{eq:po_cases}
\end{equation}
Additionally, we assume no anticipation, that is,
$Y_{it}(\mathbf z)=Y_{it}(\mathbf 0)$ for every assignment $\mathbf z$
and every $t\leq T_0$, so that $Y^{obs}_{it}=Y^N_{it}$ before treatment.

To keep the notation light, we state the results for one focal treated
unit, indexed by $i=1$, with donor pool $\mathcal D\subseteq\mathcal N_0$.
With several treated units, we repeat the construction for each of them
and then average the unit-specific effects
(Section~\ref{subsec:effect_estimation}).

For the treated unit, we define the causal effect at a post-treatment
period $t$ as
\begin{equation}
\tau_t
=
Y_{1t}(Z)-Y_{1t}(\mathbf 0)
=
Y^{obs}_{1t}-Y^N_{1t},
\qquad t>T_0.
\label{eq:tau_t}
\end{equation}
This is the total effect of the intervention on unit~1. Our estimand is the average of $\tau_t$
over the post-treatment periods,
\begin{equation}
\tau
=
\frac{1}{T_1}
\sum_{t=T_0+1}^{T}\tau_t.
\label{eq:tau_average}
\end{equation}
When $\mathcal N_1$ contains several units, we target the equal-weight
average treatment effect on the treated,
\begin{equation}
ATT
=
\frac{1}{|\mathcal N_1|}
\sum_{i\in\mathcal N_1}
\left[
\frac{1}{T_1}
\sum_{t=T_0+1}^{T}
\tau_{it}
\right].
\label{eq:att_multiple}
\end{equation}

An untreated unit may still respond to the treatment of the units around
it. For $j\in\mathcal N_0$, we define the spillover at time $t$ as
\begin{equation}
g_{jt}
=
Y_{jt}(Z)-Y_{jt}(\mathbf 0)
=
Y^{obs}_{jt}-Y^N_{jt},
\qquad t>T_0,
\label{eq:spillover_def}
\end{equation}
and by Assumption~\ref{ass:bounded_interference} we have $g_{jt}=0$
whenever $E_j=0$. When the set of potentially exposed untreated units is
nonempty, a second estimand is their average spillover,
\begin{equation}
ASE
=
\frac{1}{|\mathcal N_0^{e}|}
\sum_{j\in\mathcal N_0^{e}}
\frac{1}{T_1}
\sum_{t=T_0+1}^{T}g_{jt},
\qquad
\mathcal N_0^{e}=\{j\in\mathcal N_0: E_j=1\}.
\label{eq:ase}
\end{equation}

In this work, we estimate ASE for the Amazon legislation application in Section \ref{app:amazon_ase}, while the main text focuses on ATT estimation. 
From here on we work with $Y^{obs}_{it}$ and $Y^N_{it}$, as in the
synthetic control literature.
\subsubsection{Untreated outcome model}
\label{subsec:factor_model}

We assume that, without the intervention, outcomes follow the
latent-factor model, standard in synthetic control literature \citep{abadie2010synthetic}
\begin{equation}
Y^N_{it}
=
\alpha_t
+
C_i'\theta_t
+
\mu_i'\lambda_t
+
\varepsilon_{it}.
\label{eq:factor_model}
\end{equation}

In \eqref{eq:factor_model}, $\alpha_t$ is a common time effect, $C_i$
collects observed pre-treatment characteristics with possibly time-varying
coefficients $\theta_t$, and $\varepsilon_{it}$ is an idiosyncratic shock.
The unobserved part is $\mu_i'\lambda_t$: common factors $\lambda_t$ whose
effect differs across units through the loadings $\mu_i$. 
Under some regularity conditions, synthetic control matches the pre-treatment history of the treated unit with a weighted
average of donors.
Let
$W=(w_j)_{j\in\mathcal{D}}$
denote a vector of synthetic-control weights satisfying
\begin{equation}
w_j\geq0,
\qquad
\sum_{j\in\mathcal{D}}w_j=1.
\label{eq:simplex}
\end{equation}

In particular, let $X_1$ collect the pre-treatment predictors of the
treated unit and $X_0$ those of the donors, which may include covariates
and past outcomes. The synthetic control weights solve
\begin{equation}
\widehat W
=
\arg\min_{W}\;
\lVert X_1-X_0W\rVert_2^2
\quad\text{subject to \eqref{eq:simplex}}.
\label{eq:scm_weights}
\end{equation}

With interference, the donors' observed outcomes after treatment differ
from their untreated outcomes, and the synthetic control mixes a
reconstruction error with spillover. We separate the two in
Section~\ref{subsec:interference}.

\subsubsection{The geography of a synthetic control}
\label{subsec:spatial_structure}

We can use the synthetic control weights to assess how far the donors
are, on average, from the treated unit. For a given vector of weights
$W$, we define the weighted mean donor distance as
\begin{equation}
  \bar d_W=\sum_{j\in\mathcal D}w_jd_{1j}.
  \label{eq:dbar}
\end{equation}
However, knowing how far the donors are from the treated unit tells
us little about the direction in which they lie. We locate the
synthetic control by applying the same weights to the coordinates
of the donors and denote the resulting barycentre by
\begin{equation}
  \bar s_W=\sum_{j\in\mathcal D}w_js_j.
  \label{eq:sbar}
\end{equation}
Under \eqref{eq:simplex}, we can reproduce the location of the
treated unit exactly if and only if $s_1$ belongs to the convex
hull of the donor locations.

\begin{figure}[t]
\centering
\includegraphics[width=0.8\textwidth]{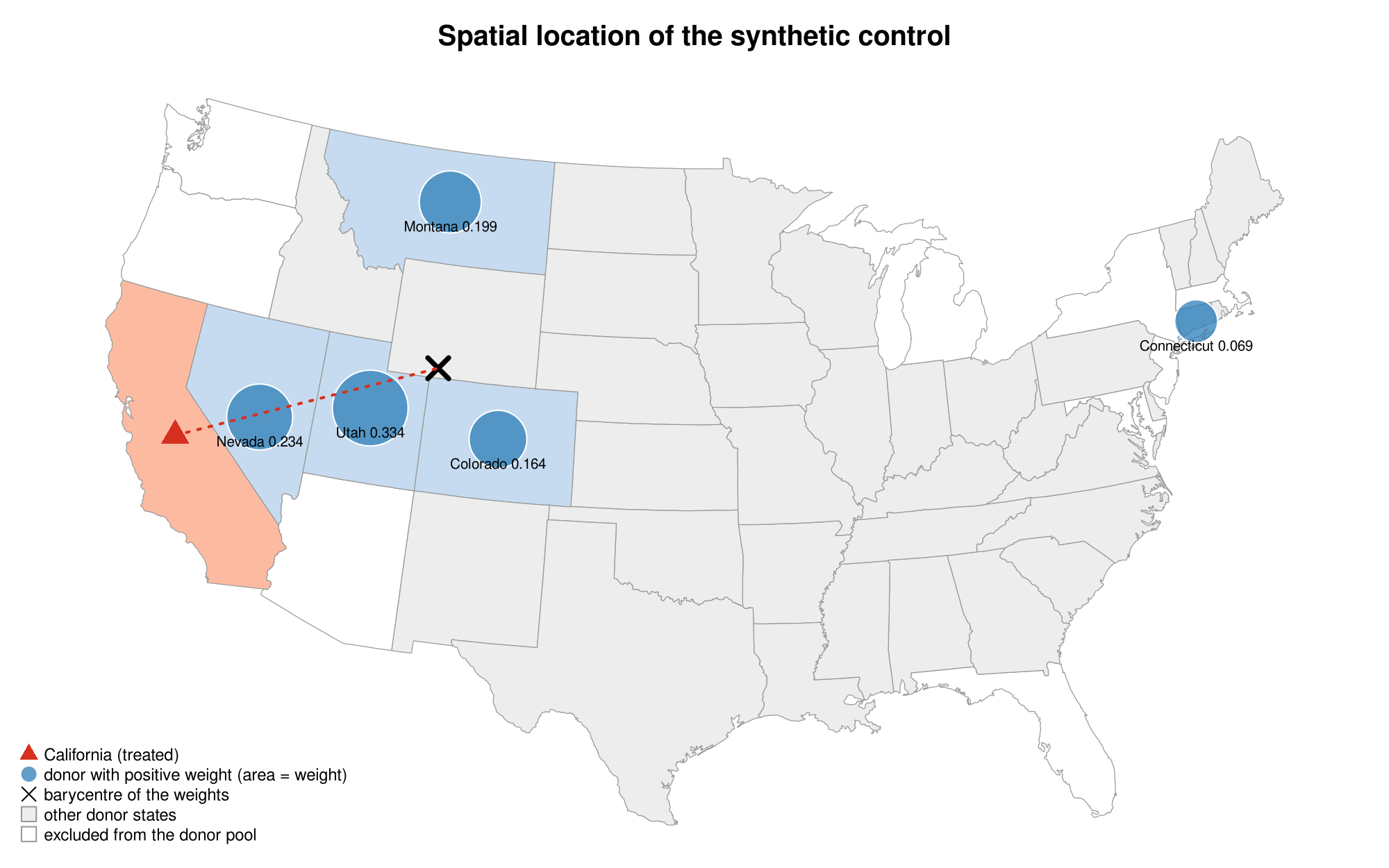}
\caption{Geographical distribution of the synthetic control weights
for California in the study of Proposition~99
\citep{abadie2010synthetic}. Donors with positive weight are marked at
their centroid, with circle area proportional to their weight. The
cross denotes the barycentre $\bar s_W$.}
\label{fig:map_prop99}
\end{figure}

Figure~\ref{fig:map_prop99} shows the synthetic California used by
\citet{abadie2010synthetic} to evaluate the effect of Proposition~99.
Using the centroids of the states as their locations, we obtain a
weighted mean donor distance of approximately 1,101~km and a
barycentre 1,061~km from California's centroid. Moreover, the
centroid of California lies outside the convex hull of the donor
locations. Therefore, even if we chose the weights solely to
reproduce its location, we would still have a displacement of at
least 338~km. We return to this example in Appendix~\ref{app:prop99}.

Synthetic controls with the same barycentre may, in turn, assign
very different weights to nearby donors. Using the planar coordinates
in \eqref{eq:distance}, we can decompose the weighted mean of the
squared donor distances as
\begin{equation}
  \sum_{j\in\mathcal D}w_jd_{1j}^2
  = \lVert s_1-\bar s_W\rVert^2
  + \sum_{j\in\mathcal D}w_j\lVert s_j-\bar s_W\rVert^2 .
  \label{eq:geo-distance-decomposition}
\end{equation}
The first term measures the squared distance between the treated unit
and its synthetic control, while the second measures the dispersion
of the donors around their barycentre.

When several units are treated, a donor far from unit~1 may be
close to another treated unit. In this case, we measure donor
distances from unit~1 to compute \eqref{eq:dbar}, whereas we use
the distance from the nearest treated unit to assess exposure,
as in \eqref{eq:exposure_map}.

\subsection{Sources of error and identification region}
\label{subsec:error_region}

As we have seen in Section~\ref{subsec:spatial_structure}, we may
reproduce the location of the treated unit using donors at quite
different distances from it. To what extent do these synthetic controls
also reproduce the change in its untreated outcome? 

\subsubsection{Spatial regularity and counterfactual reconstruction}
\label{subsec:spatial_regular}
To relate the geographical distribution of the weights to the
reconstruction error, we allow the response of each unit to common
shocks to depend on its location. In particular, we decompose the
loadings in \eqref{eq:factor_model} into a spatial and a non-spatial
component,
\begin{equation}
\mu_i = \mu^{sp}(s_i) + \mu_i^{r},
\label{eq:mu_decomposition}
\end{equation}
where the spatial part $\mu^{sp}(\cdot)$ is a function of location and
$\mu^r_i$ does not depend on it.
For weights $W$, we compare the treated unit with its synthetic control
through the average gap between untreated outcomes before ($p=0$) and after
($p=1$) the intervention,
\begin{equation}
\bar R_p(W)
=
\frac{1}{T_p}
\sum_{t:\,\mathbf 1\{t>T_0\}=p}
\Big(Y^N_{1t}-\sum_{j\in\mathcal D}w_jY^N_{jt}\Big),
\qquad p\in\{0,1\}.
\label{eq:R_bar}
\end{equation}
By no anticipation, $\bar R_0(W)$ is the average pre-treatment gap of the
synthetic control, while $\bar R_1(W)$ is the error of the synthetic
control as a counterfactual. Under \eqref{eq:factor_model}, the change
between the two splits into a spatial and a residual part
(Appendix~\ref{app:proof_spatial_bound}),
\begin{equation}
\bar R_1(W)-\bar R_0(W)
=
\underbrace{f(s_1)-\sum_{j\in\mathcal D}w_jf(s_j)}_{\text{spatial part}}
+\text{residual part},
\qquad
f(s)=(\bar\lambda_1-\bar\lambda_0)'\mu^{sp}(s),
\label{eq:R_centred}
\end{equation}
where $\bar\lambda_0$ and $\bar\lambda_1$ are the pre-treatment and
post-treatment averages of the factors, and the residual part collects the
covariates, the non-spatial loadings and the idiosyncratic shocks. In
words, $f(s)$ is the change in the untreated outcome after the
intervention that a unit at location $s$ receives through its spatial
loadings, and the spatial part compares this change at the treated unit
with its weighted average over the donors.

The spatial part vanishes if the factors do not change on average
after the intervention or if the weights reproduce the spatial
loadings of the treated unit. However, a good pre-treatment fit does
not guarantee the latter. In particular, variation in the factors
before $T_0$ may help us reproduce the corresponding loadings.
If the factors change after $T_0$ in a direction along which they
did not vary before the intervention, the spatial part can be large
even with a perfect pre-treatment fit.
We therefore restrict how much $f$ can vary across space.

\begin{assumption}[Spatial regularity]
\label{ass:lipschitz}
There exists a finite constant $\widetilde K\geq0$ such that
\begin{equation}
\left|f(s_i)-f(s_j)\right|
\leq
\widetilde K\,d_{ij}
\qquad
\text{for all } i,j.
\label{eq:lipschitz}
\end{equation}
\end{assumption}

The constant $\widetilde K$ bounds the absolute difference in $f$
between two units per unit of distance.
For example, in our application to the Amazon, crop prices are a common
factor $\lambda_t$, and the share of farmland in a municipality is a
loading that varies in space, since \citet{assuncao2015deforestation}
find that deforestation responds to crop prices weighted by the local
farmland share. If prices rise after the intervention, deforestation
increases more where farmland is more widespread, and $f(s)$ is this
additional deforestation at location $s$. In this case,
$\widetilde K$ bounds how much this difference can grow per kilometre.
If $\widetilde K=0$, the change in untreated outcomes due to the
spatial loadings is the same across units.

\begin{proposition}[Spatial bound on counterfactual reconstruction error]
\label{prop:spatial_bound}
Suppose that the untreated outcomes satisfy \eqref{eq:factor_model}, the
weights $W$ satisfy \eqref{eq:simplex}, and
Assumption~\ref{ass:lipschitz} holds. Then the spatial part in
\eqref{eq:R_centred} satisfies
\begin{equation}
\Big|f(s_1)-\sum_{j\in\mathcal D}w_jf(s_j)\Big|
\leq
\widetilde K\,\bar d_W .
\label{eq:R_bound_average}
\end{equation}
\end{proposition}

Proposition~\ref{prop:spatial_bound} uses only how far the donors are from
the treated unit, and the bound cannot be improved without further
assumptions (Appendix~\ref{app:proof_spatial_bound}). However, when the
spatial part changes smoothly with location, it also matters where the
donors are. In particular, donors on opposite sides of the treated unit
can offset each other, and the following proposition shows that the
first-order error depends on the weights only through the barycentre
$\bar s_W$.

\begin{proposition}[Second-order spatial bound]
\label{prop:second_order}
Suppose that \eqref{eq:factor_model} and \eqref{eq:simplex} hold, and that
$f$ is twice differentiable on an open set containing the line
segments joining $s_1$ to each $s_j$ with $w_j>0$. Suppose that
$\|\nabla^2 f(s)\|_{\mathrm{op}}\leq H$ along these segments
(Appendix~\ref{app:proof_second_order}). Then
\begin{equation}
\Big|f(s_1)-\sum_{j\in\mathcal D}w_jf(s_j)\Big|
\leq
\underbrace{\|\nabla f(s_1)\|\,
\|s_1-\bar s_W\|}_{\text{position of the barycentre}}
+
\underbrace{\frac{H}{2}\sum_{j\in\mathcal D}w_jd_{1j}^2}_{\text{distance of the donors}} .
\label{eq:second_order_bound}
\end{equation}
\end{proposition}

We refer to $H$ as the smoothness bound. The larger $H$, the faster the
gradient of $f$ can change along the segments, and the less smooth $f$ is.
Unlike Assumption~\ref{ass:lipschitz}, a finite $H$ rules out kinks in $f$.

Consider again the two synthetic controls in
Figure~\ref{fig:geography-synthetic}. Since the total weight assigned
to donors at each distance is the same in both panels, we obtain the
same bound in Proposition~\ref{prop:spatial_bound}. For the same reason,
the second term in \eqref{eq:second_order_bound} is unchanged.
When $\bar s_W=s_1$, the synthetic control reproduces
any linear spatial trend in the change in untreated outcomes.
In this case, by \eqref{eq:geo-distance-decomposition}, the bound
on the remainder is $H/2$ times the dispersion of the donors around
their barycentre. 

\subsubsection{Interference}
\label{subsec:interference}

In this subsection, we bound
the spillover and we combine it with the bounds of
Section~\ref{subsec:spatial_regular} into a region for $\tau$.

Let $g_j=T_1^{-1}\sum_{t>T_0}g_{jt}$ be the average spillover on
donor $j$. For a donor, we denote its exposure by
\begin{equation}
q_j
=
E_j(Z)
=
\mathbf 1\left\{
\min_{k\in\mathcal N_1}d_{kj}\leq r
\right\},
\qquad j\in\mathcal D,
\label{eq:exposure_indicator}
\end{equation}
so that, by Assumption~\ref{ass:bounded_interference}, $g_j=0$ if
donor $j$ lies farther than $r$ from every treated unit. We allow
spillovers within this range to vary in sign and magnitude.
The binary indicator, as in the distance cutoff in Example~1 of
\citet{cao_dowd_2019_scm_spillover_effects}, identifies the potentially
exposed donors. 

\begin{assumption}[Bounded spillover]
\label{ass:spillover}
There exists a constant $\Gamma\geq0$ such that $|g_j|\leq\Gamma$ for every
exposed donor, that is,
\begin{equation}
|g_j|\leq\Gamma\, q_j,
\qquad j\in\mathcal D.
\label{eq:spillover_bound}
\end{equation}
\end{assumption}

Assumption~\ref{ass:spillover} bounds the size of the average spillover on
the exposed donors, in units of the outcome, and leaves its sign and its
variation across donors free. For instance, a decaying spillover with the distance satisfies Assumption~\ref{ass:spillover}. 
For given weights, we define the weighted exposure
as
\begin{equation}
Q_r(W)
=
\sum_{j\in\mathcal D}w_jq_j,
\label{eq:weighted_exposure}
\end{equation}
which is the share of the synthetic control that comes from exposed
donors. Under Assumption~\ref{ass:spillover}, the weighted spillover
$G(W)=\sum_jw_jg_j$ satisfies
\begin{equation}
|G(W)|
\leq
\Gamma\,Q_r(W).
\label{eq:S_bound}
\end{equation}
which represents the maximum spillover that may affect the counterfactual estimation with synthetic control in this context.
In our application to the Amazon, the treated municipalities enter a list
of priority municipalities that face stricter enforcement.
Deforestation may move to the neighbouring municipalities, or the
neighbours may deforest less to avoid enforcement. Holding the
reconstruction error fixed, the first type of spillover lowers the
estimate of the effect and the second raises it. If the intervention
reduces deforestation, the former can therefore exaggerate the
estimated reduction.
Assumption~\ref{ass:spillover} allows both, and by \eqref{eq:S_bound} the
error is at most $\Gamma$ times the weight on exposed donors.

\subsubsection{Identification region}
\label{subsec:partial_identification}

Propositions~\ref{prop:spatial_bound} and~\ref{prop:second_order} bound the
spatial part of the reconstruction error, while \eqref{eq:S_bound}
bounds the contribution of spillovers. For the residual part in
\eqref{eq:R_centred}, we need a separate assumption.

Let $U(W)$ denote the residual part in \eqref{eq:R_centred}.

\begin{assumption}[Residual post-treatment stability]
\label{ass:residual}
For the weights $W$ used to construct the estimate and a given value
$\gamma(W)\geq0$, we have $|U(W)|\leq\gamma(W)$.
\end{assumption}

We do not need a perfect pre-treatment fit here. For instance,
if the untreated outcome of the treated unit exceeds that of its
synthetic control by the same amount in every period, subtracting
$\bar R_0(W)$ removes this difference. Appendix~\ref{app:proof_rho}
gives sufficient conditions for Assumption~\ref{ass:residual}.

When the choice of $W$ depends on post-treatment outcomes, the
restriction must hold at the resulting weights. One sufficient
condition is that it holds for every vector of weights the procedure
can return (Appendix~\ref{app:proof_partial_id}).
In practice, we use placebo estimates on distant donors to obtain a
reference value for $\gamma(W)$ (Appendix~\ref{app:geo-calibration}).
The identification region is conditional on the restriction that the
chosen value bounds the residual error of the treated unit.

We consider the synthetic control estimator of $\tau$,
\begin{equation}
\widehat\tau(W)
=
\frac{1}{T_1}\sum_{t>T_0}
\left(
Y^{obs}_{1t}
-
\sum_{j\in\mathcal D}w_jY^{obs}_{jt}
\right),
\label{eq:tau_hat}
\end{equation}
and let $c(W)=\widehat\tau(W)-\bar R_0(W)$. Subtracting the average
pre-treatment gap, we obtain
\[
  c(W)-\tau=\bar R_1(W)-\bar R_0(W)-G(W).
\]

\begin{proposition}[Total error and identification region]
\label{prop:total_error}
\label{prop:partial_id}
Suppose that \eqref{eq:factor_model}, \eqref{eq:simplex},
Assumptions~\ref{ass:bounded_interference}, \ref{ass:residual} and
\ref{ass:spillover}, and the conditions of
Proposition~\ref{prop:second_order} hold. Let
\begin{equation}
B(W)=
\underbrace{\|\nabla f(s_1)\|\,\|s_1-\bar s_W\|
+\frac H2\sum_{j\in\mathcal D}w_jd_{1j}^2}_{\text{spatial}}
+\underbrace{\gamma(W)}_{\text{residual}}
+\underbrace{\Gamma\,Q_r(W)}_{\text{spillover}}.
\label{eq:partial_id_B}
\end{equation}
Then
\begin{equation}
\left|c(W)-\tau\right|\leq B(W),
\qquad\text{so that}\qquad
\tau\in\left[c(W)-B(W),\;c(W)+B(W)\right].
\label{eq:partial_id}
\end{equation}
\end{proposition}

For a single treated unit, the region is sharp when
the residual restriction is imposed at the weights
used to construct the estimate. In particular, for
given values of the gradient norm and the smoothness
bound, every value in the region is compatible with
the observed data and the assumptions of
Proposition~\ref{prop:partial_id}
(Appendix~\ref{app:proof_partial_id}).
If we impose only Assumption~\ref{ass:lipschitz} on $f$, we replace
the spatial term in \eqref{eq:partial_id_B} by $\widetilde K\bar d_W$
(Proposition~\ref{prop:spatial_bound}). The other two terms remain
unchanged. We give the proof in Appendices~\ref{app:proof_total_error}
and~\ref{app:proof_partial_id}.

Table~\ref{tab:bound_terms} relates each term of $B(W)$ to the weights.
Even when two synthetic controls have the same barycentre, the
dispersion of the donors and their weighted exposure may differ.
\begin{table}[t]
\centering
\caption{Components of the half-width $B(W)$ in
Proposition~\ref{prop:partial_id}.}
\label{tab:bound_terms}
\small
\begin{tabular}{@{}>{\raggedright\arraybackslash}p{0.24\textwidth}>{\raggedright\arraybackslash}p{0.41\textwidth}>{\raggedright\arraybackslash}p{0.26\textwidth}@{}}
\toprule
Source of error & Feature of the synthetic control & Term in $B(W)$\\
\midrule
Spatial, first order & Distance from the barycentre to the treated unit &
$\|\nabla f(s_1)\|\,\|s_1-\bar s_W\|$\\[4pt]
Spatial, remainder & Weighted mean of the squared donor distances &
$\frac{H}{2}\sum_{j\in\mathcal D}w_jd_{1j}^2$\\[4pt]
Residual & Imbalance in covariates and non-spatial loadings, and
differences in idiosyncratic shocks & $\gamma(W)$\\[4pt]
Spillovers & Total weight assigned to potentially exposed donors &
$\Gamma\,Q_r(W)$\\
\bottomrule
\end{tabular}
\end{table}

Consider again panel~(b) of Figure~\ref{fig:geography-synthetic}.
Suppose that we assign a total weight $\omega$ to the two
municipalities 2~km from the treated unit and $1-\omega$ to those
5~km away, dividing the weight equally within each pair.
For any $\omega\in[0,1]$, we reproduce the location of the
treated unit, while the dispersion of the donors decreases from
25 to 4~km$^2$ as $\omega$ increases from zero to one.
However, if spillovers extend up to $r=3$~km, we have
$Q_r(W)=\omega$.

To assess how the two changes affect the width of the
identification region, we consider the same residual bound
$\gamma$ for all values of $\omega$. Since $\bar s_W=s_1$,
we obtain
\[
  B(W)
  = \frac{H}{2}\{4\omega+25(1-\omega)\}
    + \gamma + \Gamma\omega
  = \frac{25H}{2}+\gamma
    + \omega\left(\Gamma-\frac{21H}{2}\right).
\]
Thus, assigning more weight to the closer municipalities
narrows the identification region if and only if
$\Gamma<21H/2$.
In Appendix~\ref{app:proof_tradeoff}, we derive the corresponding
condition for two synthetic controls that reproduce the location
of the treated unit and have the same residual bound, when the
one with less dispersed donors assigns more weight to potentially
exposed donors.

In Section~\ref{sec:spscm}, we determine how closely we can reproduce
the location of the treated unit without increasing the total weight
that canonical SCM assigns to potentially exposed donors. 



\section{The Spatial-and-Spillover Synthetic Control}
\label{sec:spscm}


The results in Section~\ref{subsec:spatial_structure} suggest
that we may improve the reconstruction of the spatial component
of the untreated outcomes by reproducing the location of the
treated unit. However, the extent to which a displacement of
the synthetic control affects the estimation error depends on
the direction of the spatial gradient, which is generally unknown.

To see this, suppose that $f(s)=b_0+b^\top s$. In this case,
the spatial component of the estimation error is
$b^\top(s_1-\bar s_W)$. For instance, if the untreated outcomes
vary only along the east--west direction, a displacement of
the synthetic control towards the north or the south does not
affect the reconstruction of this component. For a given
magnitude of the gradient, the largest absolute spatial error
over all possible directions is
\[
  \sup_{\|b\|=L}
  \left|b^\top(s_1-\bar s_W)\right|
  = L\|s_1-\bar s_W\|.
\]
Thus, by bringing the barycentre as close as possible to the
treated unit, we minimise the largest spatial error that may
arise from a linear trend of a given magnitude, irrespective
of its direction. 
We therefore propose the spatial-and-spillover synthetic control
(2S-Synth). We first reproduce the location of the treated unit
as closely as possible without increasing the weight assigned
by canonical SCM to potentially exposed donors. Among the
synthetic controls satisfying these requirements, we choose
the one that best reproduces the pre-treatment outcomes.


\subsection{The estimator}
\label{subsec:estimator}

Let $\Delta$ be the set of weights that satisfy \eqref{eq:simplex}, and let
$\widehat W_{\mathrm{SCM}}$ be the canonical SCM weights in
\eqref{eq:scm_weights}. 
When \eqref{eq:scm_weights} has several solutions,
we select the one with the smallest Euclidean norm.
In a spatial context, we are interested in reproducing the location of the treated unit without increasing
the weight assigned by canonical SCM to potentially
exposed donors. This choice is related to the choice of the working range $r$, and it should draw on the knowledge of the intervention and of how
its effects may reach neighbouring units. Additionally, when multiple ranges are plausible, or the intervention knowledge is limited, we can use the donor outcomes to guide the choice. 
We can rearrange the localization problem as: 
\begin{equation}
p^*=\bar s_{W^\circ},
\qquad
W^\circ\in
\arg\min_{W\in\Delta}\;
\lVert s_1-\bar s_W\rVert
\quad\text{subject to}\quad
Q_r(W)\leq Q_r(\widehat W_{\mathrm{SCM}}).
\label{eq:pstar}
\end{equation}
The set of feasible barycentres is compact and convex
and contains the barycentre of canonical SCM.
Hence, the projection $p^*$ of $s_1$ onto this set
is unique, even when the weights $W^\circ$ are not.

Without the exposure constraint, we can reproduce
the location of the treated unit whenever $s_1$
lies in the convex hull of the donor locations.
However, doing so may require assigning more weight
to potentially exposed donors than canonical SCM.
In this case, $p^*\neq s_1$ even though the treated
unit lies inside the convex hull.

Then, the 2S-Synth weights solve
\begin{equation}
\widehat W_{\mathrm{2S}}
\in
\arg\min_{W\in\Delta}\;
\lVert X_1-X_0W\rVert_2^2
\label{eq:twos_problem}
\end{equation}
subject to
\begin{align}
\bar s_W
&=
p^*,
\label{eq:spscm_position_constraint}
\\
Q_r(W)
&\leq
Q_r(\widehat W_{\mathrm{SCM}}).
\label{eq:spscm_exposure_constraint}
\end{align}
Since $W^\circ$ satisfies both constraints, the problem always has a
solution. In words, 2S-Synth is canonical SCM restricted to the weights
whose barycentre is as close to the treated unit as possible and whose
exposure is no larger than that of canonical SCM. 

When $p^*=s_1$, the linear term in the spatial error vanishes for
any $\nabla f(s_1)$. Otherwise, we minimise the bound on its absolute
value in Proposition~\ref{prop:partial_id} subject to
\eqref{eq:spscm_exposure_constraint}.
For a given range $r$ and bound $\Gamma$, the
exposure constraint ensures that the largest absolute
contribution of spillovers allowed by
Assumption~\ref{ass:spillover} is no greater than
for canonical SCM. 
While we minimise the distance between the treated
unit and its synthetic control, we place no restriction
on the dispersion of the donors around their
barycentre. For instance, donors on opposite sides
of the treated unit may reproduce its location exactly
even when they are far from it. By
\eqref{eq:geo-distance-decomposition}, the resulting
increase in dispersion may offset the reduction in
the first-order term of the spatial bound. Whether
2S-Synth improves the reconstruction of the spatial
component therefore depends also on the smoothness of the spatial confounding factor $f$, we further investigate how 2S-Synth perform in these cases in Section~\ref{sec:simulations}.
Choosing to solve a constrained problem may affect the pre-treatment fit because we are minimizing
the same criterion as in canonical SCM over a subset
of the simplex, thus
\[
\lVert X_1-X_0\widehat W_{\mathrm{2S}}\rVert_2^2
-
\lVert X_1-X_0\widehat W_{\mathrm{SCM}}\rVert_2^2
\geq 0.
\]
The loss of fit may be substantial for treated units
located on a coast or at the border of the study area.
Suppose, for instance, that $s_1$ lies outside the
convex hull of the donor locations and that the
exposure constraint does not bind. In this case,
$p^*$ lies on the boundary of the convex hull.
Only donors on the face containing $p^*$ can receive
positive weight. If this face is a segment containing
only two donors, their weights are entirely determined
by the location of $p^*$, irrespective of their
pre-treatment outcomes. On this purpose, 
Appendix~\ref{app:prop99} illustrates this case with Proposition~99,
where California lies outside the convex hull of the donor states.
To assess the cost of reproducing the location of
the treated unit, we therefore compare the
pre-treatment fit of the two estimators. Whether
the gain in the reconstruction of the spatial
component compensates for a possible increase in
the residual error is one of the questions we
address in Section~\ref{sec:simulations}.

On a computational side, we solve \eqref{eq:pstar} and \eqref{eq:twos_problem}
using \texttt{quadprog}, minimising the squared distance
in \eqref{eq:pstar}. We add a small ridge penalty
$\rho\|W\|_2^2$ to ensure strict convexity and, for
canonical SCM, to approximate the minimum norm solution.
If \eqref{eq:spscm_position_constraint} cannot be imposed
exactly, we allow for a small tolerance on each coordinate.

\label{subsec:implementation}

\subsection{Estimating the ATT with multiple treated units}
\label{subsec:effect_estimation}


For each $i\in\mathcal N_1$, we construct a synthetic control
with weights $\widehat W_i=(\widehat w_{ij})_{j\in\mathcal D_i}$.
The gap between unit $i$ and its synthetic control in period
$t>T_0$ is
\begin{equation}
  \widehat\tau_{it}
  =Y_{it}^{\mathrm{obs}}
   -\sum_{j\in\mathcal D_i}\widehat w_{ij}Y_{jt}^{\mathrm{obs}}.
  \label{eq:unit_time_effect}
\end{equation}
We first average these gaps over the post-treatment periods
and then over the treated units,
\begin{align}
  \widehat\tau_i
  &=\frac{1}{T_1}\sum_{t>T_0}\widehat\tau_{it},
  \label{eq:unit_average_effect}\\
  \widehat{\mathrm{ATT}}
  &=\frac{1}{n_T}\sum_{i\in\mathcal N_1}\widehat\tau_i .
  \label{eq:spscm_att}
\end{align}
To estimate the ATT in \eqref{eq:att_multiple}, we centre
each unit's post-treatment gap by subtracting its average
pre-treatment gap. The resulting estimate is
\[
  c_{\mathrm{ATT}}
  =\widehat{\mathrm{ATT}}
   -\frac{1}{n_T}\sum_{i\in\mathcal N_1}
      \bar R_{i0}(\widehat W_i).
\]

For each treated unit, we measure donor distances from $s_i$
and compute the barycentre
$\bar s_i=\sum_{j\in\mathcal D_i}\widehat w_{ij}s_j$.
 If several synthetic controls use donor $j$,
its spillover therefore enters the error of $c_{\mathrm{ATT}}$
with coefficient $-n_T^{-1}\sum_{i\in\mathcal N_1}\widehat w_{ij}$,
where we set $\widehat w_{ij}=0$ for $j\notin\mathcal D_i$.

Under the conditions of Proposition~\ref{prop:partial_id},
let $H$ be the smoothness bound of $f$ along the segments joining
each treated unit to its donors, and let $\gamma_{\mathrm{ATT}}$
bound the absolute mean residual error
$\bigl|n_T^{-1}\sum_{i\in\mathcal N_1}U_i\bigr|$.
The ATT then belongs to the identification region
$[c_{\mathrm{ATT}}-B_{\mathrm{ATT}},
  c_{\mathrm{ATT}}+B_{\mathrm{ATT}}]$, where
\begin{equation}
  B_{\mathrm{ATT}}
  =\frac{1}{n_T}\sum_{i\in\mathcal N_1}
   \left\{
     \|\nabla f(s_i)\|\,\|s_i-\bar s_i\|
     +\frac{H}{2}\sum_{j\in\mathcal D_i}\widehat w_{ij}d_{ij}^2
     +\Gamma Q_{r,i}(\widehat W_i)
   \right\}
   +\gamma_{\mathrm{ATT}} .
  \label{eq:att_region}
\end{equation}
The semi-amplitude region for the ATT is derived by the average of the spatial and interference contamination  semi-amplitudes, therefore
we obtain the spatial term and the spillover term in $B_{\mathrm{ATT}}$ by averaging
the unit-specific bounds. 
\subsection{Sensitivity analysis}
\label{sec:sensitivity}

To construct the identification region in
Proposition~\ref{prop:partial_id}, 
we are required to specify some range and magnitude for the spillovers, the shape and smoothness of the spatial component and an upper bound for the residual error.
Some of these quantities may be restricted by the empirical knowledge of the researcher, as in the case of the spillover range $r$, but for other quantities it may be beneficial to use the observed
outcomes of the donors to obtain reference values
for some of them.

Consider first the spillovers. We assume that donors
farther than $r_{\max}$ from any treated unit are
unaffected by the intervention. Using their outcomes,
we may estimate a factor model to predict the untreated
outcomes of the remaining donors. We then average
the prediction errors over rings of distance from
the nearest treated unit. We use the resulting
estimates to select a working range $\widehat r$
and obtain a reference value $\Gamma^+$ for the
magnitude of the spillovers
(Appendices~\ref{app:diagnostics}
and~\ref{app:geo-calibration}).
Since spillovers may differ in magnitude and sign
within a ring, these estimates may understate the
spillover received by individual donors, yet it is giving a practical measure of the spillover diffusion over an area. As a drawback, this construction is assuming that the spillover is expanding in every direction, but it can be relaxed by allowing for different specifications of the interference. 
Another use of the distant donors is the quantification of the reconstruction error $\gamma(W)$. In doing so, we follow a reasoning similar to the placebo inference approach proposed by \cite{abadie2010synthetic} for the synthetic control inference. We treat each distant donor in turn as a placebo unit and regress the centred placebo estimates on their displacements, as described below. We then use the
90th percentile of the absolute residuals of this regression as a reference value
for $\gamma(W)$ (Appendix~\ref{app:geo-calibration}).

When $\bar s_W\neq s_1$, we additionally need to
specify $\|\nabla f(s_1)\|$. Under a linear spatial
trend, the spatial component of each placebo estimate
is the inner product of the gradient and the
displacement of its synthetic control. This suggests
regressing the centred placebo estimates on the
corresponding displacements and using the norm of
the estimated slope as a reference value for
$\|\nabla f(s_1)\|$. We discuss the conditions
under which this procedure recovers the gradient
in Appendix~\ref{app:proof_placebo}.

Moreover, for given values of $r$, $\gamma(W)$ and
$\|\nabla f(s_1)\|$, we may assess the sensitivity of
our results to the smoothness restriction on $f$
and to the magnitude of the spillovers. For a given degree of spatial smoothness, the breakdown
frontier indicates how large the spillovers on the donors
would have to be for the identification region to include
zero. We can then assess whether spillovers of this
magnitude are plausible in the context of the intervention
(Appendix~\ref{app:geo-frontier}).
\section{Simulation study}
\label{sec:simulations}

In the example of Figure~\ref{fig:geography-synthetic},
we can reproduce the location of the treated municipality
without any loss of pre-treatment fit. Yet, in observational situations, the
two objectives may be difficult to reconcile.
In this section we compare the performances of 2S-Synth and SCM in order to study what are the configurations in which a closer match in synthetic control location may improve the estimation of the treatment effect, despite the possible loss of pre-treatment fit. 
We vary the spatial configuration of the dataset, varying the shape and the intensity of the spatial confounding and the range and the magnitude of the spillovers. We also test different lengths for the pre-treatment period, as \cite{abadie2021using} and \cite{ferman2021synthetic} discuss how the different pre-treatment lengths may affect reconstruction bias.  

 \subsection{Design}
\label{subsec:dgp}

We place $15\times15$ units on a regular grid, 5~km apart. In each
replication, we draw one treated unit at random among those at least
15~km from the border and use the remaining units as donors, with
two exceptions discussed below. Untreated outcomes follow
\eqref{eq:factor_model} with a spatial and a non-spatial factor,
an observed covariate and an idiosyncratic shock. The treatment
effect is $\tau=2$ in each of the five post-treatment periods.

We consider 13 scenarios, summarised, with practical examples, in
Table~\ref{tab:geo-scenarios}. We first vary how much the
pre-treatment outcomes reveal about the spatial loading of each
unit. To this end, we vary the length of the pre-treatment period,
the variance of the idiosyncratic shocks and the dynamics of the
spatial factor. In particular, we consider a stationary process,
a random walk and a factor that varies little before treatment
and shifts thereafter.
We also vary the geographical distribution of the spatial loadings.
Besides the linear gradient in Figure~\ref{fig:geography-synthetic},
we consider a curved surface and a peak at the location of the
treated unit. We also consider two scenarios in which
the spatial loading is zero.
Finally, we fix the treated unit on the border of the grid and
vary the composition of the donor pool, keeping its size constant.
The treated unit lies on the boundary of the convex hull of the
donor locations in one case and 5~km outside it in the other.

\begin{table}[htbp]
\centering
\caption{Simulation scenarios and motivation.}
\label{tab:geo-scenarios}
\small
\setlength{\tabcolsep}{4pt}
\begin{tabular*}{\linewidth}{@{\extracolsep{\fill}}%
>{\raggedright\arraybackslash}p{.205\linewidth}%
>{\raggedright\arraybackslash}p{.335\linewidth}%
>{\raggedright\arraybackslash}p{.415\linewidth}@{}}
\toprule
Scenario & Design & Motivation \\
\midrule
1. Clean pre-period &
We observe 30 periods with low noise. The spatial factor is stationary and its loading varies linearly over space. &
Synthetic California closely tracks cigarette sales before Proposition~99
\citep{abadie2010synthetic}.  \\
\addlinespace
2--5. Visible factor &
We retain the stationary factor, use a steeper gradient and vary the
length of the pre-treatment period and the noise level. &
Both the number of observations and the variance of the shocks affect
how much we can learn about the factor loadings from past outcomes
\citep{abadie2021using}. \\
\addlinespace
6--7. Short, noisy pre-period &
The spatial factor follows a random walk. The loading varies linearly
over space or peaks at the treated unit. &
At the peak, donors on opposite sides can reproduce the location of
the treated unit, but all have a lower loading. \\
\addlinespace
8--9. Post-treatment shock &
The spatial factor varies little before treatment and shifts thereafter.
The loading follows a linear gradient or a curved surface. &
In their study of the Kansas tax cuts,
\citet{ben2021}
discuss a drought that may also have affected economic activity.
Its effects may vary across states. \\
\addlinespace
10--11. Treated unit on the border &
With the shock and linear gradient of scenario~8, we place the treated
unit on the boundary of the donor convex hull or 5~km outside it. &
Despite the close fit in the California study, no choice of weights can
reproduce California's location (Section~\ref{subsec:spatial_structure}). \\
\addlinespace
12--13. No spatial confounding &
We set the spatial loading to zero and vary the noise level. &
We assess the cost of matching locations when they convey no information
about untreated outcomes. \\
\bottomrule
\end{tabular*}
\par\smallskip
\begin{minipage}{\linewidth}\footnotesize
Table~\ref{tab:sim_design} in Appendix~\ref{app:sim_design} reports the
parameters of each scenario. In scenarios 1, 6--9 and 12--13 we also
allow for spillovers.
\end{minipage}
\end{table}

In seven of the 13 scenarios, we also allow the intervention to
affect neighbouring units, as might occur in presence of spillovers, In our application, we may observe that stricter enforcement
in a priority municipality displaced deforestation to its neighbours
\citep{cisneros2015naming}. We compare the absence of spillovers
with two cases in which a donor at distance $d$ receives
$\Gamma(1-d/r)_+$, with $(\Gamma,r)=(1,20~\mathrm{km})$ or
$(3,10~\mathrm{km})$.

Overall, we consider 27 designs with 100 replications each.
Appendix~\ref{app:sim_design} describes the data-generating process
in detail, and Table~\ref{tab:sim_design} reports the parameter
values for each scenario.

\subsection{Estimators and measures}
\label{subsec:sim_estimators}

We compare canonical SCM and 2S-Synth on the same simulated panels.
For each panel, we estimate the range of interference and determine
how closely we can reproduce the location of the treated unit without
increasing the total weight assigned by SCM to donors within this range.
Among the weights attaining this location and satisfying the exposure
constraint, we choose those that best reproduce the pre-treatment
outcomes. We also consider a procedure that uses placebo estimates on
distant donors to choose between the two estimators. Appendix~\ref{app:simulations}
describes the procedure and reports the results for restricted SCM.

For each estimator, we compute the mean squared error (MSE) of the
centred estimate $c(W)$ in Proposition~\ref{prop:partial_id}. Since we
observe the untreated outcomes in the simulations, we can also assess
how much of the difference in MSE is due to the reconstruction of the
spatial component. Let $S$ and $U$ denote the spatial and residual parts
of \eqref{eq:R_centred}, respectively, and let $G$ denote the weighted
spillover. For given weights, $c(W)-\tau=S+U-G$, so that
\[
  \mathrm{MSE}(W)=\overline{S^2}+\overline{U^2}+\overline{G^2}
                   +2\overline{(SU-SG-UG)},
\]
where the bars denote averages over replications.

\subsection{Results}
\label{subsec:sim_results}

\begin{figure}[htbp]
\centering
\includegraphics[width=\linewidth]{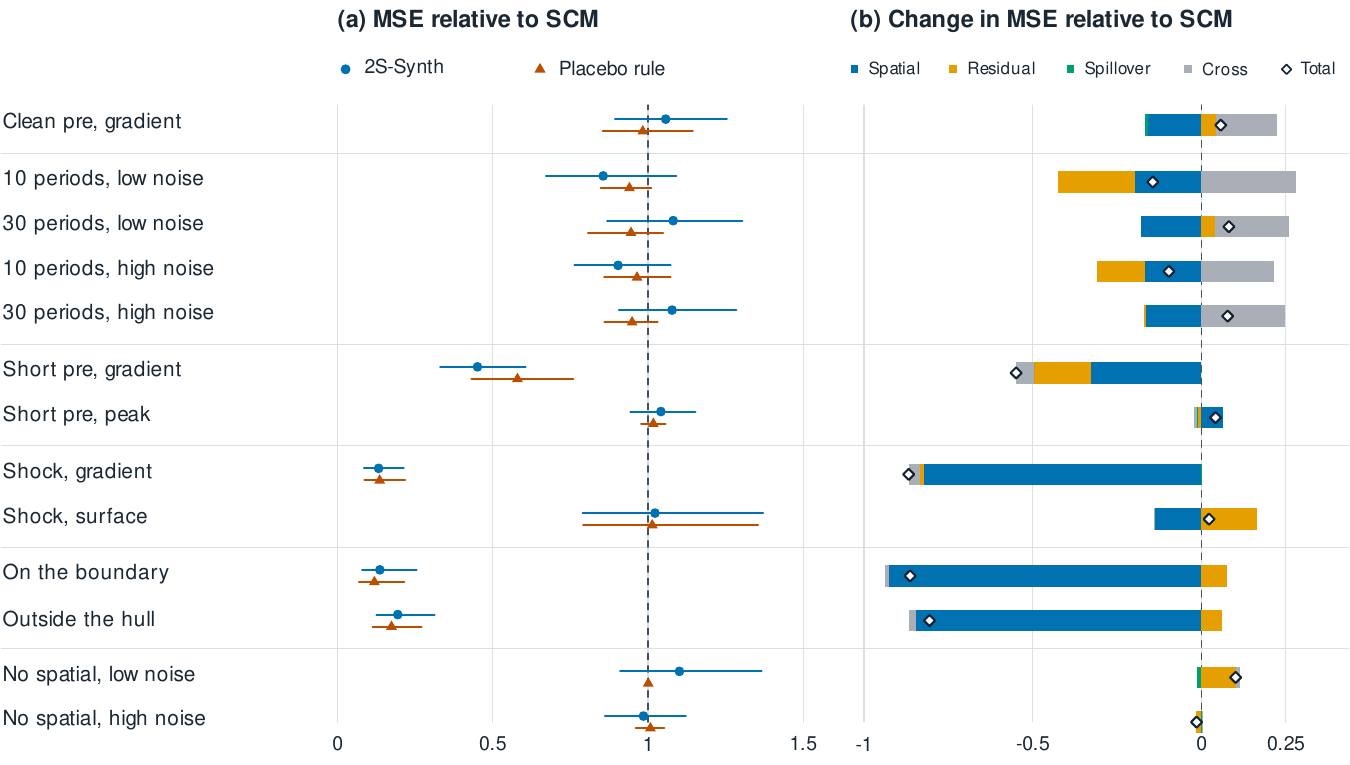}
\caption{Mean squared error of the centred estimate. Panel~(a) reports
ratios to canonical SCM with 95\% paired bootstrap intervals. In
panel~(b) we subtract each component of the MSE of SCM from the
corresponding component for 2S-Synth and divide by the MSE of SCM.
The diamond gives the sum of the four differences on this scale.
We give equal weight to the spillover settings within each scenario.}
\label{fig:sim_ratio}
\label{fig:sim_decomposition}
\end{figure}

Consider first the two scenarios in which the spatial factor changes
little before the intervention and shifts afterwards
(Figure~\ref{fig:sim_ratio}). With a linear gradient, the barycentre of
canonical SCM is on average 16.5~km from the treated unit. With 2S-Synth
the two locations coincide up to numerical precision and the spatial
component of the error vanishes. This accounts for most of the reduction
in MSE, from 1.068 to 0.141. With a curved surface, we reduce the mean
distance between the two locations from 20.4~km to less than 30~metres.
However, the reduction in $\overline{S^2}$, from 0.138 to 0.098, is
offset by an increase in $\overline{U^2}$, from 0.138 to 0.185.

With a short and noisy pre-treatment period, the MSE ratio is 0.45
on a gradient and 1.04 on a peak. Even if we reproduce its location exactly,
no convex combination of the donors can reproduce its loading.
Conversely, when the spatial factor varies repeatedly over a long
pre-treatment period, SCM already reproduces much of the spatial
variation. For instance, in the clean pre-treatment scenario,
$\overline{S^2}$ is only 0.012 with SCM. Although this term vanishes with
2S-Synth, the MSE increases from 0.076 to 0.080. In the absence of
spatial confounding, the MSE ratios are 1.10 and 0.99 for low and high
noise, respectively.

The MSE ratio is 0.14 on the boundary of the donor
convex hull and 0.19 outside it, despite a poorer
pre-treatment fit in both cases. Outside the hull,
the mean pre-treatment root mean squared error rises
from 0.21 to 0.56, while the mean displacement falls
from 30~km to 5~km and $\overline{S^2}$ from 1.864
to 0.125.

\par\begingroup\clubpenalty=10000 \widowpenalty=10000 The contribution of $\overline{G^2}$ to the difference in MSE is
generally small, even when spillovers affect both estimators. On the
peak, for instance, $\overline{G^2}$ is
0.610 for SCM and 0.576 for 2S-Synth. However, if we
underestimate the range of interference, we may increase the weight
assigned to donors within the true range even when we reduce it
within the estimated range (Appendix~\ref{app:sim_results}).\par\endgroup

The placebo procedure selects 2S-Synth in 83\% of the replications
with a post-treatment shock on a gradient and in 8\% of those without
spatial confounding, this is coherent with the scenarios in which we expect 2S-Synth may be helpful. With a short and noisy series on a gradient, the
MSE ratio increases from 0.45 for 2S-Synth to 0.58 for the procedure.

Finally, we evaluate the second-order region of
Proposition~\ref{prop:partial_id} for 2S-Synth. We use the gradient
and the smoothness bound from the data-generating process, and
calibrate the residual term on the placebo estimates of distant
donors, net of their linear spatial component, and the spillover term
on distance rings. Across the 27 designs the region includes the true
effect in \smTabSoTau\% of the replications and excludes zero in \smSoExclZero\%.
With a post-treatment shock,
the region excludes zero in \smSoExclZeroShockGrad\% of
the replications on a gradient and in \smSoExclZeroShockSurf\% on a curved surface.
These are empirical inclusion frequencies. Appendix~\ref{app:sim-bounds}
examines how they depend
on the spatial restrictions and the calibration of the other terms.
\section{Listing municipalities to curb deforestation in the Brazilian Amazon}
\label{sec:amazon}

 In December 2007, Presidential Decree No.~6,321
asked the Brazilian Ministry of the Environment to list the municipalities
of the Amazon where action against illegal deforestation had priority. The
first list, issued in January 2008, named $\appNtreatedAmazon$
municipalities, and further municipalities entered it in 2009 and 2011.
The eligibility criteria for being enrolled in the list were the
total deforested area, the area deforested over the previous three years,
and an increase in deforestation in at least three of the previous five
years \citep{assuncao2014getting}. Once listed, a municipality received
more help in monitoring and support for field operations by the federal environmental agency
(IBAMA), and the land owners faced stricter rules for licensing and land
registration. A first work of \citet{assuncao2019getting} find that the treatment has reduced
deforestation, possibly through monitoring and law enforcement. 
A previous report that preceded the article \citet{assuncao2014getting} estimate that
deforestation in 2008--2011 was about a third lower than it would have
been without the list. Using the same panel that we employ in this paper,
\citet{cisneros2015naming} estimate that the list reduced yearly
deforestation in the listed municipalities by about a quarter, with a range
of roughly 13--36\%. Since
environmental fines, land registration and rural credit explain little of
this reduction, they suggest that administrative disincentives and
reputational risk may drive it.

This case is an interesting deployment for our estimator and for the problem of the paper. First, the list selected
municipalities on their past deforestation, and in our panel the
municipalities with the largest forest loss lie along the southern and
eastern part of the forest (Figure~\ref{fig:amazon_map}). If the position
on this frontier shapes the deforestation path of a municipality, the
donors that share it are the never-listed municipalities next to the listed
ones, while donors in the west and north of the region may respond
differently to the shocks that followed 2008. Second, the law enforcement may spill from municipal borders in both directions. For example, a stricter control in a listed municipality may deter deforestation towards neighbours under less scrutiny. \citet{andrade2016spillover} estimate that
deforestation also fell, by about 15--36\%, in unlisted municipalities
close to a listed one, with smaller effects farther away, and
\citet{chagas2024spatial} find a significant reduction in neighbouring
unlisted municipalities with a spatial difference-in-differences design.

\subsection{Dataset}
\label{subsec:amazon_data}
We use the replication panel of
\citet{cisneros2015naming}, which harmonises municipalities to the 2007
boundaries and measures annual forest loss with the PRODES satellite series
of the Brazilian National Institute for Space Research (INPE). Their sample
keeps the municipalities with at least 10\% forest cover in 2002 and
complete data, which leaves $\appNmunAmazon$ municipalities observed from
2002 to 2012. Our outcome is the logarithm of one plus the hectares
deforested in the year. We chose a relative scale because deforestation
differs by orders of magnitude across municipalities, and because the
evaluations of the policy also work on a relative scale
\citep{assuncao2019getting}. The resulting treated set is made of  $\appNtreatedAmazon$
municipalities of the 2008 list ($\appNtreatedMTAmazon$ in Mato Grosso,
$\appNtreatedPAAmazon$ in Par\'a, $\appNtreatedROAmazon$ in Rond\^onia and
$\appNtreatedAMAmazon$ in Amazonas), and we estimate the effect separately
for each of them as in Section~\ref{subsec:effect_estimation}. With the list in 2008, we
have $\appTzeroAmazon$ pre-treatment years (2002--2007) and
$\appToneAmazon$ post-treatment years (2008--2012).

The donors are the municipalities that never entered the list.
$\appNlaterAmazon$ municipalities have been excluded from both the donor pool and the treated set, as they enter in the list between 2009 and 2012, and the $\appNmaranhaoAmazon$ never-listed
municipalities of Maranh\~ao, for a reason we explain below. After these
exclusions, the pool has $\appNdonorsAmazon$ donors. The set of treated
units $\mathcal N_1$ contains only the $\appNtreatedAmazon$ municipalities
of the 2008 list, and the ATT averages over them. However, the
municipalities listed between 2009 and 2012 can also transmit spillovers,
because their listing falls within our post-treatment period. Therefore,
when we measure exposure, we denote by $\mathcal A\supseteq\mathcal N_1$
the municipalities listed by 2012, and we compute the distance of each donor
from the nearest municipality in $\mathcal A$, using the reference points
of the municipalities. For the same reason, the ATT compares the observed
listing calendar with no listing at all, and it includes the effect of the
later listings on the municipalities in $\mathcal N_1$. Considering the donor pool,
$\appNexposedAmazon$ municipalities lie within $\appRmaxAmazon$~km of a listed
municipality and $\appNcleanAmazon$ lie beyond. The latter form the clean
group of the placebo diagnostics and of the spillover diagnostic.

\begin{figure}[t]
  \centering
  \includegraphics[width=\textwidth]{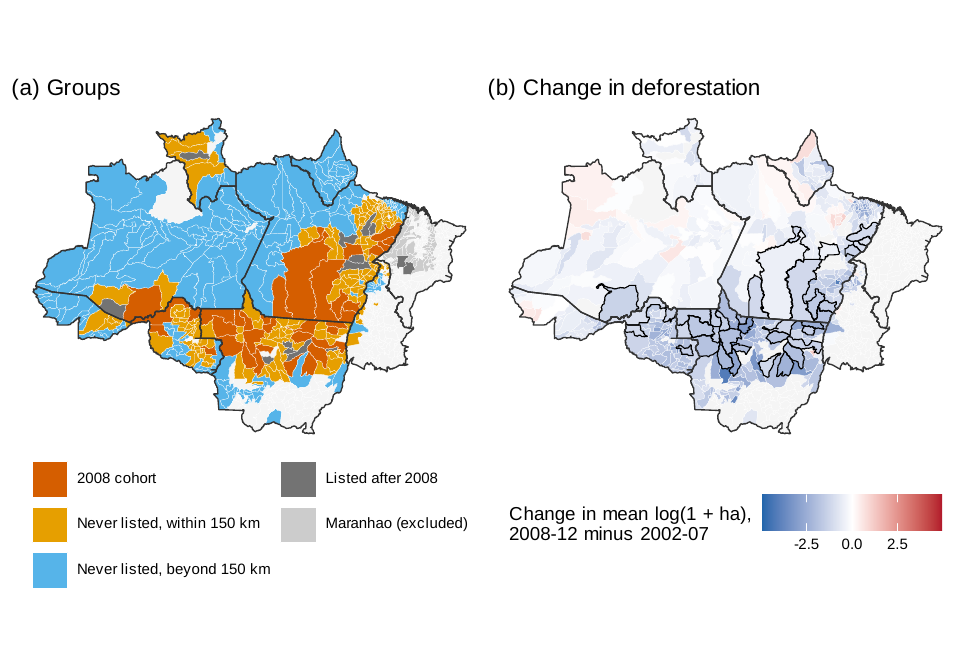}
  \caption{Municipalities in the panel of \citet{cisneros2015naming}. Panel
  (a): municipalities first listed in 2008, never-listed municipalities
  within $\appRmaxAmazon$~km of a municipality listed by 2012 and beyond it,
  municipalities listed after 2008 and never-listed municipalities of
  Maranh\~ao, both excluded. Panel (b): mean of
  $\log(1+\text{hectares deforested})$ in 2008--2012 minus its mean in
  2002--2007, for the units used in the analysis. In both panels, the lightest grey marks
  municipalities outside the panel, and black lines are state borders.
  }
  \label{fig:amazon_map}
\end{figure}

\begin{figure}[t]
  \centering
  \includegraphics[width=\textwidth]{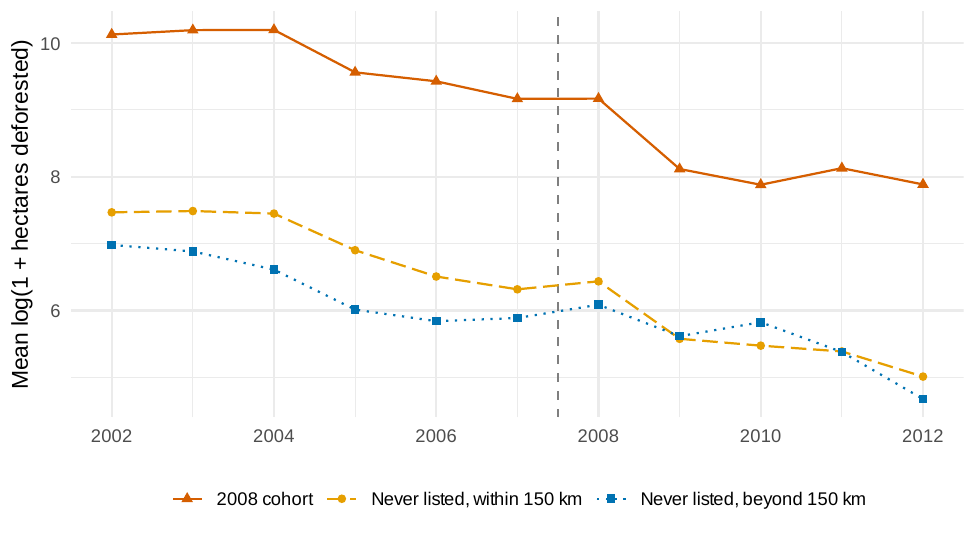}
  \caption{Mean of $\log(1+\text{hectares deforested})$ by group,
  2002--2012: the $\appNtreatedAmazon$ municipalities listed in 2008, the
  $\appNexposedAmazon$ never-listed municipalities within
  $\appRmaxAmazon$~km of a listed municipality and the $\appNcleanAmazon$
  beyond it. Unweighted means. The dashed line separates the pre-treatment
  years from the first listing.}
  \label{fig:amazon_outcome}
\end{figure}

Figure~\ref{fig:amazon_map} shows the groups and the change in
deforestation between the two periods. The treated municipalities form a
contiguous arc in Mato Grosso, southern Par\'a and Rond\^onia, while most
clean donors lie in the west and north of the region.
Figure~\ref{fig:amazon_outcome} reports the mean outcome by group. Before
2008, the treated municipalities deforested much more than both groups of
donors (mean log hectares $\appPreTreatedAmazon$, against
$\appPreExposedAmazon$ near the list and $\appPreCleanAmazon$ far from it),
and deforestation was already falling in all three groups. After 2008, the
mean falls to $\appPostTreatedAmazon$ for the treated, to
$\appPostExposedAmazon$ for the donors within $\appRmaxAmazon$~km and to
$\appPostCleanAmazon$ for the clean donors. In particular, the near and the
clean donors follow similar paths from 2009, while before that year the
donors that are close to treated deforested more. 

Three features of the data complicate the
analysis. First, many never-listed municipalities of
Maranh\~ao record no deforestation from 2002 to 2007 and then lose more
than a tenth of their area in a single year, in 2008 or 2009. All of them
lie at the eastern edge of the area monitored by PRODES, and after the jump
most of their remaining forest is covered by clouds. We read this pattern
as a change in the satellite coverage rather than as forest loss, although
we found no INPE document that describes it, and we exclude these
municipalities from the pool. In Appendix~\ref{app:amazon_maranhao} we repeat the analysis without this exclusion and we show how the results are sensitive to this choice. Second, the
pre-treatment period is short, with $\appTzeroAmazon$ years, and the
outcome of a single municipality is noisy, and it may be difficult to distinguish between the noise and the dynamics of the outcomes, so we may benefit from a regularized estimator. Finally,
the result may depend on the scale of the outcome, and
Appendix~\ref{app:amazon_scale} reports the results with deforestation as
a share of the municipal area.

\subsection{Results}
\label{subsec:amazon_results}

We apply canonical SCM and 2S-Synth separately to each municipality listed
in 2008, as described in Section~\ref{sec:spscm}. 

Table~\ref{tab:amazon_results} reports the estimates. With canonical SCM, we
find that mean log deforestation would have decreased by approximately 1.09
log points in the absence of the policy. The estimated effect of inclusion
in the list is therefore $\appCScmAmazon$ log points ($\appPctScmAmazon$\%).
This result is in line with the findings of \citet{assuncao2019getting} and
is similar in magnitude to the reduction of about one third estimated by
\citet{assuncao2014getting} for 2008--2011. When we use 2S-Synth,
deforestation in the synthetic controls decreases almost as much as in the
listed municipalities (approximately 1.53 and 1.55 log points,
respectively), leaving an estimated effect of $\appCTwoSAmazon$ log points.

\begin{table}[htbp]
\centering
\caption{Effects of inclusion in the 2008 priority list on
$\log(1+\text{hectares deforested})$, excluding Maranh\~ao.}
\label{tab:amazon_results}
\small
\resizebox{\textwidth}{!}{\begin{tabular}{lrrrrrrrrrc}
\toprule
 & $\widehat{\mathrm{ATT}}$ & $c_{\mathrm{ATT}}$ & RMSE & $\|s_i-\bar s_i\|$ & $\bar s_i=s_i$ & $Q_r$ & $D^{1/2}$ & Donors & Placebo & Region \\
 &  &  &  & (km) & (of $\appNtreatedAmazon$) &  & (km) & $w_j>0.001$ & $p$ & ($H=0$) \\
\midrule
SCM & -0.11 & -0.46 & 0.21 & 659 & 0 & 0.048 & 844 & 3.1 & $<$0.001 & $[-1.36,\ 0.44]$ \\
2S-Synth & 0.65 & -0.02 & 0.24 & 0 & 36 & 0.001 & 409 & 3.8 & 0.865 & $[-0.35,\ 0.30]$ \\
\bottomrule
\end{tabular}
}
\par\smallskip
\begin{minipage}{\textwidth}
\footnotesize
For the $\appNtreatedAmazon$ municipalities first listed in 2008,
$\widehat{\mathrm{ATT}}$ is the average post-treatment gap. To obtain
$c_{\mathrm{ATT}}$, we subtract each municipality's mean pre-treatment
gap before averaging. RMSE is the root mean squared pre-treatment gap
after subtracting its mean, averaged over the municipalities.
We report the mean distance $\|s_i-\bar s_i\|$ between each municipality
and the barycentre of its synthetic control, and the number of cases in
which this distance is less than or equal to 1~km ($\bar s_i=s_i$).
$Q_r$ is the mean weight on donors within $r=\appRAmazon$~km of any
municipality in $\mathcal A$. We average
$\sum_j\widehat w_{ij}d_{ij}^2$ over treated municipalities and report
its square root, $D^{1/2}$, where $d_{ij}$ is the distance from $i$ to
donor $j$. The column labelled Donors gives the mean number of donors
with weights above $0.001$. 
Placebo $p$ is the share of the
$\appNgroupsAmazon$ random groups of $\appNtreatedAmazon$ clean donors
whose mean centred placebo estimate exceeds $|c_{\mathrm{ATT}}|$ in
absolute value.
The last column reports the identification region in
\eqref{eq:att_region}. 

\end{minipage}
\end{table}

\begin{figure}[!t]
  \centering
  \includegraphics[width=0.95\textwidth]{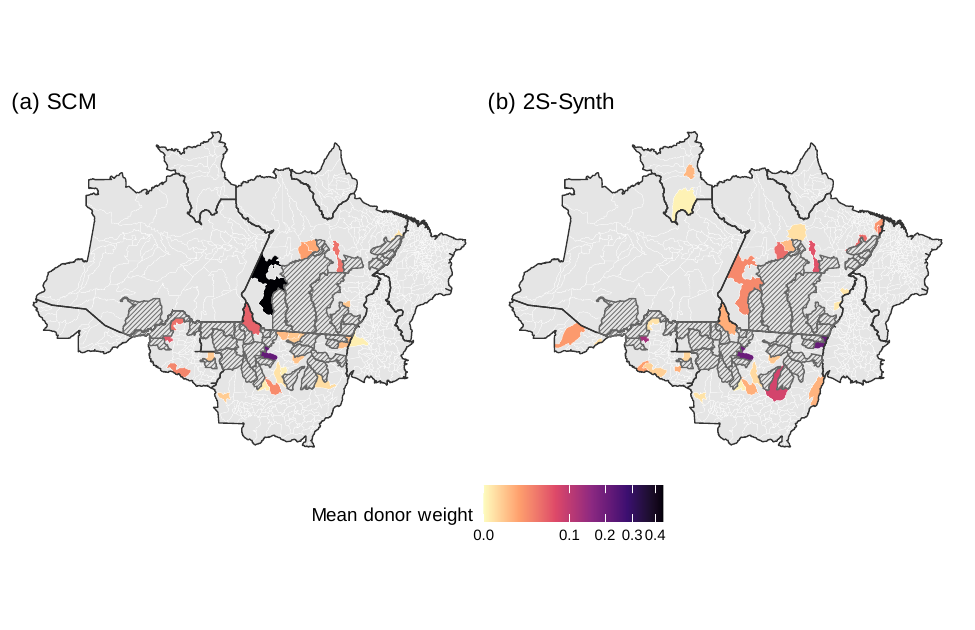}
  \caption{Mean weight assigned to each donor across the
  $\appNtreatedAmazon$ municipalities listed in 2008 using canonical SCM
  (a) and 2S-Synth (b). Diagonal hatching identifies the treated municipalities.
  Colours are on a square-root scale. Municipalities outside the donor
  pool or with zero weight appear in grey.}
  \label{fig:amazon_weights}
\end{figure}

Although we estimate the weights separately for each municipality, two
donors account, on average, for about two thirds of the weight assigned by
canonical SCM. In particular, we assign an average weight of
$\appTopOneWScmAmazon$ to \appTopOneNameAmazon{} in \appTopOneUFAmazon{} and
of $\appTopTwoWScmAmazon$ to \appTopTwoNameAmazon{} in \appTopTwoUFAmazon{}
(Figure~\ref{fig:amazon_weights}). Canonical SCM reproduces pre-treatment
deforestation more closely than 2S-Synth, with an RMSE of
$\appRmseScmAmazon$ compared with $\appRmseTwoSAmazon$. The canonical SCM weights reproduce, on average, a synthetic control that is located at 
$\appDistBarScmAmazon$~km from the corresponding listed municipality. With
2S-Synth, the distance is at most 1~km for $\appNBarTwoSAmazon$
municipalities. Even if matching the barycentre does not require us to
select nearby donors, in this application the weighted root mean squared
distance $D^{1/2}$ also decreases from $\appRootDScmAmazon$ to
$\appRootDTwoSAmazon$~km.

The concentration of the canonical SCM weights makes its estimate depend on
a single donor. When we drop Itaituba from the pool, the canonical SCM
estimate becomes $\appInflItaScm$ log points and the 2S-Synth estimate
$\appInflItaTwoS$ (Appendix~\ref{app:amazon_sens}). Itaituba lies
$\appInflItaKm$~km from the reference point of the nearest listed
municipality, but it borders two municipalities of the 2008 list.

\begin{figure}[!t]
  \centering
  \includegraphics[width=0.58\textwidth]{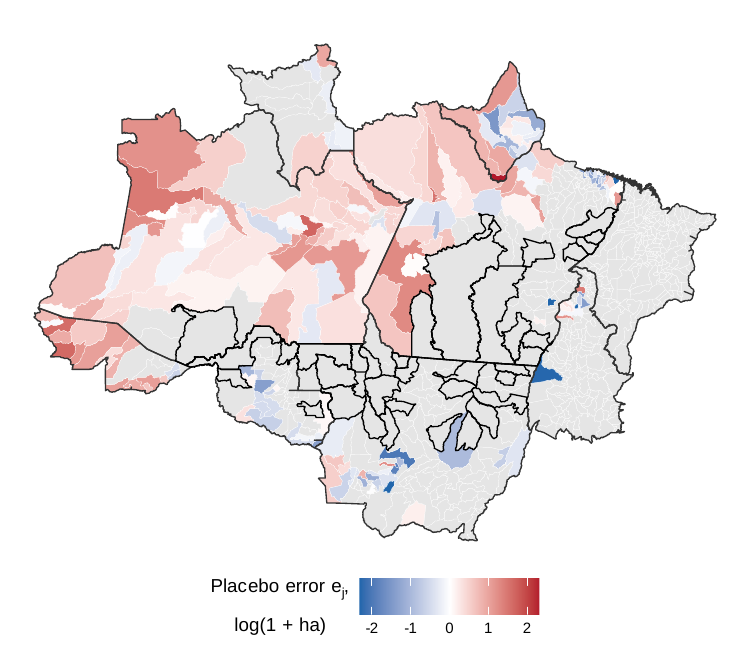}
  \caption{Centred placebo estimates $e_j$ for the $\appNcleanPlAmazon$
  clean donors. For each municipality, we fit canonical SCM using the
  other clean donors and subtract the mean gap in 2002--2007 from the
  mean gap in 2008--2012. Gaps are measured in
  $\log(1+\text{hectares deforested})$. Black outlines identify the
  treated municipalities. Other municipalities appear in grey. The colour
  scale is truncated at the 2nd and 98th percentiles.}
  \label{fig:amazon_placebo}
\end{figure}

Assuming that the $\appNcleanPlAmazon$ donors farther than
$r_{\max}=\appRmaxAmazonRes$~km from the nearest municipality
listed by 2012 were unaffected by the policy, we apply the spillover
diagnostic of Appendix~\ref{app:diagnostics}. Since none of the
$\appNringsAmazon$ rings exhibits a statistically significant
spillover (Appendix~\ref{app:amazon_rings}), we set
$r=\appRAmazon$~km. At this distance, both estimators assign little
weight to potentially exposed donors ($\appQScmAmazon$ for canonical
SCM and $\appQTwoSAmazon$ for 2S-Synth). However, the working range
affects 2S-Synth through the cap on $Q_r$. When we refit it with a working
range of $\appRadMax$~km, its estimate moves to $\appRadTwoSMax$ log points
(Appendix~\ref{app:amazon_sens}).
Using a placebo analysis on donors, we find that the
centred estimates obtained using canonical SCM tend to be positive
in the west and negative in the east of the region
(Figure~\ref{fig:amazon_placebo}). Regressing these estimates on
the geographical coordinates, we obtain an $R^2$ of
$\appRtwoAmazon$ (permutation $p$-value $\appPRtwoAmazon$),
compared with $\appRtwoFakeAmazon$ ($p$-value $\appPRtwoFakeAmazon$)
when considering 2006--2007 as a fictitious post-treatment period.

Following Appendix~\ref{app:proof_placebo}, we estimate the spatial
gradient by regressing the centred placebo estimates on the displacements
$s_j-\bar s_j$. Assuming the same gradient for the listed municipalities,
the average of $\widehat b^{\prime}(s_i-\bar s_i)$ for canonical SCM is
$\appBiasPrevScmAmazon$ log points, about half the difference between
the two centred estimates.  
 Despite the poorer pre-treatment fit, 2S-Synth yields a smaller mean
squared placebo error than canonical SCM ($\appGaraTwoSAmazon$ and
$\appGaraScmAmazon$, respectively) on a random sample of
$\appNgaraAmazon$ clean donors. Together with the spatial pattern of
the placebo estimates, this result favours the use of 2S-Synth according
to both criteria in Appendix~\ref{app:sim_procedure}.

Figure~\ref{fig:amazon_gap} compares the mean centred gaps of the listed
municipalities with those obtained using canonical SCM on
$\appNgroupsAmazon$ random groups of $\appNtreatedAmazon$ clean donors.
With canonical SCM, the mean gap falls below the 5th percentile of the
placebo distribution already in 2007 and remains below it throughout
$\appGapOutFirstAmazon$--2012, whereas with 2S-Synth it lies between the
5th and 95th percentiles throughout the post-treatment period.
Averaging over 2008--2012, we obtain placebo $p$-values of
$\appPplScmAmazon$ and $\appPplTwoSAmazon$ for canonical SCM and
2S-Synth, respectively.

\begin{figure}[!t]
  \centering
  \includegraphics[width=0.85\textwidth]{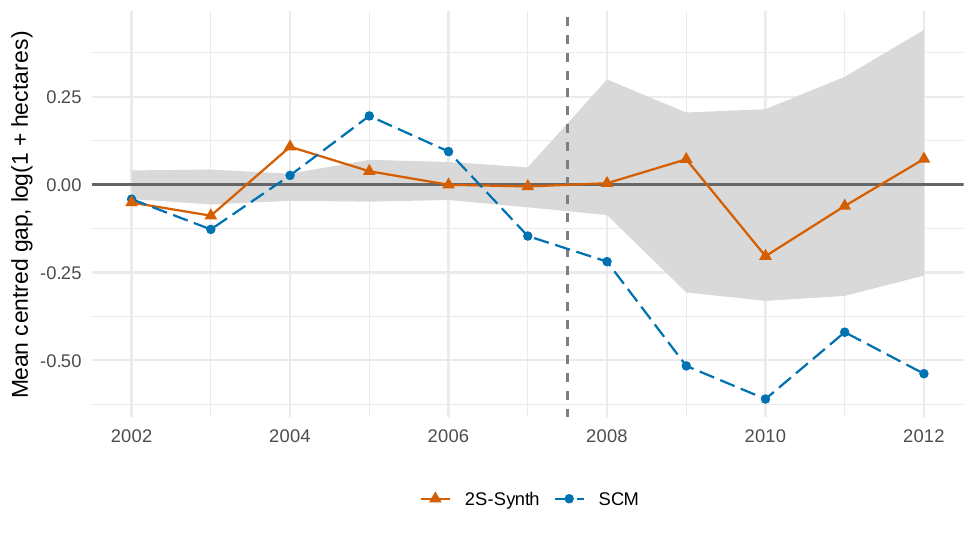}
  \caption{Mean centred gaps for the $\appNtreatedAmazon$ municipalities
  listed in 2008. For each municipality, we subtract its mean gap in
  2002--2007 from the gap in each year. The grey band extends from the 5th
  to the 95th percentile of the mean centred gaps in each year across
  $\appNgroupsAmazon$ random groups of $\appNtreatedAmazon$ clean donors.
  For each placebo municipality, we fit canonical SCM using the remaining
  clean donors.}
  \label{fig:amazon_gap}
\end{figure}

Given the spatial distribution of the placebo estimates
(Figure~\ref{fig:amazon_placebo}), averaging over randomly selected
municipalities may underestimate the magnitude of the aggregate
error for a group of geographically concentrated municipalities.
Indeed, when we consider groups of $\appNtreatedAmazon$ neighbouring
clean donors, the 90th percentile of the absolute mean residual of the
placebo regression increases from $\appGammaRandAmazon$ to
$\appGammaContAmazon$. Following Appendix~\ref{app:geo-calibration},
we therefore set $\gamma_{\mathrm{ATT}}=\appGammaAttAmazon$ for
both estimators.

Table~\ref{tab:amazon_results} reports the identification regions
under a linear spatial trend ($H=0$), with
$\|\widehat b\|=\appKplAmazon$ log points per 100~km and
$\Gamma=\Gamma^+=\appGammaPlusAmazon$.
For canonical SCM, the first-order bound alone
($\appEllScmAmazon$ log points) exceeds the absolute value of the
estimated effect, whereas for 2S-Synth the width of the region
is almost entirely attributable to $\gamma_{\mathrm{ATT}}$.
In both cases, the region includes zero even in the absence of
spillovers and, consequently, both breakdown values are zero
(Appendix~\ref{app:geo-frontier}).

Our results suggest that the extent to which the reduction in
deforestation observed after 2008 can be attributed to the
introduction of the priority list largely depends on the choice
of the municipalities used to impute the counterfactual.
Using the same dataset, \citet{cisneros2015naming} estimate a
reduction in yearly deforestation of about 25\% by matching
blacklisted and non-blacklisted municipalities on a set of
covariates including the eligibility criteria for the list.
Interestingly, 46 of their 50 matched control observations
correspond to municipalities bordering at least one blacklisted
municipality. In our application, two municipalities alone
account for about two thirds of the weights assigned by
canonical SCM, whose estimate is closer to the one obtained
by \citet{assuncao2014getting}.
Nearby municipalities along the deforestation frontier may have
experienced similar changes in the economic incentives to clear
forests. However, increased monitoring and law enforcement,
the main mechanism identified by \citet{assuncao2019getting},
may also have discouraged deforestation in neighbouring
municipalities \citep{chagas2024spatial}. In this case, using
them as controls would lead us to underestimate the reduction
in deforestation attributable to the policy.
We also estimate the average spillover effect in \eqref{eq:ase} on the
$\appNexposedAmazon$ never-listed municipalities within $\appRmaxAmazon$~km
of a municipality in $\mathcal A$, using the clean donors as donor pool
(Appendix~\ref{app:amazon_ase}). 
The estimate is $\appAseScmAmazon$ log
points with canonical SCM and $\appAseTwoSAmazon$ with 2S-Synth
so we do not read this
band as evidence of a spillover effect.

\FloatBarrier

\section{Conclusions}
\label{sec:conclusions}

In this work, we studied the geography of a synthetic control.
When the units are places, the weights may also locate the synthetic
control on a map. In particular, we considered the distance between
the treated unit and the barycentre of the weights, the dispersion
of the donors around the barycentre and the weight assigned to
potentially exposed donors. In general, a good pre-treatment fit
does not determine these three geographical features.

We showed that, when the spatial part of the change in untreated
outcomes is smooth, the first-order spatial error depends on the
weights only through the barycentre
(Proposition~\ref{prop:second_order}). Hence, matching
the barycentre removes the spatial error when the spatial part is
linear, while on a curved surface the dispersion of the donors still
enters the bound. Moreover, even when we reproduce the location of
the treated unit, moving weight towards nearby donors may reduce
their dispersion at the cost of increasing their weighted exposure
to spillovers (Appendix~\ref{app:proof_tradeoff}). Under restrictions
on the residual error and on spillovers, we derived a partial
identification region for the total effect of the intervention
based on these three features (Proposition~\ref{prop:partial_id}).

We then proposed 2S-Synth, which, for a given range of interference,
brings the barycentre of the weights as close as possible to the
treated unit without assigning more weight to potentially exposed
donors than canonical SCM.

In our simulations, 2S-Synth substantially reduces the mean squared
error when a post-treatment shock varies linearly over space, from
\smShockScm{} with canonical SCM to \smShockTwo{}
(Section~\ref{subsec:sim_results}). On a curved surface, instead, the
reduction in the spatial error is offset by an increase in the
residual error. 2S-Synth also reduces the mean squared error when
the treated unit is on the boundary of the convex hull of the donors
or outside it. On the other hand, when the pre-treatment period
already reveals the spatial structure or when spatial confounding
is absent, the two estimators have similar mean squared errors.

We applied 2S-Synth to evaluate the effect of the 2008 priority list
on deforestation in the Brazilian Amazon (Section~\ref{sec:amazon}).
Under our reference values,
both identification regions include zero, so that the data do not
determine the sign of the effect. Moreover, the canonical SCM estimate
rests largely on a single donor and moves from $\appCScmAmazon$ to
$\appInflItaScm$ log points when we drop it from the pool. The 2S-Synth
estimate, in turn, moves from $\appCTwoSAmazon$ to $\appRadTwoSMax$ log
points when we refit the weights with a working range of
$\appRadMax$~km instead of $\appRAmazon$~km
(Appendix~\ref{app:amazon_sens}).

There are two further limitations. First, the identification region
is often wide and its width depends on reference values that we
obtain from placebo estimates and distance rings. Second, our
measure of exposure is binary and depends only on distance, and the
ring diagnostic that selects the working range may have little power
with short pre-treatment periods.

A valuable topic for future research is to account for the dispersion
of the donors in the choice of the weights. The bound on the
remainder in Proposition~\ref{prop:second_order} is proportional to
$\sum_j w_j d_{1j}^2$,
which enters the penalty of \citet{abadie2021penalized} when the
coordinates are among the predictors. Adding this penalty to

As descriptive guidance for the analyst, we suggest reporting the
map of the weights, the position of the barycentre, the dispersion
of the donors and their weighted exposure next to the estimate and
the pre-treatment fit, to give also a spatial representation of the synthetic control.




\newpage
\bibliographystyle{apalike}
\bibliography{references}
\newpage
\begin{appendices}



\section{Notation}
\label{app:notation}

\begingroup
\small
\singlespacing
\setlength{\tabcolsep}{4pt}
\renewcommand{\arraystretch}{1.13}
\begin{longtable}{@{}>{\raggedright\arraybackslash}p{.225\linewidth}>{\raggedright\arraybackslash}p{.59\linewidth}r@{}}
\caption{Notation used in the main text and appendices.}\label{tab:notation}\\
\toprule
Symbol & Definition & Reference\\
\midrule
\endfirsthead
\toprule Symbol & Definition & Reference\\\midrule
\endhead
\bottomrule
\endfoot
\multicolumn{3}{@{}l}{\emph{Treatment and potential outcomes}}\\
$T_0,T_1$ & Numbers of pre- and post-treatment periods & \S\ref{subsec:setup}\\
$\mathcal N_1,\mathcal N_0$ & Treated and untreated units & \S\ref{subsec:setup}\\
$Z,\mathbf z$ & Realised and generic treatment assignments & \S\ref{subsec:setup}\\
$Y_{it}(\mathbf z)$ & Potential outcome under assignment $\mathbf z$ & \S\ref{subsec:setup}\\
$Y^{obs}_{it},Y^N_{it}$ & Observed outcome and outcome without treatment anywhere & \eqref{eq:po_cases}\\
$\tau_t,\tau$ & Total effect on unit~1 and its post-treatment average & \eqref{eq:tau_average}\\
$g_{jt},g_j$ & Spillover on donor $j$ and its post-treatment average & \S\ref{subsec:interference}\\
\midrule
\multicolumn{3}{@{}l}{\emph{Location and exposure}}\\
$s_i,d_{ij}$ & Planar coordinates of unit $i$ and distance to unit $j$ & \eqref{eq:distance}\\
$\mathcal D,W$ & Donor pool and vector of non-negative weights summing to one & \eqref{eq:simplex}\\
$\bar s_W,\bar d_W$ & Barycentre and weighted mean distance to the treated unit & \S\ref{subsec:spatial_structure}\\
$r,E_i(\mathbf z)$ & Assumed interference range and indicator of exposure & \eqref{eq:exposure_map}\\
$q_j,Q_r(W)$ & Exposure indicator for donor $j$ and total weight on potentially exposed donors & \eqref{eq:weighted_exposure}\\
$\widehat r,r_{\max}$ & Working range and outer radius of the diagnostic rings & App.~\ref{app:diagnostics}\\
$p^*$ & Closest feasible barycentre under the exposure constraint & \eqref{eq:pstar}\\
$\widehat W_{\mathrm{SCM}},\widehat W_{\mathrm{2S}}$ & Canonical SCM and 2S-Synth weights & \S\ref{subsec:estimator}\\
\midrule
\multicolumn{3}{@{}l}{\emph{Reconstruction error and sensitivity analysis}}\\
$C_i,\mu_i,\lambda_t$ & Observed covariates, factor loadings and common factors & \eqref{eq:factor_model}\\
$\mu^{sp}(s_i),\mu_i^r$ & Spatial and non-spatial components of the loadings & \eqref{eq:mu_decomposition}\\
$\bar R_0(W),\bar R_1(W)$ & Mean pre- and post-treatment gaps in untreated outcomes & \eqref{eq:R_bar}\\
$f(s)$ & Spatial component of the change in untreated outcomes & \eqref{eq:R_centred}\\
$\widetilde K,H$ & Bounds on the variation per unit of distance and the Hessian norm of $f$, respectively & \S\ref{subsec:spatial_regular}\\
$U(W),\gamma(W)$ & Residual error and bound on its absolute value & Ass.~\ref{ass:residual}\\
$G(W),\Gamma$ & Weighted spillover and bound on each donor's absolute mean spillover & \eqref{eq:S_bound}\\
$c(W),B(W)$ & Centred estimate and half-width of the region & \eqref{eq:partial_id}\\
$\tau_a,c_a,\gamma_a$ & Aggregate effect, centred estimate and residual bound & \S\ref{subsec:effect_estimation}\\
$\ell_a,D_a,Q_a$ & Weighted averages of the first-order bounds, mean squared distances and exposures & \eqref{eq:geo-components}\\
$\mathcal C,e_j,\Delta s_j$ & Distant donors, centred placebo estimate and displacement & App.~\ref{app:proof_placebo}\\
$\|\widehat b\|,\gamma_{a,\mathrm{ref}},\Gamma^+$ & Reference values for gradient norm, aggregate residual error and spillovers & App.~\ref{app:geo-calibration}\\
$H_{\mathrm{break}},\Gamma_{\mathrm{break}},\widetilde K_{\mathrm{break}}$ & Smallest values at which the region includes zero, holding the other parameters fixed & App.~\ref{app:geo-frontier}\\
\end{longtable}
\endgroup

\section{Mathematical derivations}
\label{app:proofs}

\subsection{Spatial bound on counterfactual reconstruction error}
\label{app:proof_spatial_bound}

For any unit-specific quantity $A_i$, let
$\Delta_W A=A_1-\sum_{j\in\mathcal D}w_jA_j$.
The counterfactual reconstruction error at time $t$ is
\begin{equation}
R_t(W)
=
Y^N_{1t}
-
\sum_{j\in\mathcal D}w_jY^N_{jt}.
\label{eq:R_def}
\end{equation}
Substituting \eqref{eq:factor_model} into \eqref{eq:R_def}
and recalling that the weights sum to one, we obtain
\begin{equation}
R_t(W)
=
\theta_t'\Delta_W C
+
\lambda_t'\Delta_W\mu
+
\Delta_W\varepsilon_t.
\label{eq:app_R_decomposition1}
\end{equation}

Let subscripts $0$ and $1$ denote averages over the pre-
and post-treatment periods, respectively. Averaging
\eqref{eq:app_R_decomposition1} over the two periods,
taking their difference and using \eqref{eq:mu_decomposition},
we obtain
\begin{equation}
\bar R_1(W)-\bar R_0(W)
=
(\bar\lambda_1-\bar\lambda_0)'\Delta_W\mu^{sp}
+U(W),
\label{eq:R_centred_full}
\end{equation}
where
\begin{equation}
\begin{aligned}
U(W)
={}&
(\bar\theta_1-\bar\theta_0)'\Delta_W C\\
&+(\bar\lambda_1-\bar\lambda_0)'\Delta_W\mu^r\\
&+\Delta_W\bar\varepsilon_1
-\Delta_W\bar\varepsilon_0.
\end{aligned}
\label{eq:residual_decomposition}
\end{equation}

From the definition of $f$ in \eqref{eq:R_centred},
\[
(\bar\lambda_1-\bar\lambda_0)'\Delta_W\mu^{sp}
=
\sum_{j\in\mathcal D}w_j\{f(s_1)-f(s_j)\}.
\]
Therefore, under Assumption~\ref{ass:lipschitz},
\[
\begin{aligned}
\left|f(s_1)-\sum_{j\in\mathcal D}w_jf(s_j)\right|
&\leq
\sum_{j\in\mathcal D}w_j|f(s_1)-f(s_j)|\\
&\leq
\widetilde K\sum_{j\in\mathcal D}w_jd_{1j}
=\widetilde K\bar d_W.
\end{aligned}
\]
The bound is attained by
$f(s)=-\widetilde K\|s-s_1\|$, which satisfies
Assumption~\ref{ass:lipschitz} by the reverse triangle
inequality. \qed

A sufficient condition for Assumption~\ref{ass:lipschitz}
is that the spatial loadings satisfy
$\|\mu^{sp}(s_i)-\mu^{sp}(s_j)\|\leq K_{sp}d_{ij}$.
In fact, by the Cauchy--Schwarz inequality,
\[
|f(s_i)-f(s_j)|
\leq
\|\bar\lambda_1-\bar\lambda_0\|K_{sp}d_{ij}.
\]
\subsection{Second-order spatial bound}
\label{app:proof_second_order}

Let $w_j>0$. Taylor's theorem with integral remainder along the segment
from $s_1$ to $s_j$ gives
\[
f(s_j)=f(s_1)+\nabla f(s_1)'(s_j-s_1)+\rho_j,
\qquad
|\rho_j|\leq\frac{H}{2}\,\|s_j-s_1\|^2=\frac{H}{2}\,d_{1j}^2 .
\]
Multiplying by $w_j$, summing, and using $\sum_jw_j(s_j-s_1)=\bar s_W-s_1$,
\[
(\bar\lambda_1-\bar\lambda_0)'\Delta_W\mu^{sp}
=
f(s_1)-\sum_jw_jf(s_j)
=
-\nabla f(s_1)'(\bar s_W-s_1)-\sum_jw_j\rho_j .
\]
The Cauchy--Schwarz inequality on the first term and the triangle
inequality on the second give \eqref{eq:second_order_bound}. For
sharpness, let $u=(\bar s_W-s_1)/\|\bar s_W-s_1\|$, or any unit vector if
$\bar s_W=s_1$, and take
$f(s)=G_1u'(s-s_1)+\tfrac{H}{2}\|s-s_1\|^2$ with $G_1=\|\nabla f(s_1)\|$.
Its gradient at $s_1$ has norm $G_1$, its Hessian is $H$ times the
identity, and
$f(s_1)-\sum_jw_jf(s_j)=-G_1\|s_1-\bar s_W\|-\tfrac H2\sum_jw_jd_{1j}^2$.
\qed

The construction establishes sharpness over the class of
functions with a given gradient norm at $s_1$ and a given
smoothness bound. In particular, when $\bar s_W=s_1$,
the quadratic function $f(s)=(H/2)\|s-s_1\|^2$ attains the
bound on the remainder.

\subsection{Sufficient conditions for the residual bound}
\label{app:proof_rho}

The decomposition in \eqref{eq:residual_decomposition}
provides sufficient conditions for
Assumption~\ref{ass:residual}.

\begin{corollary}[Sufficient conditions for the residual bound]
\label{cor:rho_bound}
For a given vector of weights $W$, suppose that
\[
\|\Delta_W\mu^r\|\leq c_\mu(W)
\]
and
\[
|\Delta_W\bar\varepsilon_1-
\Delta_W\bar\varepsilon_0|
\leq c_\varepsilon(W).
\]
Then Assumption~\ref{ass:residual} holds with
\begin{equation}
\begin{aligned}
\gamma(W)
={}&
\|\bar\theta_1-\bar\theta_0\|\,\|\Delta_W C\|\\
&+\|\bar\lambda_1-\bar\lambda_0\|\,c_\mu(W)\\
&+c_\varepsilon(W).
\end{aligned}
\label{eq:rho_upper}
\end{equation}
\end{corollary}

\begin{proof}
The result follows from the triangle inequality applied to
\eqref{eq:residual_decomposition} and the Cauchy--Schwarz
inequality applied to its first two terms.
\end{proof}

For instance, even when the synthetic control does not
reproduce the covariates of the treated unit, their
contribution to $U(W)$ vanishes if
$\bar\theta_1=\bar\theta_0$. Similarly, a discrepancy in
the non-spatial loadings contributes to the residual error
only through the change in the average factors between
the two periods.

While we observe $\Delta_W C$, we generally do not
observe the discrepancies in the non-spatial loadings
and in the idiosyncratic shocks. A good pre-treatment fit
alone does not provide an upper bound on either quantity.
In Appendix~\ref{app:geo-calibration}, we discuss how we
use placebo estimates to obtain a reference value for
$\gamma(W)$.

\subsection{Total estimation error under interference}
\label{app:proof_total_error}

From \eqref{eq:tau_t} and \eqref{eq:spillover_def}, for
$t>T_0$ we have
\begin{equation}
Y^{obs}_{1t}=Y^N_{1t}+\tau_t,
\qquad
Y^{obs}_{jt}=Y^N_{jt}+g_{jt},
\quad j\in\mathcal D.
\label{eq:donor_interference}
\end{equation}
Substituting \eqref{eq:donor_interference} into
\eqref{eq:tau_hat} and averaging over the post-treatment
periods, we obtain
\begin{equation}
\widehat\tau(W)
=
\tau+\bar R_1(W)-G(W).
\label{eq:exact_decomposition}
\end{equation}

Subtracting the average pre-treatment gap and using
\eqref{eq:R_centred_full}, we obtain
\begin{equation}
c(W)-\tau
=
\underbrace{
f(s_1)-\sum_{j\in\mathcal D}w_jf(s_j)
}_{\text{spatial}}
+
\underbrace{U(W)}_{\text{residual}}
-
\underbrace{\sum_{j\in\mathcal D}w_jg_j}_{\text{spillover}}.
\label{eq:total_error_decomposition}
\end{equation}

Under Assumptions~\ref{ass:bounded_interference}
and~\ref{ass:spillover},
\[
|G(W)|
\leq
\sum_{j\in\mathcal D}w_j|g_j|
\leq
\Gamma\sum_{j\in\mathcal D}w_jq_j
=
\Gamma Q_r(W).
\]
Applying the triangle inequality to
\eqref{eq:total_error_decomposition} and using
Proposition~\ref{prop:second_order} and
Assumption~\ref{ass:residual} gives
\begin{equation}
\begin{aligned}
|c(W)-\tau|
\leq{}&
\|\nabla f(s_1)\|\,\|s_1-\bar s_W\|
+\frac H2\sum_{j\in\mathcal D}w_jd_{1j}^2\\
&+\gamma(W)+\Gamma Q_r(W)
=B(W).
\end{aligned}
\label{eq:total_error_bound}
\end{equation}
Under Assumption~\ref{ass:lipschitz} alone on the spatial
component, Proposition~\ref{prop:spatial_bound} gives the
same result with $\widetilde K\bar d_W$ in place of the
two spatial terms. \qed

\subsection{Partial-identification region and sharpness}
\label{app:proof_partial_id}

From \eqref{eq:total_error_bound}, the average treatment
effect belongs to the interval in \eqref{eq:partial_id}.
We now show that, for given weights $W$, any value in
this interval is compatible with the observed data and
the restrictions of Proposition~\ref{prop:partial_id}.

Fix the observed outcomes, the covariates, the locations
of the units and the weights $W$. For given values of
$G_1=\|\nabla f(s_1)\|$, $H$, $\gamma(W)$ and $\Gamma$,
consider
\[
\tau_\eta=c(W)+\eta B(W),
\qquad \eta\in[-1,1].
\]

\paragraph{Spillovers and potential outcomes.}
For each post-treatment period, let
\[
g_{jt}=\eta\Gamma q_j,
\qquad
Y^N_{jt}=Y^{obs}_{jt}-g_{jt},
\quad j\in\mathcal D,
\]
and set
\[
Y^N_{1t}=Y^{obs}_{1t}-\tau_\eta.
\]
For all pre-treatment periods, let
$Y^N_{it}=Y^{obs}_{it}$.
By construction, Assumption~\ref{ass:spillover} holds
and $G(W)=\eta\Gamma Q_r(W)$.

To satisfy Assumption~\ref{ass:bounded_interference},
we assign the same potential outcome to assignments
that coincide within distance $r$ of each unit.
For an all-zero assignment within this distance, we
assign $Y^N_{it}$. This is consistent with the observed
outcomes of unexposed donors, since $g_{jt}=0$ whenever
$q_j=0$. For the remaining neighbourhood assignments,
we can choose the potential outcomes freely, subject to
the observed assignment and no anticipation.

\paragraph{Spatial component.}
Let $b_W=\bar s_W-s_1$ and choose a unit vector
$u_\eta$ such that
\[
u_\eta'b_W=\eta\|b_W\|.
\]
Such a vector exists for every $\eta\in[-1,1]$ in the
plane. When $b_W=0$, we may choose any unit vector.

Consider the function
\[
f_\eta(s)
=
G_1u_\eta'(s-s_1)
+\eta\frac H2\|s-s_1\|^2.
\]
Since $\|\nabla f_\eta(s_1)\|=G_1$ and
$\|\nabla^2 f_\eta(s)\|_{\mathrm{op}}=|\eta|H\leq H$,
the conditions of Proposition~\ref{prop:second_order}
hold. Moreover,
\begin{equation}
\begin{aligned}
f_\eta(s_1)-\sum_jw_jf_\eta(s_j)
={}&-G_1u_\eta'b_W
-\eta\frac H2\sum_jw_jd_{1j}^2\\
={}&-\eta\left\{
G_1\|b_W\|+\frac H2\sum_jw_jd_{1j}^2
\right\}.
\end{aligned}
\label{eq:sharp_spatial}
\end{equation}

\paragraph{Factor representation and residual error.}
Consider a single factor with $\lambda_t=0$ for
$t\leq T_0$ and $\lambda_t=1$ for $t>T_0$.
Let $\mu^{sp}(s)=f_\eta(s)$, $\mu_i^r=0$,
$\theta_t=0$ and $\alpha_t=0$. Setting
\[
\varepsilon_{it}
=
Y^N_{it}-\lambda_t\mu^{sp}(s_i)
\]
gives the factor representation in
\eqref{eq:factor_model}.

Substituting \eqref{eq:sharp_spatial},
$G(W)=\eta\Gamma Q_r(W)$ and
$\tau_\eta=c(W)+\eta B(W)$ into
\eqref{eq:total_error_decomposition}, we obtain
\[
U(W)=-\eta\gamma(W).
\]
Therefore, Assumption~\ref{ass:residual} holds for
every $\eta\in[-1,1]$. Since the construction reproduces
the observed outcomes and covariates, every value in
\eqref{eq:partial_id} is attainable. \qed

Under Assumption~\ref{ass:lipschitz} alone on the spatial
component, the same argument applies by taking
$f_\eta(s)=\eta\widetilde K\|s-s_1\|$.




\subsection{Geographic dispersion and spillover exposure}
\label{app:proof_tradeoff}

Let $V_W=\sum_{j\in\mathcal D}w_j\|s_j-\bar s_W\|^2$
denote the dispersion of the donors around the barycentre
of the synthetic control.

\begin{proposition}[Dispersion and exposure]
\label{prop:tradeoff}
For any $W$ satisfying \eqref{eq:simplex} and $q_j$
defined in \eqref{eq:exposure_indicator},
\begin{equation}
  V_W+\|s_1-\bar s_W\|^2
  \geq r^2\{1-Q_r(W)\}.
  \label{eq:tradeoff}
\end{equation}
\end{proposition}

\begin{proof}
If $q_j=0$, donor $j$ is farther than $r$ from every
treated unit, including unit~1. Hence,
\[
  \sum_{j\in\mathcal D}w_jd_{1j}^2
  \geq\sum_{j:q_j=0}w_jd_{1j}^2
  \geq r^2\{1-Q_r(W)\}.
\]
The result follows from
\eqref{eq:geo-distance-decomposition}.
\end{proof}

In particular, if the synthetic control reproduces the
location of the treated unit, excluding all potentially
exposed donors implies $V_W\geq r^2$.

Consider now two synthetic controls with
$\bar s_{W_A}=\bar s_{W_B}=s_1$ and
$\gamma(W_A)=\gamma(W_B)$. Suppose that
$V_{W_A}<V_{W_B}$ and $Q_r(W_A)>Q_r(W_B)$.
From \eqref{eq:partial_id_B}, we obtain
\begin{equation}
  B(W_A)<B(W_B)
  \quad\Longleftrightarrow\quad
  \Gamma<\frac{H}{2}
  \frac{V_{W_B}-V_{W_A}}
       {Q_r(W_A)-Q_r(W_B)}.
  \label{eq:dispersion_exposure_threshold}
\end{equation}


\subsection{The spatial gradient from placebo estimates}
\label{app:proof_placebo}
\label{subsec:placebo_slope}

Let $\mathcal C$ be the set of donors farther than $r_{\max}$ from
every treated unit. We assume that none of them is affected by the
intervention. For each $j\in\mathcal C$, we use canonical SCM with
the remaining donors in $\mathcal C$ to obtain the centred placebo
estimate $e_j$. Let $\Delta s_j=s_j-\sum_k w_k^{(j)}s_k$.

\begin{proposition}[Spatial gradient]
\label{prop:placebo_slope}
If $f(s)=b_0+b's$ at the locations of the donors in $\mathcal C$,
then
\begin{equation}
  e_j=b'\Delta s_j+U_j,
  \label{eq:placebo_identity}
\end{equation}
where $U_j$ is the residual in \eqref{eq:R_centred_full} for
placebo $j$. Let $U=(U_j)_{j\in\mathcal C}$ and let $\widetilde X$
have rows $(\Delta s_j-\overline{\Delta s})'$. If, as
$n=|\mathcal C|\to\infty$,
\[
  n^{-1}\widetilde X'\widetilde X\xrightarrow{p}\Sigma\succ0,
  \qquad n^{-1}\widetilde X'U\xrightarrow{p}0,
\]
the least squares slope $\widehat b$ from the regression
of $e_j$ on $\Delta s_j$ with an intercept is consistent for $b$.
\end{proposition}

\begin{proof}
Since the weights sum to one,
$f(s_j)-\sum_k w_k^{(j)}f(s_k)=b'\Delta s_j$.
Equation~\eqref{eq:R_centred_full} then gives
\eqref{eq:placebo_identity}. Moreover,
\[
  \widehat b-b
  =
  \left(n^{-1}\widetilde X'\widetilde X\right)^{-1}
  n^{-1}\widetilde X'U
  \xrightarrow{p}0,
\]
since $\Sigma$ is positive definite.
\end{proof}

For instance, if all synthetic controls reproduce the east--west
coordinate of their placebo units, the displacements tell us nothing
about the gradient in that direction. Moreover, even with variation
in both directions, matching pre-treatment outcomes may induce an
association between the displacements and the residuals.

\subsection{Aggregation over treated units}
\label{app:proof_att}

Let $\tau_a=\sum_i a_i\tau_i$, with $a_i\geq0$ and
$\sum_i a_i=1$, and let $c_a=\sum_i a_i c_i$.
For convenience, we set $w_{ij}=0$ whenever
$j\notin\mathcal D_i$. Summing the unit-specific
decompositions, we obtain
\[
c_a-\tau_a
=
\sum_i a_i
\left\{f(s_i)-\sum_jw_{ij}f(s_j)\right\}
+\sum_i a_iU_i
-\sum_i a_i\sum_jw_{ij}g_j.
\]

Since the spillover on donor $j$ is the same whichever
treated unit uses it, under Assumptions~\ref{ass:bounded_interference}
and~\ref{ass:spillover},
\[
\left|\sum_i a_i\sum_jw_{ij}g_j\right|
=
\left|\sum_j\left(\sum_i a_iw_{ij}\right)g_j\right|
\leq
\Gamma\sum_i a_iQ_{r,i}.
\]
The bound is attained when $g_j=\Gamma$ for every
potentially exposed donor.

Similarly, under Assumption~\ref{ass:residual},
\[
\left|\sum_i a_iU_i\right|
\leq\sum_i a_i\gamma_i.
\]
We may also impose a bound $\gamma_a$ directly on the
absolute value of the aggregate residual error, as in
Section~\ref{subsec:effect_estimation}.

For the spatial component, the sum of the unit-specific
bounds may be conservative. Consider, for instance, two
treated units located at $-1$ and $1$, both of which
assign unit weight to the same donor located at $0$.
With $a_1=a_2=1/2$, the spatial component of the
aggregate error is
\[
\frac{f(-1)+f(1)}{2}-f(0).
\]
Expanding $f$ around the location of the donor, we obtain
\[
f(-1)=f(0)-f'(0)+R_1,
\qquad
f(1)=f(0)+f'(0)+R_2,
\]
where $|R_i|\leq H/2$ if $|f''(s)|\leq H$ for all
$s\in[-1,1]$. Therefore,
\[
\left|\frac{f(-1)+f(1)}{2}-f(0)\right|
\leq\frac H2,
\]
whereas averaging the spatial bounds in
Proposition~\ref{prop:partial_id} gives
\[
\frac{|f'(-1)|+|f'(1)|}{2}+\frac H2.
\]
In particular, under a linear spatial trend, the two
unit-specific errors cancel out even though neither
synthetic control reproduces the location of the
corresponding treated unit.

\section{Sensitivity analysis and breakdown values}
\label{app:geo-sensitivity}

\subsection{The identification region}
\label{app:geo-region}

We consider the average effect $\tau_a=\sum_{i\in\mathcal N_1}a_i\tau_i$,
where $a_i\geq 0$ and $\sum_i a_i=1$. For each treated unit $i$, let
$\widehat W_i=(\widehat w_{ij})_{j\in\mathcal D_i}$ denote the synthetic
control weights and let $\bar s_i=\sum_{j\in\mathcal D_i}\widehat w_{ij}s_j$
be their barycentre. We use the same notation for canonical SCM and
2S-Synth, evaluating the region separately for each set of weights.

For the sensitivity analysis in Section~\ref{sec:sensitivity},
we write
\begin{equation}
\begin{aligned}
  c_a &= \sum_i a_i c_i, &
  Q_a &= \sum_i a_i Q_{r,i}(\widehat W_i),\\
  \ell_a &= \sum_i a_i\|\nabla f(s_i)\|\,\|s_i-\bar s_i\|, &
  D_a &= \sum_i a_i\sum_{j\in\mathcal D_i}\widehat w_{ij}d_{ij}^{\,2}.
\end{aligned}
\label{eq:geo-components}
\end{equation}
We compute $\bar s_i$ using the weights employed to
estimate the treatment effect. For 2S-Synth,
$\bar s_i=p_i^*$ whenever
\eqref{eq:spscm_position_constraint} holds exactly.
The distance $d_{ij}$ is measured from donor $j$ to
the treated unit $i$ for which we construct the synthetic
control. The exposure of the same donor depends on its
distance from the nearest treated unit.

Under the assumptions of
Section~\ref{subsec:effect_estimation}, the second-order
identification region for $\tau_a$ is
\begin{equation}
  \mathcal I_a(H,\Gamma)=[c_a-B_a,c_a+B_a],
  \qquad B_a=\ell_a+\frac{H}{2}D_a+\gamma_a+\Gamma Q_a .
  \label{eq:region_att}
\end{equation}
Here, $H$ bounds the smoothness of the spatial component of the change in
untreated outcomes, $\gamma_a$ bounds the aggregate residual error and
$\Gamma$ bounds the absolute value of the average post-treatment
spillover on each exposed donor. The region depends on the restrictions
we impose on these quantities. Its width alone gives no information on
the sampling variability of $c_a$.

\subsection{Reference values for the sensitivity analysis}
\label{app:geo-calibration}
\label{subsec:gamma_calibration}

\paragraph{Residual error.}
For a single treated unit, we regress the placebo
estimates $e_j$ on the displacements $\Delta s_j$ with an
intercept, as in Appendix~\ref{app:proof_placebo}, and
use the 90th percentile of the absolute residuals
$\widetilde e_j=e_j-\widehat a-\widehat b'\Delta s_j$ as
$\gamma_{\mathrm{ref}}$, where $\widehat a$ and $\widehat b$ are the
estimated intercept and slope. When $f$ is linear at the locations
of the distant donors, the intercept absorbs the mean of $U_j$ over these
donors, and $\widetilde e_j$ estimates $U_j$ in
\eqref{eq:placebo_identity} net of this mean.
Proposition~\ref{prop:placebo_slope} concerns the slope $\widehat b$ and does
not imply that the residual error has mean zero, neither for the distant
donors nor for the treated units. The percentile of $|\widetilde e_j|$
therefore describes the dispersion of the residual error around its mean,
and we report the raw placebo estimates as a check on its level. We remove the fitted spatial
component because the region already bounds the spatial
error through $\widetilde K$ or $\|\nabla f(s_i)\|$.
The raw placebo estimates would count it twice.
For $n_T$ equally weighted treated units, with
$1<n_T<|\mathcal C|$, we draw 2,000 groups of $n_T$
distant donors at random, without replacement within
each group. To account for possible spatial dependence,
we also form a group around each placebo unit by
including its $n_T-1$ nearest neighbours in $\mathcal C$.
For each group, we first average the signed residuals
$\widetilde e_j$ and then take the absolute value of the average.
We use the larger of the two 90th percentiles obtained
from the random and neighbouring groups as
$\gamma_{a,\mathrm{ref}}$.

We use the same reference value for SCM and 2S-Synth. The residuals
contain any nonlinear spatial component and do not account for any
loss of fit due to the constraints of 2S-Synth. Their percentile may
therefore overstate or understate the residual error.

\paragraph{Spatial variation.}
When $\bar s_i\neq s_i$, we use $\|\widehat b\|$ from
Appendix~\ref{app:proof_placebo} as a reference value
for $\|\nabla f(s_i)\|$, provided that the matrix of
centred displacements has full column rank.
This requires the gradient over the placebo locations
to be informative about the gradient at $s_i$.
For instance, slopes of opposite sign on either side
of a peak may yield a small $\|\widehat b\|$ even
where $f$ varies rapidly. We therefore vary the
gradient norms and the smoothness bound $H$ separately.
In the simulations, we use the known gradient to
evaluate the second-order bound
(Appendix~\ref{app:sim-bounds}).

\paragraph{Spillovers.}
For the $m$ distance rings in Appendix~\ref{app:diagnostics}, we use
\begin{equation}
  \Gamma^+=\max_{1\leq k\leq m}
  \left\{|\widehat g_k|+1.645\,\widehat{\mathrm{se}}(\widehat g_k)\right\}.
  \label{eq:geo-ring}
\end{equation}
We include all rings up to $r_{\max}$, even those beyond $\widehat r$.
Spillovers of opposite sign may cancel within a ring. Hence,
$\Gamma^+$ need not bound the spillover on each donor. Evaluating
the region at these reference values provides no guarantee of
nominal coverage.

\subsection{The breakdown frontier}
\label{app:geo-frontier}

For a given value of $\Gamma$, how large must the smoothness
bound be for the identification region to include zero?
Throughout this section, we keep the weights, the range $r$,
the gradient norms and the residual bound $\gamma_a$ fixed.

\begin{corollary}[Breakdown values]
\label{cor:geo-breakdown}
Under the conditions of \eqref{eq:region_att}, zero belongs
to the identification region if and only if
\begin{equation}
|c_a|\leq
\ell_a+\frac{H}{2}D_a+\gamma_a+\Gamma Q_a.
\label{eq:geo-zero}
\end{equation}
For $D_a>0$, the smallest non-negative value of $H$ for
which the region includes zero is
\begin{equation}
H_{\mathrm{break}}(\Gamma)
=
\frac{2\bigl[|c_a|-\ell_a-\gamma_a-\Gamma Q_a\bigr]_+}
{D_a}.
\label{eq:geo-Hbreak}
\end{equation}
Similarly, for $Q_a>0$, the smallest non-negative value
of $\Gamma$ for which the region includes zero is
\begin{equation}
\Gamma_{\mathrm{break}}(H)
=
\frac{\bigl[|c_a|-\ell_a-\gamma_a-(H/2)D_a\bigr]_+}
{Q_a},
\label{eq:geo-Gbreak}
\end{equation}
where $[x]_+=\max\{x,0\}$.
\end{corollary}

\begin{proof}
Zero belongs to $[c_a-B_a,c_a+B_a]$ if and only if
$|c_a|\leq B_a$, which gives \eqref{eq:geo-zero}.
For $D_a>0$, the half-width increases strictly with $H$.
If the region already includes zero at $H=0$, the
breakdown value is zero. Otherwise, solving
\eqref{eq:geo-zero} at equality gives
\eqref{eq:geo-Hbreak}. The same argument applies to
$\Gamma$ when $Q_a>0$.
\end{proof}

When $|c_a|>\ell_a+\gamma_a$ and both $D_a$ and $Q_a$
are positive, the breakdown frontier is the line segment
joining $(H_{\mathrm{break}}(0),0)$ and
$(0,\Gamma_{\mathrm{break}}(0))$. Below the frontier,
the region excludes zero. Its slope is
\[
-\frac{D_a}{2Q_a}.
\]
Thus, for a given weight assigned to potentially exposed
donors, the larger the weighted mean of the squared donor
distances, the faster the breakdown value for $\Gamma$
decreases as we increase $H$.

If $Q_a=0$, the region is insensitive to the magnitude
of the spillovers. Similarly, if $D_a=0$, the region is
insensitive to the smoothness bound $H$. When
$|c_a|\leq\ell_a+\gamma_a$, the region includes zero
even under a linear spatial trend and in the absence
of spillovers.

To express the breakdown value of the smoothness bound in units
of the outcome, we can report
$H_{\mathrm{break}}(\Gamma)\rho^2/2$ for a reference
distance $\rho$, for instance 100~km. This quantity
bounds the departure of $f$ from its tangent plane at
that distance under the corresponding smoothness
bound.

\paragraph{Breakdown value under spatial regularity.}
Under Assumption~\ref{ass:lipschitz} alone on the spatial
component, we replace $\ell_a+(H/2)D_a$ in
\eqref{eq:geo-zero} with $\widetilde K\bar d_a$, where
\[
\bar d_a=
\sum_{i\in\mathcal N_1}a_i
\sum_{j\in\mathcal D_i}\widehat w_{ij}d_{ij}.
\]
For $\bar d_a>0$, the same argument gives
\begin{equation}
\widetilde K_{\mathrm{break}}(\Gamma)
=
\frac{\bigl[|c_a|-\gamma_a-\Gamma Q_a\bigr]_+}
{\bar d_a}.
\label{eq:K_break}
\end{equation}
The corresponding frontier is obtained by solving
$\widetilde K\bar d_a+\Gamma Q_a=|c_a|-\gamma_a$
for non-negative values of $\widetilde K$ and $\Gamma$.

\subsection{Spillover diagnostics}
\label{app:diagnostics}
\label{appsubsec:procedure}

We estimate the common factors using the outcomes of the distant
donors in $\mathcal C$ over all periods. After subtracting each
donor's mean, we take the first $p$ left singular vectors of the
matrix with periods in rows and donors in columns. We choose
$p\in\{1,\ldots,4\}$ to maximise the ratio of the $p$th to the
$(p+1)$th squared singular value.

For each donor within $r_{\max}$ of a treated unit, we regress its
pre-treatment outcomes on an intercept and the estimated factors.
We subtract the mean pre-treatment residual from the mean
post-treatment prediction error, measured as observed minus
predicted outcomes. We average these differences over rings defined by
the distance to the nearest treated unit. We require
at least five donors within $r_{\max}$. Starting from
rings of equal width, we merge any ring containing
fewer than five donors with the next one, or with
the preceding one for the last ring, until each ring
contains at least five donors.

Let $\widehat g_k$, $v_k$ and $n_k$ denote the mean, sample
variance and number of estimates in ring $k$. We use
\[
  \widehat{\mathrm{se}}(\widehat g_k)
  =\left\{v_k/n_k+\widehat V_{\mathrm{jack},k}\right\}^{1/2},
\]
where we compute the jackknife variance of the ring mean by
omitting one distant donor at a time and re-estimating the factors
and ring means, keeping $p$ fixed.

With $m$ rings, we use a two-sided Bonferroni
correction at the 10\% level. We set $\widehat r$
equal to the outer radius of the farthest ring for
which
\[
  \frac{|\widehat g_k|}
  {\widehat{\mathrm{se}}(\widehat g_k)}
  >\Phi^{-1}\left(1-\frac{0.10}{2m}\right),
\]
where $\Phi$ is the standard normal distribution
function. If no ring meets this criterion, we use
the outer radius of the first ring.

A systematic prediction error shared by donors in
a ring may be mistaken for a spillover. Conversely,
spillovers of opposite sign may cancel out within
the same ring. We therefore use $\widehat r$ as a
working range for the construction of the synthetic
control.

\IfFileExists{sections/C_simulation_appendix.tex}{
\section{Simulation design and further results}
\label{app:simulations}

\subsection{Data-generating process}
\label{app:sim_design}

We generate the untreated outcomes as
\[
 Y^N_{it}=\lambda_t^{sp}\mu^{sp}(s_i)+\lambda_t^r\mu_i^r
                 +\theta_t C_i+\varepsilon_{it},
\]
where $\mu_i^r\sim N(0,0.5^2)$, $C_i\sim N(0,1)$ and
$\varepsilon_{it}\sim N(0,\sigma^2)$ are independent. We draw
$\lambda_t^r$, $\theta_t$ and a third process $a_t$ independently from
the same stationary Gaussian AR(1) model with autoregressive coefficient
0.7 and unit variance. In the clean
pre-treatment and visible factor scenarios we set $\lambda_t^{sp}=a_t$.
For the short, noisy series and the scenarios without spatial variation
we use a random walk with independent standard normal increments,
starting from zero at $t=0$. In the post-treatment shock and boundary
scenarios we set
\[
 \lambda_t^{sp}=0.2a_t+\xi\,\mathbf{1}\{t>T_0\},
 \qquad \xi\sim N(0,1),
\]
drawing $\xi$ once per replication. Thus, the same shift affects all
five post-treatment periods.

For the gradient we draw the direction of a plane uniformly on the
unit circle, while for the curved surface we add eight plane waves of
wavelength 40~km, with independent uniform directions and phases and
standard normal amplitudes. We divide the plane and the sum of the
waves by their respective standard deviations across the grid before
adding them. For the peak we use
$\exp\{-\|s-s_1\|^2/(2h^2)\}$, with $h=15$~km.
In each case we rescale the loading so that the maximum of
$|\mu^{sp}(s_i)-\mu^{sp}(s_j)|/d_{ij}$ over distinct grid points
equals $K_{sp}$ in Table~\ref{tab:sim_design}. We set the loading to
zero when $K_{sp}=0$.

In the two boundary scenarios we treat the middle unit of the bottom
row. We first remove 14 randomly selected donors from the other rows.
We then consider the same panel and remove the 14 other units in the
bottom row instead. The two donor pools have the same size, but in
the second case the treated unit lies 5~km outside the convex hull.
Figure~\ref{fig:sim_map} shows how this change restricts the choice of
donors when we try to reproduce the location of the treated unit.

\begin{table}[htbp]
\centering
\caption{Design parameters, pre-treatment fit and second-order identification regions.}
\label{tab:sim_design}
\label{tab:sim_region}
\footnotesize
\setlength{\tabcolsep}{2.2pt}
\begin{tabular*}{\linewidth}{@{\extracolsep{\fill}}rlrrrrrrrrrr@{}}
\toprule
\multicolumn{2}{@{}l}{Scenario} & \multicolumn{4}{c}{Design} & \multicolumn{2}{c}{RMSE} &
\multicolumn{1}{c}{Rule} & \multicolumn{3}{c@{}}{2S-Synth region} \\
\cmidrule(lr){3-6}\cmidrule(lr){7-8}\cmidrule(lr){9-9}\cmidrule(l){10-12}
& & $T_0$ & $\sigma$ & $K_{sp}$ & $m$ & SCM & 2S & 2S (\%) & $B$ & $\tau$ (\%) & 0 (\%) \\
\midrule
1 & Clean pre-period & 30 & 0.5 & 0.1 & 3 & 0.37 & 0.40 & 12 & 0.59 & 95.7 & 0.3\\ \addlinespace[2pt]
2 & Visible factor & 10 & 0.5 & 0.2 & 1 & 0.17 & 0.24 & 18 & 0.68 & 90.0 & 0.0\\
3 & Visible factor & 30 & 0.5 & 0.2 & 1 & 0.37 & 0.39 & 11 & 0.56 & 96.0 & 0.0\\
4 & Visible factor & 10 & 2.0 & 0.2 & 1 & 0.59 & 0.80 & 40 & 2.09 & 91.0 & 55.0\\
5 & Visible factor & 30 & 2.0 & 0.2 & 1 & 1.37 & 1.47 & 22 & 1.89 & 94.0 & 47.0\\ \addlinespace[2pt]
6 & Short pre, gradient & 10 & 2.0 & 0.3 & 3 & 0.57 & 0.80 & 58 & 2.12 & 89.0 & 60.0\\
7 & Short pre, peak & 10 & 2.0 & 0.3 & 3 & 1.88 & 2.02 & 26 & 13.74 & 99.3 & 100.0\\ \addlinespace[2pt]
8 & Shock, gradient & 10 & 0.5 & 0.1 & 3 & 0.17 & 0.24 & 83 & 0.69 & 90.7 & 0.0\\
9 & Shock, curved surface & 10 & 0.5 & 0.1 & 3 & 0.18 & 0.26 & 57 & 9.11 & 100.0 & 86.3\\ \addlinespace[2pt]
10 & On the boundary & 10 & 0.5 & 0.1 & 1 & 0.20 & 0.55 & 86 & 0.77 & 84.0 & 6.0\\
11 & Outside the hull & 10 & 0.5 & 0.1 & 1 & 0.21 & 0.56 & 87 & 1.13 & 91.0 & 15.0\\ \addlinespace[2pt]
12 & No spatial loading & 10 & 0.5 & 0.0 & 3 & 0.18 & 0.24 & 1 & 0.63 & 88.7 & 0.0\\
13 & No spatial loading & 10 & 2.0 & 0.0 & 3 & 0.62 & 0.80 & 14 & 2.04 & 88.0 & 59.3\\
\bottomrule
\end{tabular*}

\par\smallskip
\begin{minipage}{\linewidth}\footnotesize
Scenario numbers refer to Table~\ref{tab:geo-scenarios}.
$T_0$ is the number of pre-treatment periods, $\sigma$ the standard
deviation of the idiosyncratic shocks and $K_{sp}$ the maximum absolute
difference in spatial loadings per kilometre across pairs of units.
Each scenario comprises $m$ designs with 100 replications each.
For $m=1$ there are no spillovers. For $m=3$ we pool the replications
across the three spillover settings in Table~\ref{tab:sim_mse}.
We report the mean pre-treatment root mean squared error in levels for each
estimator and the percentage of replications in which the placebo
rule selects 2S-Synth (2S). The last three columns give the mean
half-width $B$ and the percentages of identification regions containing
the true effect $\tau=2$ and zero, respectively. We compute the region
as in the second row of Table~\ref{tab:oracle-geography}, with the
gradient and the smoothness bound of the data-generating process, the
90th percentile of the absolute residuals of the placebo regression and
the ring-based spillover term.
\end{minipage}
\end{table}

\subsection{Estimation and choice of the synthetic control}
\label{app:sim_procedure}

We select $\widehat r$ following the procedure in
Appendix~\ref{app:diagnostics}, with $r_{\max}=30$~km
and an initial ring width of 5~km. We use the same
working range for 2S-Synth and restricted SCM.

For 2S-Synth we solve \eqref{eq:pstar} with $r=\hat r$ and minimise
the pre-treatment loss subject to the same exposure constraint and
the resulting barycentre. A treated unit inside the donor convex hull
may still be outside the set of locations attainable under this
constraint. Restricted SCM excludes all donors within $\hat r$ and
fits canonical SCM to the remaining donors.

To choose between SCM and 2S-Synth, we regress the
centred SCM placebo estimates $e_j$ on the two
coordinates of the distant donors, including an
intercept. We are interested in how much of the
variation in the placebo estimates we can explain
by the location of the donors. In
Appendix~\ref{app:proof_placebo}, instead, we use
the displacements $\Delta s_j$ to estimate the
spatial gradient.

We also draw 30 distant donors without replacement
and compare the mean squared centred placebo
estimates of SCM and 2S-Synth on this subset.
We use 2S-Synth if the regression $R^2$ exceeds
0.15 or if its placebo MSE is less than 90\% of
that of SCM. Otherwise, we use SCM. We chose both
thresholds in preliminary simulations with different
seeds. The procedure uses only the post-treatment
outcomes of distant donors when assessing the
performance of the two estimators.

\begin{figure}[htbp]
\centering
\includegraphics[width=.90\linewidth]{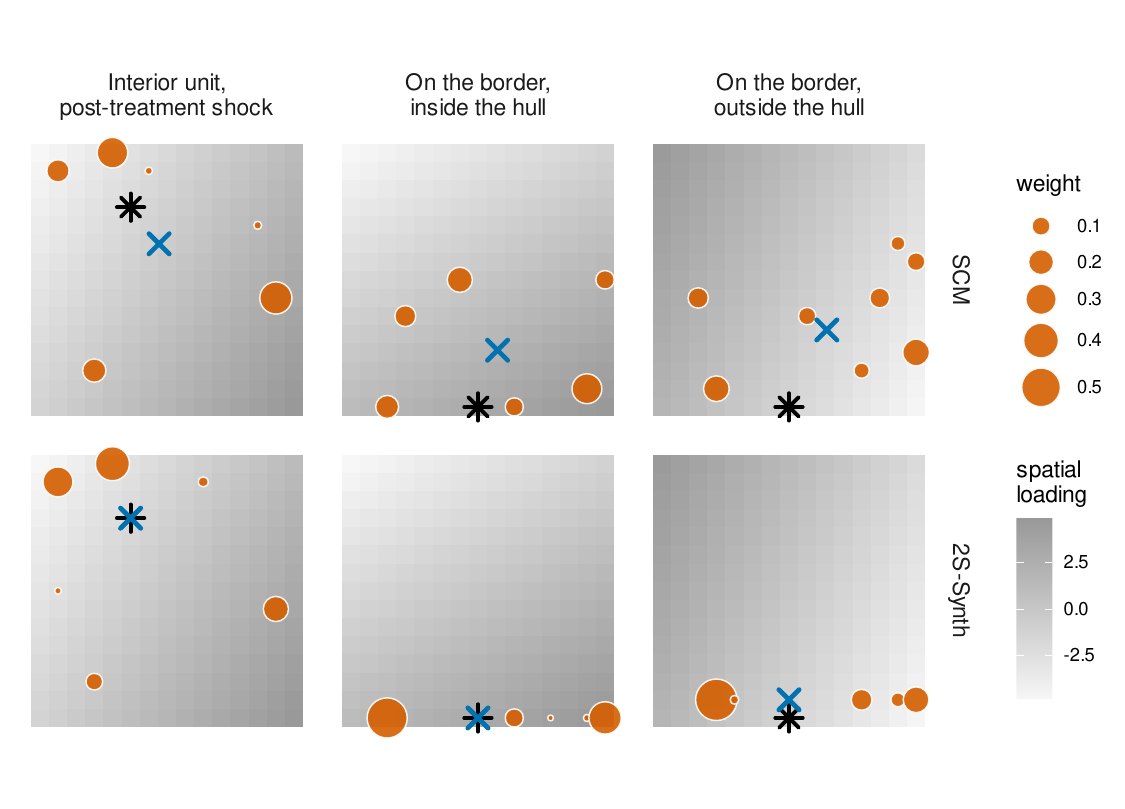}
\caption{Weights in one replication of each of three designs with a
post-treatment shock along a gradient. The star and the cross denote
the treated unit and the barycentre. Shading gives the spatial loading
and circle size indicates the weight. In the middle column the treated
unit lies on the boundary of the donor convex hull.}
\label{fig:sim_map}
\end{figure}

\subsection{Estimation error and exposure to spillovers}
\label{app:sim_results}

Table~\ref{tab:sim_mse} reports the results separately for each design.
For Figure~\ref{fig:sim_ratio} we first average the squared errors
over the spillover settings of a scenario and then compute the ratio
of the two MSEs. The same seed generates the underlying panel across
these settings. In each of 2,000 bootstrap samples we therefore draw
100 seed indices with replacement, keeping together all estimators
and spillover settings for a given index. We report the 2.5th and
97.5th percentiles of the ratios.

\begin{table}[htbp]
\centering
\caption{MSE of the centred estimate by design. Each ratio uses canonical SCM as the denominator.}
\label{tab:sim_mse}
\small
\setlength{\tabcolsep}{4pt}
\begin{tabular}{@{}llrrrr@{}}
\toprule
& & MSE & \multicolumn{3}{c}{Relative MSE}\\
\cmidrule(l){4-6}
Scenario & $\Gamma$ ($r$) & SCM & Restricted SCM & 2S-Synth & Placebo rule\\
\midrule
Clean pre & 0 & 0.066 & 1.05 & 1.07 & 0.98\\
Clean pre & 1 (20) & 0.081 & 0.93 & 1.10 & 0.99\\
Clean pre & 3 (10) & 0.080 & 0.86 & 1.01 & 0.98\\
Visible, 10, low & 0 & 0.159 & 0.98 & 0.86 & 0.94\\
Visible, 30, low & 0 & 0.065 & 1.01 & 1.08 & 0.95\\
Visible, 10, high & 0 & 1.678 & 1.08 & 0.90 & 0.96\\
Visible, 30, high & 0 & 0.902 & 1.01 & 1.08 & 0.95\\
Short pre, gradient & 0 & 3.411 & 1.02 & 0.45 & 0.58\\
Short pre, gradient & 1 (20) & 3.385 & 1.02 & 0.45 & 0.58\\
Short pre, gradient & 3 (10) & 3.441 & 1.02 & 0.45 & 0.58\\
Short pre, peak & 0 & 5.640 & 18.01 & 1.04 & 1.02\\
Short pre, peak & 1 (20) & 6.319 & 16.14 & 1.05 & 1.02\\
Short pre, peak & 3 (10) & 7.605 & 13.36 & 1.03 & 1.02\\
Shock, gradient & 0 & 1.069 & 1.01 & 0.13 & 0.14\\
Shock, gradient & 1 (20) & 1.074 & 1.01 & 0.13 & 0.14\\
Shock, gradient & 3 (10) & 1.060 & 1.02 & 0.13 & 0.13\\
Shock, surface & 0 & 0.283 & 1.06 & 1.03 & 1.03\\
Shock, surface & 1 (20) & 0.294 & 1.05 & 1.04 & 1.02\\
Shock, surface & 3 (10) & 0.285 & 1.05 & 1.00 & 0.99\\
On boundary & 0 & 1.788 & 1.17 & 0.14 & 0.12\\
Outside hull & 0 & 2.056 & 1.07 & 0.19 & 0.17\\
No spatial, low & 0 & 0.130 & 1.00 & 1.11 & 1.00\\
No spatial, low & 1 (20) & 0.130 & 1.05 & 1.10 & 1.00\\
No spatial, low & 3 (10) & 0.129 & 1.01 & 1.10 & 1.00\\
No spatial, high & 0 & 1.589 & 1.01 & 0.98 & 1.01\\
No spatial, high & 1 (20) & 1.580 & 1.03 & 0.99 & 1.01\\
No spatial, high & 3 (10) & 1.607 & 1.00 & 0.98 & 1.01\\
\bottomrule
\end{tabular}
\par\smallskip
\begin{minipage}{.99\linewidth}\footnotesize
For a visible factor we report $T_0$ and the noise level. Low and high
noise correspond to $\sigma=0.5$ and $\sigma=2$, respectively.
The spillover profile has intercept $\Gamma$ and range $r$ in km.
Each design uses 100 replications.
\end{minipage}
\end{table}

On the peak, excluding nearby donors removes those with loadings
closest to that of the treated unit. Even in the absence of spillovers,
the MSE of restricted SCM is 18 times that of SCM. In this case the
rule for choosing $\hat r$ excludes at least the first ring of donors.

Figure~\ref{fig:sim_exposure} distinguishes the weight within $\hat r$
from that within the true range $r$. When $r=20$~km, $\hat r$ reaches
at least 20~km in 174 of 700 replications. For instance, with a
post-treatment shock on a gradient, the mean weight within $\hat r$
falls from 10.7\% for SCM to 8.8\% for 2S-Synth, whereas the weight
within 20~km increases from 22.9\% to 27.5\%. The root mean square
of $G$ increases from 0.095 to 0.105. Even when $\hat r=r$, a
restriction on the total weight of exposed donors allows us to
redistribute this weight among donors receiving different spillovers.

\begin{figure}[htbp]
\centering
\includegraphics[width=\linewidth]{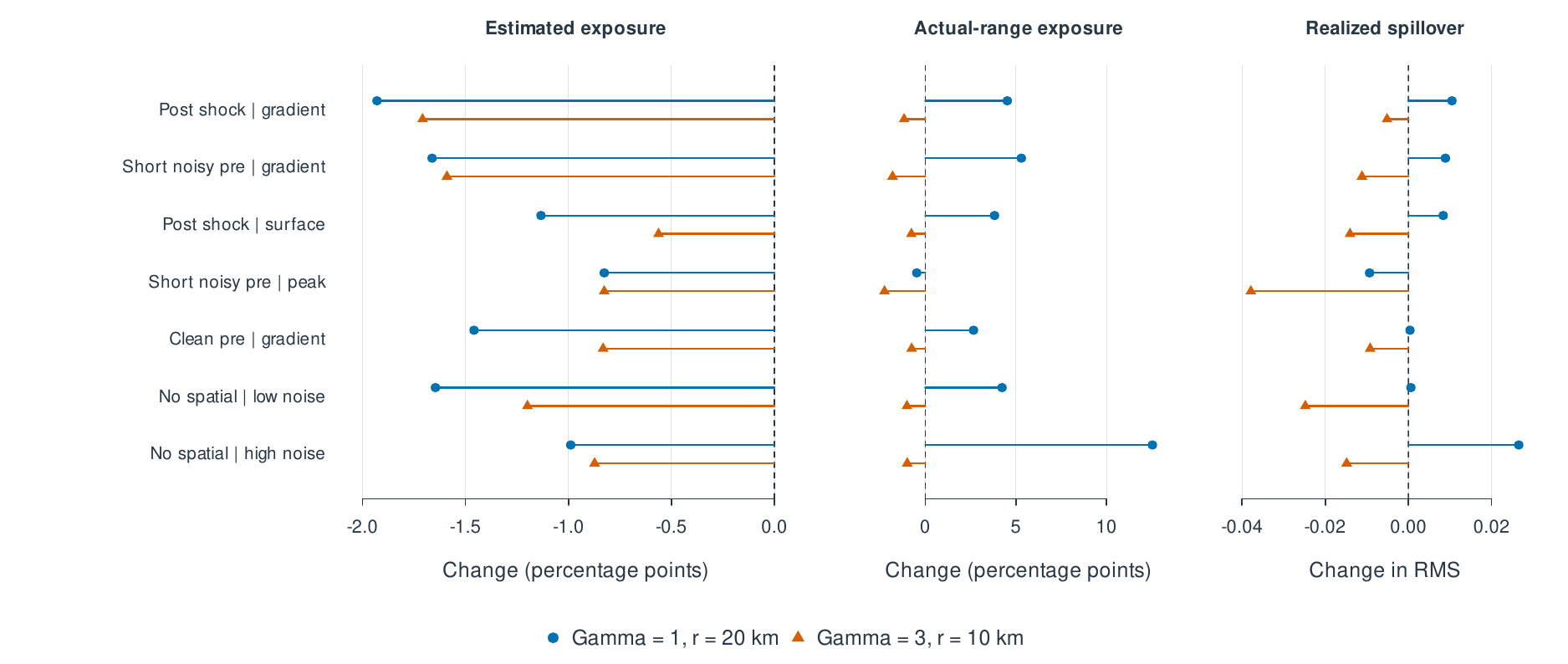}
\caption{Differences between 2S-Synth and SCM for each nonzero
spillover profile. The first two panels report differences in mean
$Q_{\hat r}$ and $Q_r$ in percentage points. The last panel reports
the difference in $\sqrt{\overline{G^2}}$ in outcome units.}
\label{fig:sim_exposure}
\end{figure}

\subsection{Spatial restrictions and calibration of the region}
\label{app:sim-bounds}

To compare the regions, we keep the weights of 2S-Synth fixed within
each replication. Under
Assumption~\ref{ass:lipschitz}, the bound on the spatial component
is $\widetilde K\bar d_W$. In our simulations
$\widetilde K=|\bar\lambda^{sp}_1-\bar\lambda^{sp}_0|K_{sp}$,
where the subscripts denote the post-treatment and pre-treatment
averages. This restriction applies to pairs of grid points.
For Proposition~\ref{prop:second_order} we use the gradient of $f$
at the treated unit and bound the operator norm of its Hessian along
the segments joining the treated unit to donors with positive weight.
In particular, we set $H=0$ on a plane. For a Gaussian peak of amplitude $A$ in $f$
we take $H=|A|/h^2$. For the curved surface we take
$H=(2\pi/40)^2\sum_{\ell=1}^{8}|A_\ell|$, where $A_\ell$ are the
wave amplitudes in $f$ after rescaling, with distances in km.
The latter bound allows all waves to attain their maximum absolute
second derivative in the same direction at the same point.

When both restrictions hold, we can take the
intersection of the two regions. Since the weights
and the other components of the bound are the same,
this amounts to taking the smaller of the two spatial
bounds in each replication.

Consider, for instance, the scenarios with a
post-treatment shock. On a gradient, the spatial
component of the second-order bound vanishes whenever
$\bar s_W=s_1$. The mean half-width decreases from
\smShockGradHalfLip{} under the Lipschitz restriction to \smShockGradHalfSo{} under
the second-order restriction. On the curved surface,
instead, it increases from \smShockSurfHalfLip{} to \smShockSurfHalfSo. In this case,
the smoothness bound can be conservative even when
we know the function generating the spatial loadings.

\begin{table}[htbp]
\centering
\caption{Mean half-width and inclusion frequencies
of the identification regions for 2S-Synth under
different spatial restrictions and information
on residual errors and spillovers.}
\label{tab:oracle-geography}
\small
\begin{tabular}{@{}lrrr@{}}
\toprule
 & Mean half-width & Includes $\tau$ & Includes zero\\
\midrule
Lipschitz & \smTabLipHalf & \smTabLipTau\% & \smTabLipZero\%\\
Second order & \smTabSoHalf & \smTabSoTau\% & \smTabSoZero\%\\
Intersection & \smTabIntHalf & \smTabIntTau\% & \smTabIntZero\%\\
\midrule
Second order, true $r$ and $\max_j|g_j|$
& \smTabTrueRHalf & \smTabTrueRTau\% & \smTabTrueRZero\%\\
Second order, true $r$, $\max_j|g_j|$ and $|U|$
& \smTabTrueUHalf & \smTabTrueUTau\% & \smTabTrueUZero\%\\
\bottomrule
\end{tabular}
\par\smallskip
\begin{minipage}{.99\linewidth}\footnotesize
All rows use the true spatial function. The first three use the
placebo and ring reference values. The last two change the information
used to evaluate the region after estimation. Each of the 27 designs
contributes 100 replications with $\tau=2$.
\end{minipage}
\end{table}

In the first three rows of
Table~\ref{tab:oracle-geography}, we use the true
spatial function and the reference values
$\gamma_{\mathrm{ref}}$ and $\Gamma^+$ in
Appendix~\ref{app:geo-calibration}. The contribution
of spillovers to the half-width is therefore
$\Gamma^+Q_{\widehat r}(W)$.

In the fourth row, we use the true range of
interference and replace this term with
$Q_r(W)\max_{j\in\mathcal D}|g_j|$, keeping the
weights fixed. The mean half-width of the second-order
region decreases from \smTabSoHalf{} to \smTabTrueRHalf. The reduction
is particularly large on the peak, where the mean
half-width decreases from \smPeakHalfSo{} to \smPeakHalfTrueR.

Finally, we replace $\gamma_{\mathrm{ref}}$ with
the absolute value of the realised residual error.
Since this requires the untreated outcomes, we use
this last calculation to check the decomposition
ex post. The resulting region contains $\tau$ by
construction. With a post-treatment shock, it includes
zero in \smTrueUZeroGrad{} of the \smShockReps{} replications on a gradient
and in \smTrueUZeroSurf{} of the \smShockReps{} replications on the curved
surface.

Since $\tau=2$, there is no nominal target for the
frequency with which the region includes zero.
Likewise, the inclusion frequencies obtained using
the empirical reference values do not establish
nominal coverage.}{}

\section{Additional results for the Amazon application}
\label{app:amazon}

This appendix reports additional analyses of the application in
Section~\ref{sec:amazon}. We keep the estimator and its implementation
unchanged. First, we vary the data: the donor pool with the municipalities of
Maranh\~ao, and the outcome measured as a share of the municipal area.
Second, we check how the main estimates depend on single donors and on the
working range.
Table~\ref{tab:amazon_diagnostics} reports the placebo diagnostics and
Table~\ref{tab:amazon_all} the estimates for the four combinations.

\subsection{The spillover diagnostic}
\label{app:amazon_rings}

\begin{figure}[ht]
  \centering
  \includegraphics[width=\textwidth]{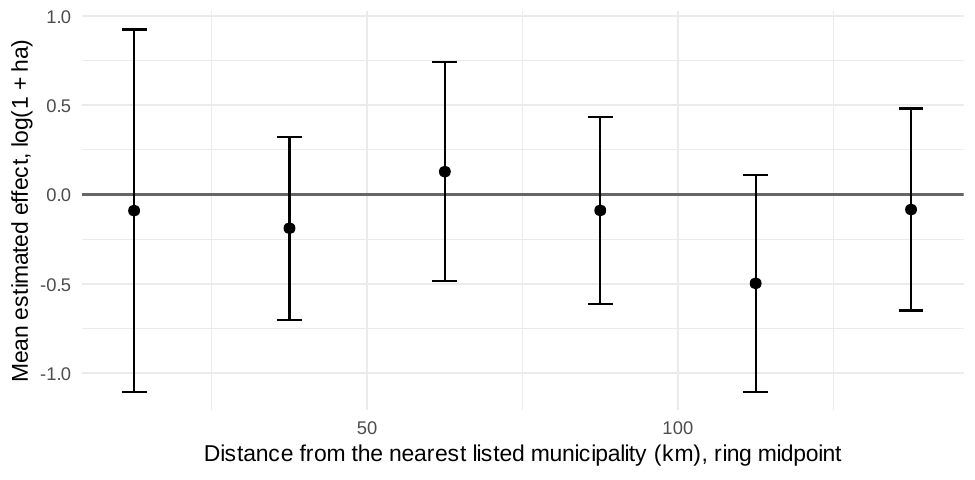}
  \caption{Spillover diagnostic, $\log(1+\text{hectares deforested})$,
  Maranh\~ao excluded. Mean estimated effect on the never-listed
  municipalities by ring of distance from the nearest municipality listed
  by 2012, with intervals at the $90\%$ level after the Bonferroni
  correction.}
  \label{fig:amazon_rings}
\end{figure}

Figure~\ref{fig:amazon_rings} reports the mean estimated effect on the
never-listed municipalities in rings of $\appRingWAmazon$~km from the
nearest listed municipality, from the factor model with
$\appKhatAmazon$ factor fitted on the clean donors
(Appendix~\ref{app:diagnostics}). We build the intervals with the jackknife standard errors and the
Bonferroni correction over the $\appNringsAmazon$ rings, and no interval
excludes zero.

\subsection{The average spillover effect}
\label{app:amazon_ase}

The spillover diagnostic asks whether the outcome of the never-listed
municipalities changes with their distance from the list. We now estimate
the average spillover effect on the exposed municipalities, the
ASE in \eqref{eq:ase}. We treat each of the $\appNexposedAmazon$
never-listed municipalities within $\appRmaxAmazon$~km of a municipality in
$\mathcal A$ as a focal unit, and we build its synthetic control from the
$\appNcleanAmazon$ clean donors, with canonical SCM and with 2S-Synth. As
for the listed municipalities, we subtract the mean pre-treatment gap from
the mean post-treatment gap and then average over the exposed
municipalities. All the donors are clean, so the weighted exposure $Q_r(W)$
is zero for both estimators and the identification region at $H=0$ has no
spillover term. We compute $\gamma$ with the rule of
Appendix~\ref{app:geo-calibration}, using groups of placebos of the same
size as each group of exposed municipalities.

\begin{figure}[ht]
  \centering
  \includegraphics[width=\textwidth]{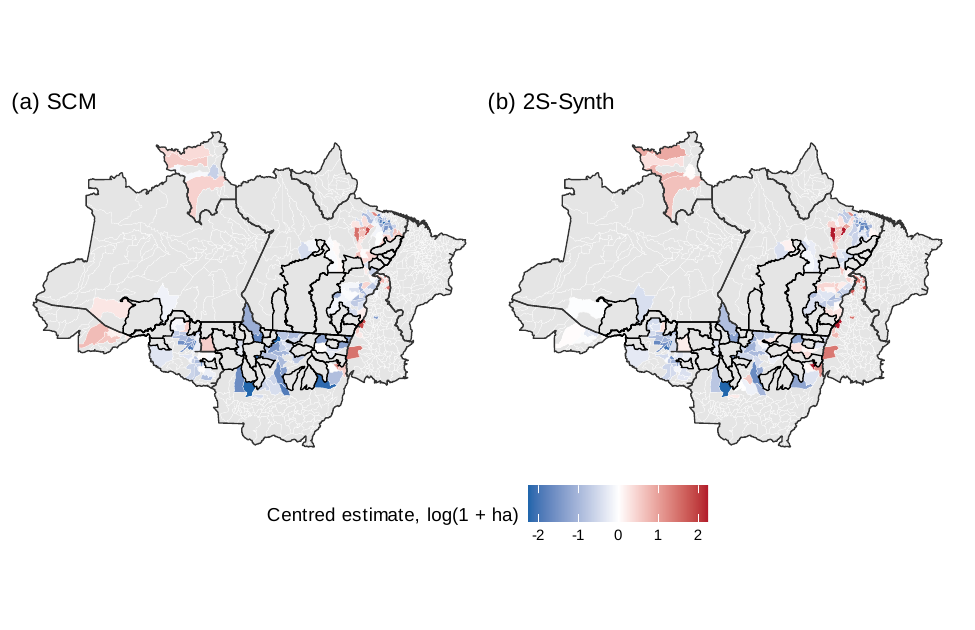}
  \caption{Centred estimates for the never-listed municipalities within
  $\appRmaxAmazon$~km of a municipality listed by 2012, with canonical SCM
  (a) and 2S-Synth (b) and the clean donors as donor pool. Black outlines
  identify the municipalities listed in 2008, and the other municipalities
  appear in grey. The colour scale is truncated at the 2nd and 98th
  percentiles.}
  \label{fig:amazon_ase_map}
\end{figure}

Table~\ref{tab:amazon_ase} reports the estimates by distance from the
nearest listed municipality, and Figure~\ref{fig:amazon_ase_map} maps the
estimate for each exposed municipality. With canonical SCM, the ASE is
$\appAseScmAmazon$ log points. However, its synthetic controls lie far from
the exposed municipalities ($D^{1/2}=\appAseRootDScmAmazon$~km), and the
placebo gradient $\widehat b$ alone predicts a bias of
$\appAseBiasScmAmazon$ log points. With 2S-Synth, the barycentre of the
weights coincides with the exposed municipality in $\appAseNBarAmazon$ of
the $\appNexposedAmazon$ cases, $D^{1/2}$ falls to
$\appAseRootDTwoSAmazon$~km and the ASE is $\appAseTwoSAmazon$ log points.

Both estimators give more negative estimates for the municipalities that
lie farther from the list. In particular, the 2S-Synth estimate is
$\appAseTwoSNearAmazon$ within 50~km and $\appAseTwoSFarAmazon$ between 100
and 150~km, while canonical SCM goes from $\appAseScmNearAmazon$ to
$\appAseScmFarAmazon$. At $H=0$, the identification region excludes zero
only for 2S-Synth in the band between 100 and 150~km. However, this
exclusion is fragile, since a smoothness bound with
$H\rho^2/2=\appAseHbrFarTwoSAmazon$ log points at $\rho=\appRhoAmazon$~km is enough
to include zero. Therefore, we do not read this band as evidence of
spillovers. We do not report the region for all the
exposed municipalities together, because a group of $\appNexposedAmazon$
placebos would contain $\appAseShareAmazon$\% of the clean donors, and the
rule for $\gamma$ needs groups that are small compared with the clean group.

\begin{table}[ht]
\centering
\caption{Average spillover effect on the never-listed municipalities within
$\appRmaxAmazon$~km of a municipality listed by 2012,
$\log(1+\text{hectares deforested})$, Maranh\~ao excluded. The donor pool
contains the $\appNcleanAmazon$ clean municipalities.
$\widehat{\mathrm{ASE}}$ is the mean centred estimate. Region:
$\widehat{\mathrm{ASE}}\pm(\ell+\gamma)$, where $\ell$ is $\|\widehat b\|$
times the mean distance between each municipality and the barycentre of its
synthetic control, and $\gamma$ comes from groups of clean placebos of the
same size as the band.}
\label{tab:amazon_ase}
\small
\begin{tabular}{lrrcrcr}
\toprule
Distance from the list & Exposed & \multicolumn{2}{c}{SCM} & \multicolumn{2}{c}{2S-Synth} & $\gamma$ \\
\cmidrule(lr){3-4}\cmidrule(lr){5-6}
(km) & municipalities & $\widehat{\mathrm{ASE}}$ & Region ($H=0$) & $\widehat{\mathrm{ASE}}$ & Region ($H=0$) & \\
\midrule
0--50 & 32 & -0.33 & $[-1.22,\ 0.56]$ & 0.03 & $[-0.29,\ 0.36]$ & 0.33 \\
50--100 & 75 & -0.40 & $[-1.35,\ 0.54]$ & -0.19 & $[-0.39,\ 0.00]$ & 0.19 \\
100--150 & 60 & -0.47 & $[-1.40,\ 0.46]$ & -0.29 & $[-0.55,\ -0.03]$ & 0.26 \\
\addlinespace
All exposed & 167 & -0.41 & -- & -0.19 & -- & -- \\
\bottomrule
\end{tabular}

\end{table}

\subsection{Sensitivity to single donors and to the working range}
\label{app:amazon_sens}

Canonical SCM assigns about two thirds of its weight to two donors
(Section~\ref{subsec:amazon_results}). Therefore, we drop from the pool, one
at a time, the $\appInflNdonors$ donors that receive a weight above 0.001 in
at least one of the synthetic controls of the main specification. For each
exclusion, we refit canonical SCM, update its exposure $Q_r$ and refit
2S-Synth under the new cap. Table~\ref{tab:amazon_influence} reports the
estimates without Itaituba and Tabapor\~a, the two donors with the largest
weights. Only the exclusion of Itaituba changes the sign of the canonical SCM
estimate, which moves from $\appCScmAmazon$ to $\appInflItaScm$ log points,
while the 2S-Synth estimate moves from $\appCTwoSAmazon$ to
$\appInflItaTwoS$. For 2S-Synth, the most influential donor is
\appInflTopTwoSName, whose exclusion gives $\appInflTopTwoS$. In the last row,
we fit the weights on 2002--2006 and keep 2002--2007 for the centring and
2008--2012 as post-treatment period. In this case, the canonical SCM estimate
is $\appInflFitScm$ and the 2S-Synth estimate $\appInflFitTwoS$.

Itaituba lies $\appInflItaKm$~km from the reference point of the nearest
listed municipality, but it borders Altamira and Novo Progresso, both listed
in 2008. More generally, $\appCleanAdj$ of the $\appNcleanAmazon$ clean donors
border a municipality in $\mathcal A$. A distance between reference points
can therefore classify as clean a large municipality that borders the list.
We keep all the donors in the main specification, because the exclusions do
not tell us which counterfactual is more credible.

\begin{table}[ht]
\centering
\caption{Centred effect $c_{\mathrm{ATT}}$ for the $\appNtreatedAmazon$
municipalities listed in 2008 after excluding single donors or changing the
fitting period, $\log(1+\text{hectares deforested})$, Maranh\~ao excluded,
$r=\appRAmazon$~km. The last two columns give the mean weight of Itaituba.}
\label{tab:amazon_influence}
\small
\begin{tabular}{lrrrr}
\toprule
 & \multicolumn{2}{c}{$c_{\mathrm{ATT}}$} & \multicolumn{2}{c}{Mean weight of Itaituba}\\
\cmidrule(lr){2-3}\cmidrule(l){4-5}
 & SCM & 2S-Synth & SCM & 2S-Synth\\
\midrule
All donors & -0.46 & -0.02 & 0.44 & 0.03\\
Without Itaituba & 0.04 & 0.00 & -- & --\\
Without Tabapor\~a & -0.49 & -0.03 & 0.45 & 0.03\\
Without both & 0.04 & -0.01 & -- & --\\
Weights fitted on 2002--06 & -0.03 & -0.06 & 0.21 & 0.04\\
\bottomrule
\end{tabular}

\end{table}

Table~\ref{tab:amazon_radius} repeats the main analysis for working ranges
between $\appRAmazon$ and $\appRadMax$~km. Within $\appRAmazon$~km there are
only $\appRadNdonorsRzero$ donors, so the cap on $Q_r$ is almost never
binding. With the weights chosen at $\appRAmazon$~km, 2S-Synth assigns more
weight than canonical SCM to the donors within 100~km of the list. When we
refit 2S-Synth at each range, the barycentre still coincides with the treated
municipality in all the $\appNtreatedAmazon$ cases, but the estimate moves
from $\appCTwoSAmazon$ to $\appRadTwoSMax$ log points at $\appRadMax$~km.
Hence, the working range matters even when the barycentre constraint can
always be met.

\begin{table}[ht]
\centering
\caption{Weight on donors within $r$ of a municipality in $\mathcal A$ and
centred effect of 2S-Synth for different working ranges $r$,
$\log(1+\text{hectares deforested})$, Maranh\~ao excluded. Weights are means
over the $\appNtreatedAmazon$ synthetic controls. Canonical SCM does not
depend on $r$. ``2S-Synth, $r=\appRAmazon$'' uses the weights of the main
specification, while ``refitted'' estimates 2S-Synth with the cap
$Q_r(W)\le Q_r(\widehat W_{\mathrm{SCM}})$ at each range.}
\label{tab:amazon_radius}
\small
\begin{tabular}{rrrrrr}
\toprule
 & & \multicolumn{3}{c}{Weight within $r$ (\%)} & \\ \cmidrule(lr){3-5}
$r$ (km) & Donors within $r$ & SCM & 2S-Synth, $r=25$ & 2S-Synth, refitted & $c_{\mathrm{ATT}}$, refitted\\
\midrule
25 & 7 & 4.8 & 0.1 & 0.1 & -0.02\\
50 & 32 & 8.3 & 2.3 & 1.3 & -0.05\\
75 & 64 & 41.1 & 37.3 & 21.2 & -0.10\\
100 & 107 & 42.2 & 58.5 & 30.3 & -0.15\\
125 & 134 & 42.2 & 58.7 & 30.3 & -0.19\\
150 & 167 & 46.7 & 66.4 & 35.1 & -0.20\\
\bottomrule
\end{tabular}

\end{table}

\subsection{The municipalities of Maranh\~ao}
\label{app:amazon_maranhao}

\begin{figure}[ht]
  \centering
  \includegraphics[width=\textwidth]{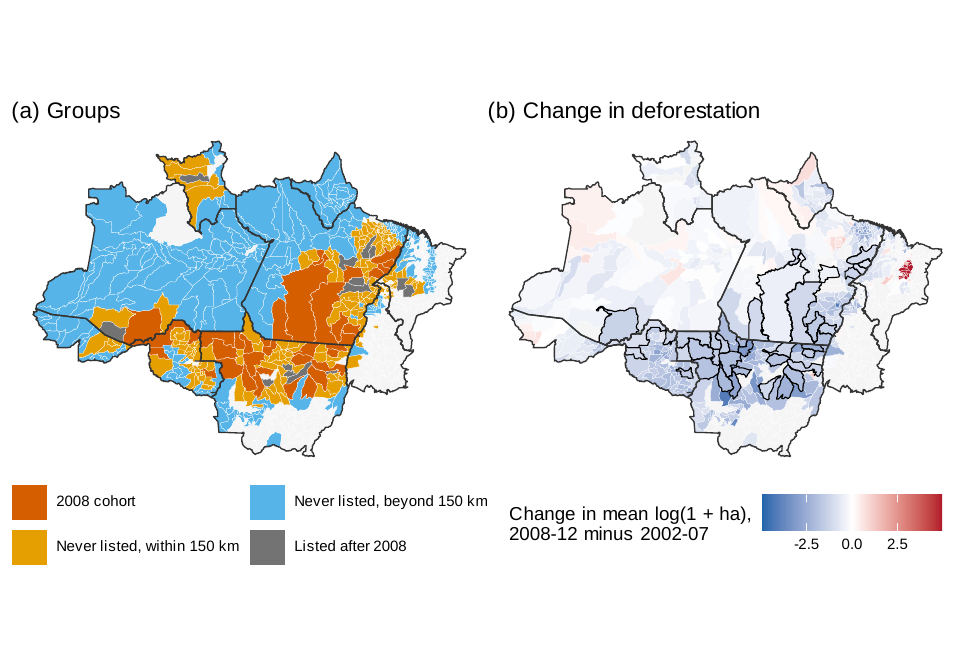}
  \caption{As Figure~\ref{fig:amazon_map}, with the never-listed
  municipalities of Maranh\~ao in the pool, classified by their distance
  from the nearest listed municipality. Same colour scale as
  Figure~\ref{fig:amazon_map}.}
  \label{fig:amazon_map_ma}
\end{figure}

The Legal Amazon includes Maranh\~ao only west of the $44$th meridian, and
the never-listed municipalities of the state lie at the eastern edge of the
panel. Many of them record no forest loss from 2002 to 2007 and lose more
than a tenth of their area in 2008 or 2009, after which clouds cover most
of their remaining forest. We found no such jump in any other state.
Figure~\ref{fig:amazon_map_ma} repeats Figure~\ref{fig:amazon_map} with
these municipalities in the pool, classified by the same distance rule.
In panel (b), the jump appears as a block of large increases at the
eastern edge, the only area of the map where deforestation rises after
2008.

With Maranh\~ao in the pool and the log outcome, the spatial pattern of
the placebo errors after 2008 is much weaker ($R^2=\appRtwoLogMAAmazon$,
against $\appRtwoFakeLogMAAmazon$ in the fictitious post-treatment period),
and canonical SCM wins the placebo comparison, so that the procedure of
Appendix~\ref{app:sim_procedure} uses \appUsesLogMAAmazon{}
(Table~\ref{tab:amazon_diagnostics}). In this case, the jump of a few
eastern municipalities dominates the placebo errors and hides the gradient
that we find without them. On the scale of the municipal area, instead,
the same municipalities create a spatial pattern ($R^2=\appRtwoPpMAAmazon$)
that is absent without them ($R^2=\appRtwoPpAmazon$). Moreover, the upper
limit of the spillover from the rings grows to
$\Gamma^+=\appGammaPlusLogMAAmazon$ on the log scale and to
$\appGammaPlusPpMAAmazon$ on the area scale, because some Maranh\~ao
municipalities fall in the rings. The region of canonical SCM then becomes
uninformative, while the region of 2S-Synth stays narrower on the log scale
because its weight on exposed donors is close to zero
(Table~\ref{tab:amazon_all}). In both cases, a data problem at the edge of the
study area enters the estimate through the donors and through the
diagnostics.

\subsection{Deforestation as a share of the municipal area}
\label{app:amazon_scale}

\citet{cisneros2015naming} use the logarithm of deforestation in their
regressions, but they describe the data with deforestation as a share of
the municipal area. On this scale, a hectare counts more in a small
municipality than in a large one. Without Maranh\~ao, the clean placebos show
no spatial pattern after 2008 ($R^2=\appRtwoPpAmazon$), but 2S-Synth has a
smaller post-treatment error than canonical SCM on the placebos
($\appGaraTwoSPpAmazon$ against $\appGaraScmPpAmazon$), so the procedure
of Appendix~\ref{app:sim_procedure} uses \appUsesPpAmazon. The centred effect
is $\appCScmPpAmazon$ percentage points of the municipal area with
canonical SCM and $\appCTwoSPpAmazon$ with 2S-Synth. At $H=0$, the region
of 2S-Synth is $[\appLoTwoSPpAmazon,\ \appHiTwoSPpAmazon]$ and excludes
zero. However, its breakdown values are small
(Appendix~\ref{app:geo-frontier}). With $\Gamma=\Gamma^+$, the region
includes zero once $H_{\mathrm{break}}\rho^2/2$ reaches
$\appHbrTwoSPpAmazon$ points at $\rho=\appRhoAmazon$~km. With $H=0$, the
spillover on each exposed donor would have to reach
$\Gamma_{\mathrm{break}}=\appGbrTwoSPpAmazon$ points, against
$\Gamma^+=\appGammaPlusPpAmazon$.

\begin{table}[ht]
\centering
\caption{Placebo diagnostics on the clean donors. $R^2$: share of the
variation of the placebo errors explained by the coordinates, with the
permutation $p$-value, for the true post-treatment period and for
2006--2007 as a fictitious post-treatment period with 2002--2005 as
pre-treatment period. Placebo MSE: mean squared centred placebo estimate of
canonical SCM and 2S-Synth on $\appNgaraAmazon$ clean donors treated in
turn as placebo units. $\|\widehat b\|$: norm of the placebo slope
(Appendix~\ref{app:proof_placebo}). $\gamma_{\mathrm{ATT}}$ and
$\Gamma^+$: reference values for the residual error of the average over
$\appNtreatedAmazon$ units and for the spillover
(Appendix~\ref{app:geo-calibration}). Procedure uses: estimator selected by
the procedure of Appendix~\ref{app:sim_procedure}.}
\label{tab:amazon_diagnostics}
\small
\resizebox{\textwidth}{!}{\begin{tabular}{lrrrrrrrrrrl}
\toprule
 & Clean & \multicolumn{2}{c}{Post 2008--12} & \multicolumn{2}{c}{Fictitious post 2006--07} & \multicolumn{2}{c}{Placebo MSE} & $\|\widehat b\|$ & $\gamma_{\mathrm{ATT}}$ & $\Gamma^+$ & Procedure \\
\cmidrule(lr){3-4}\cmidrule(lr){5-6}\cmidrule(lr){7-8}
 & placebos & $R^2$ & $p$ & $R^2$ & $p$ & SCM & 2S-Synth & (per 100 km) & & & uses \\
\midrule
log(1 + ha), Maranh\~ao excluded (main text) & 196 & 0.22 & 0.001 & 0.04 & 0.032 & 0.86 & 0.44 & 0.081 & 0.33 & 0.91 & 2S-Synth \\
log(1 + ha), Maranh\~ao in the pool & 259 & 0.06 & 0.002 & 0.03 & 0.016 & 1.24 & 1.36 & 0.065 & 0.60 & 219.85 & SCM \\
\% of municipal area, Maranh\~ao excluded & 196 & 0.01 & 0.279 & 0.02 & 0.136 & 0.054 & 0.038 & 0.0050 & 0.040 & 0.374 & 2S-Synth \\
\% of municipal area, Maranh\~ao in the pool & 259 & 0.21 & 0.001 & 0.01 & 0.355 & 5.711 & 3.198 & 0.1356 & 1.241 & 202.262 & 2S-Synth \\
\bottomrule
\end{tabular}
}
\end{table}

\begin{table}[ht]
\centering
\caption{Estimates for the four combinations of outcome and donor pool.
Columns as in Table~\ref{tab:amazon_results}. On the area scale, effects
are in percentage points of the municipal area.}
\label{tab:amazon_all}
\small
\resizebox{\textwidth}{!}{\begin{tabular}{lrrrrrrrrrrrc}
\toprule
 & $\widehat{\mathrm{ATT}}$ & $c_{\mathrm{ATT}}$ & Pre RMSE & $\|s_i-\bar s_i\|$ & $\bar s_i=s_i$ & $Q_r$ & $D^{1/2}$ & Donors & Placebo & $\|\widehat b\|\,\|s_i-\bar s_i\|$ & $\Gamma^+Q_r$ & Region \\
 &  &  &  & (km) & (of $\appNtreatedAmazon$) &  & (km) & $w_j>0.001$ & $p$ &  &  & ($H=0$) \\
\midrule
\multicolumn{13}{l}{\textit{log(1 + ha), Maranh\~ao excluded (main text)}} \\
SCM & -0.11 & -0.46 & 0.21 & 659 & 0 & 0.048 & 844 & 3.1 & $<$0.001 & 0.53 & 0.044 & $[-1.36,\ 0.44]$ \\
2S-Synth & 0.65 & -0.02 & 0.24 & 0 & 36 & 0.001 & 409 & 3.8 & 0.865 & 0.00 & 0.001 & $[-0.35,\ 0.30]$ \\
\addlinespace
\multicolumn{13}{l}{\textit{log(1 + ha), Maranh\~ao in the pool}} \\
SCM & -0.11 & -0.46 & 0.21 & 647 & 0 & 0.042 & 833 & 3.1 & 0.004 & 0.42 & 9.270 & $[-10.76,\ 9.83]$ \\
2S-Synth & 0.52 & -0.09 & 0.22 & 0 & 36 & 0.001 & 416 & 3.9 & 0.586 & 0.00 & 0.318 & $[-1.01,\ 0.83]$ \\
\addlinespace
\multicolumn{13}{l}{\textit{\% of municipal area, Maranh\~ao excluded}} \\
SCM & -0.003 & -0.014 & 0.070 & 685 & 0 & 0.032 & 1087 & 56.1 & 0.523 & 0.034 & 0.0119 & $[-0.100,\ 0.072]$ \\
2S-Synth & 0.053 & -0.052 & 0.147 & 0 & 36 & 0.007 & 604 & 29.0 & 0.030 & 0.000 & 0.0026 & $[-0.094,\ -0.009]$ \\
\addlinespace
\multicolumn{13}{l}{\textit{\% of municipal area, Maranh\~ao in the pool}} \\
SCM & -0.221 & -0.224 & 0.038 & 635 & 0 & 0.011 & 1112 & 75.3 & 0.999 & 0.861 & 2.2548 & $[-4.581,\ 4.132]$ \\
2S-Synth & -0.180 & -0.212 & 0.085 & 0 & 36 & 0.007 & 751 & 37.2 & 1.000 & 0.000 & 1.3652 & $[-2.819,\ 2.394]$ \\
\bottomrule
\end{tabular}
}
\end{table}

\FloatBarrier
\section{Proposition 99}
\label{app:prop99}

In this appendix, we apply 2S-Synth to the evaluation of Proposition~99
by \citet{abadie2010synthetic}. We use their panel of annual cigarette
sales per capita for California and \ppNdonors{} donor states, with
pre-treatment period 1970--1988 and post-treatment period 1989--2000.
We compare three sets of weights: our replication of
\citet{abadie2010synthetic}, which matches the predictors of their
Table~1, the SCM fitted on pre-treatment sales only, and 2S-Synth as
defined in Section~\ref{subsec:implementation}. Locations and
distances are the ones of Figure~\ref{fig:map_prop99}. For the
diagnostics, we consider rings of \ppRingW~km up to \ppRmax~km from
California, which leave \ppNclean{} clean placebo states and give a
working range $\hat r=\ppR$~km.

\begin{figure}[ht]
\centering
\includegraphics[width=\textwidth]{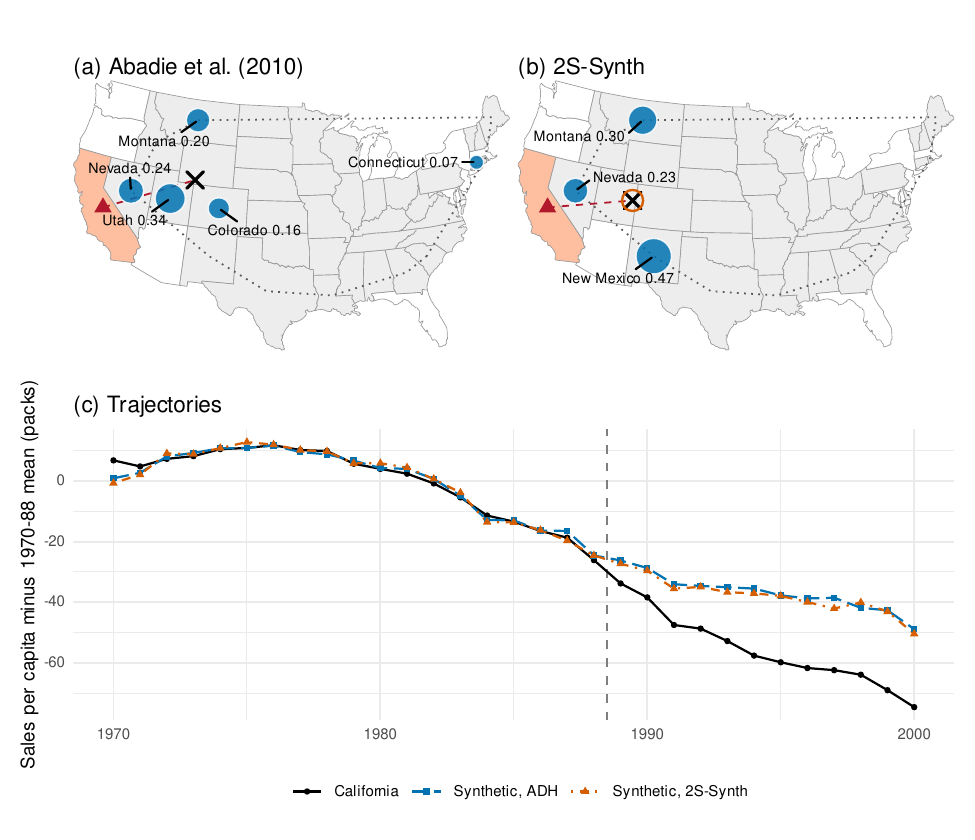}
\caption{Proposition~99 with demeaned sales. Panels (a) and (b): donors
weights, with circle area proportional to their weight.
The triangle marks California, the cross the barycentre $\bar s_W$, the
open circle in panel (b) the closest feasible barycentre $p^\ast$, and
the dotted line the boundary of the convex hull of the donor locations.
Panel (c): sales per capita minus the 1970--1988 mean in California and
in the two synthetic controls; the dashed vertical line marks 1989.}
\label{fig:prop99_compare}
\end{figure}

Following \citet[Section~5]{abadie2021using}, we measure sales in
deviations from the 1970--1988 mean of each state. When the weights fit
all pre-treatment outcomes, as for the SCM and 2S-Synth, this is
equivalent to allowing a constant shift between California and its
synthetic control \citep{doudchenko2016balancing}. 
California lies \ppHullDist~km outside the convex hull of the donor
locations, under the exposure constraint
$Q_r(W)\le Q_r(W_{\mathrm{SCM}})$, the closest feasible barycentre
$p^\ast$ is \ppHullDistCapLevDm~km away from California.
Table~\ref{tab:prop99} reports the estimates and
Figure~\ref{fig:prop99_compare} shows the weights and the trajectories.
To reach $p^\ast$, 2S-Synth assigns its weight to New Mexico, Montana
and Nevada. Its pre-treatment RMSE is \ppRmseTwoSLevDm{} packs,
against \ppRmseAdhLevDm{} for the replication, and the fit loss
compared with the SCM is $\delta^\ast=\ppDeltaStarLevDm$. The two
synthetic controls give similar effects, \ppCTwoSLevDm{} and
\ppCAdhLevDm{} packs per capita, although 2S-Synth places its
barycentre \ppDistTwoSLevDm~km from California instead of
\ppDistAdhLevDm~km. On the logarithmic scale, the region of 2S-Synth at
$H=0$ is $[\ppLoTwoSLogDm,\ \ppHiTwoSLogDm]$ and excludes zero, while
the regions of the replication and of the SCM contain it.
In this example we can see how is it possible to reduce the distance between the treated unit and synthetic control, without a relevant loss in terms of interpretability and pre-treatment fit, as the pre-treatment RMSE are very similar. Notably, the partial identification region we propose is excluding zero in this case, with the 2S-Synth estimator. 


\begin{table}[ht]
\centering
\small
\caption{Proposition~99, cigarette sales per capita minus the
1970--1988 mean of each state (packs). For the replication of
\citet{abadie2010synthetic}, we keep the weights obtained from their
predictors. 
. Placebo $p$: share of the \ppNclean{}
clean placebos and California with $|c|$ at least as large as
California's.}
\label{tab:prop99}
\begin{tabular}{lrrrrrrrc}
\toprule
 & $\widehat{\mathrm{ATT}}$ & $c_{\mathrm{ATT}}$ & Pre RMSE & $\lVert s_1-\bar s_W\rVert$ & $D^{1/2}$ & $Q_r$ & Placebo & Region \\
 &  &  &  & (km) & (km) &  & $p$ & ($H=0$) \\
\midrule
ADH (replication) & \ppAttAdhLevDm & \ppCAdhLevDm & \ppRmseAdhLevDm & \ppDistAdhLevDm & \ppRootDAdhLevDm & \ppQAdhLevDm & \ppPplAdhLevDm & $[\ppLoAdhLevDm,\ \ppHiAdhLevDm]$ \\
SCM & \ppAttScmLevDm & \ppCScmLevDm & \ppRmseScmLevDm & \ppDistScmLevDm & \ppRootDScmLevDm & \ppQScmLevDm & \ppPplScmLevDm & $[\ppLoScmLevDm,\ \ppHiScmLevDm]$ \\
2S-Synth & \ppAttTwoSLevDm & \ppCTwoSLevDm & \ppRmseTwoSLevDm & \ppDistTwoSLevDm & \ppRootDTwoSLevDm & \ppQTwoSLevDm & \ppPplTwoSLevDm & $[\ppLoTwoSLevDm,\ \ppHiTwoSLevDm]$ \\
\bottomrule
\end{tabular}
\end{table}

\end{appendices}
\end{document}